\let\kernelLabel\label
\documentclass[aps,prx,onecolumn,11pt,notitlepage,longbibliography]{revtex4-2}
\let\label\kernelLabel

\usepackage[T1]{fontenc}
\usepackage{amsmath,mathtools,amsthm}
\usepackage[lcgreekalpha]{stix2}
\usepackage[final]{microtype}
\usepackage[a4paper,textwidth=151mm,top=27mm,bottom=26mm,headsep=9mm]{geometry}
\usepackage{booktabs,needspace}
\usepackage{tikz}
\usetikzlibrary{arrows.meta}
\usepackage[hidelinks,bookmarksnumbered,bookmarksopen,bookmarksopenlevel=1]{hyperref}
\usepackage{bookmark}

\definecolor{navy}{HTML}{214971}
\definecolor{tealA}{HTML}{146B66}
\definecolor{accent}{HTML}{B44921}

\newtheorem{theorem}{Theorem}
\newtheorem{lemma}{Lemma}
\newtheorem{corollary}{Corollary}
\newtheorem{proposition}{Proposition}
\renewcommand{\Re}{\operatorname{Re}}
\renewcommand{\Im}{\operatorname{Im}}
\DeclareMathOperator{\Ad}{Ad}
\DeclareMathOperator{\ad}{ad}
\DeclareMathOperator{\tr}{tr}
\DeclareMathOperator{\dist}{dist}
\DeclareMathOperator{\rad}{rad}
\DeclareMathOperator{\ran}{ran}
\DeclareMathOperator{\Log}{Log}
\DeclareMathOperator{\polylog}{polylog}
\DeclareMathOperator{\PU}{PU}

\newcommand{\arxiv}[1]{\href{https://arxiv.org/abs/#1}{arXiv:#1}}
\newcommand{\papertitle}{The Power of Forward-Only Access to Unknown Quantum Dynamics}
\hypersetup{pdftitle={\papertitle},pdfauthor={Zeyu Chen},pdfsubject={Quantum control and query complexity}}

\begin{document}

\title{\papertitle}
\author{Zeyu Chen}
\affiliation{School of Mathematical Sciences, Zhejiang University, Hangzhou,~Zhejiang~310058,~China\\
  \normalfont\small ORCID: \href{https://orcid.org/0009-0004-6437-5220}{0009-0004-6437-5220}}

\begin{abstract}
What can we do with an unknown quantum evolution if we can only replay a fixed pulse and apply controls on the same \(d\)-level system?
For a traceless generator of norm at most \(r<\pi/d\), sweeping one control phase returns every state close to its starting point.
Stopping one call short yields inversion with the optimal \(\Theta(b)\) queries for uniform error \(\varepsilon\) up to phase, where \(b=1+\log(1/\varepsilon)\).
With exact controls, shifting a grid of known controls produces a fractional step in \(O(b^2\log(2b))\) calls.
Inserting rotations during the sweep implements any fixed analytic transformation of \(k\) inputs in \(O(b^{k(d^2-1)})\) calls, an order necessary for one computable target even with inverse access.
Under sufficiently small stationary drift in a finite universal control library, a continuous target is uniformly approximable precisely when it respects every compatible change of basis.
For such targets of the inputs alone, the uniform error infimum at each input query budget equals that with exact controls.
This criterion distinguishes a change of duration from selection of a laboratory axis, for which we compute an exact error floor.
We also obtain optimal inverse-amplitude scaling for coherent projection at fixed error and determine when isotropic loss makes idling preferable to any qubit inversion sequence on a small ball.
\end{abstract}

\maketitle

\section{Introduction}

Suppose a device can replay a pulse of fixed duration generated by an unknown Hamiltonian.
If we can rotate the system between calls, can we undo the pulse, reproduce half of it, or retain just one interaction?

\begin{figure}[!htbp]
\centering
\begin{tikzpicture}[x=1.34cm,y=1cm,>=Latex,font=\small]
 \draw[->] (-.63,0)--(7.73,0);
 \foreach \i/\gate in {0/y,2/x,4/y,6/x}
   \node[draw=tealA,fill=tealA!6,minimum width=9mm,minimum height=7mm] at (\i,0) {\(C_\gate\)};
 \foreach \i in {1,3,5}
   \node[draw=navy,fill=navy!8,minimum width=9mm,minimum height=7mm] at (\i,0) {\(U\)};
 \node[draw=accent,dashed,fill=white,minimum width=9mm,minimum height=7mm,text=accent] at (7,0) {\(U\)};
 \draw[tealA,thick] (-.34,-.51)--++(0,-.12)-|(6.34,-.51);
 \node[below,tealA] at (3,-.65) {Seven executed gates \(\quad W_7=C_x U C_y U C_x U C_y\)};
 \node[below,accent] at (7,-.49) {test};
\end{tikzpicture}
\caption{Reversal by stopping one pulse short. Time runs to the right. The dashed pulse tests inversion and is omitted in the circuit.
For \(U\in SU(2)\), direct multiplication gives
\(\tr(UW_7)/2=1-2[\Im(U_{12}^2)]^2\).
Thus \(\|W_7-U^\dagger\|=2|\Im(U_{12}^2)|\le 2\sin^2 r\) for pulse angle at most \(r<\pi/2\).}
\label{fig:replay}
\end{figure}
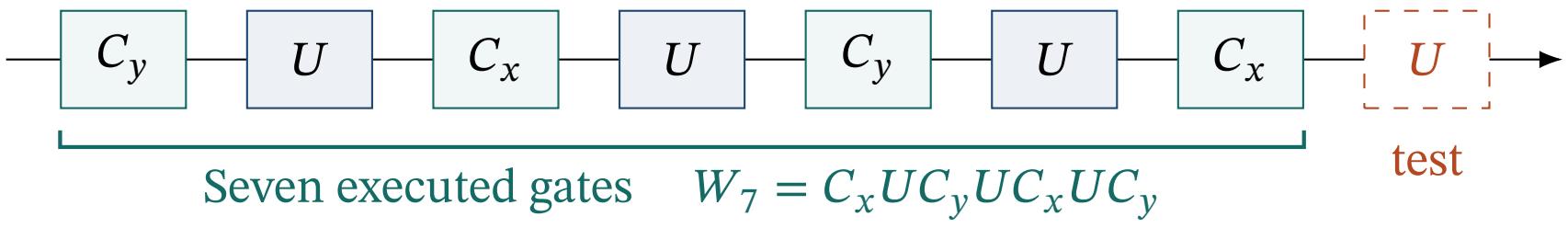

For a qubit, interleave three calls to \(U\) with \(C_x=\sigma_x\) and \(C_y=\sigma_x\sigma_z\) as in Fig.~\ref{fig:replay}.
Imagine one more \(U\) at the end.
The four calls now act in four orientations related by Pauli rotations.
Each component of the unknown Hamiltonian enters twice with each sign, so the first-order motion cancels.
The extended sequence nearly returns \emph{every} state to its starting point.
For pulse angle at most \(r\), stopping one call short gives an approximate inverse,
\[
 UW_7=I+O(r^2)\quad\Longrightarrow\quad W_7=U^\dagger+O(r^2).
\]

\subsection{Time reversal from repeated calls}

Can we make the return arbitrarily accurate while keeping the pulse duration fixed?
In Hamiltonian simulation one can weight conjugated generators by varying their durations~\cite{Janzing,Wocjan,Odake}.
At fixed duration the weights of individual calls are integers.
Universal refocusing arranges a return by recursive cancellation~\cite{Sardharwalla}.
Two-level systems also admit exponentially accurate revivals~\cite{Cedzich,Genov}.
Known Hamiltonian support can permit reversal in one query~\cite{Mo}, and auxiliary registers allow exact inversion of arbitrary unitaries~\cite{ChenReverse}.

A sweep of the phase of one basis state gives exponentially accurate returns on one register in every fixed dimension.
The eigenvalues of the product approach equally spaced points on the unit circle, so raising it to the \(d\)th power brings them close to a common phase.
On the ball of generator norms \(r<\pi/d\), the resulting \(\Theta(\log(1/\varepsilon))\) calls are optimal.
One random mixing gate extends this order to each fixed unitary at fixed confidence (Theorem~\ref{thm:reverse}).

\subsection{The reference supplied by the controls}

The sweep uses precise controls. Can we still undo the pulse if each control has its own fixed but unknown offset?
Rotating all gates together rotates every circuit output the same way.
An inverse or a half step respects this symmetry, while selecting a laboratory axis generally violates it.
A related ambiguity arises in gate set tomography~\cite{GST}, and systematic errors constrain dynamically corrected gates~\cite{Khodjasteh}.

For sufficiently small stationary drift in a finite universal library, this symmetry is the only restriction on continuous targets.
We can match the error infimum of exact controls at \emph{every input query budget} for input-only targets with the symmetry (Theorem~\ref{thm:closure}).
Reusing both corrected and raw pulses even lets us reverse the drifting controls (Corollary~\ref{cor:signed}).

What error remains if a laboratory target breaks that symmetry?
We express the optimum in terms of the spread of the outputs required in compatible frames (Theorem~\ref{thm:radius}).
For example, changing the duration of a qubit pulse scales all three Hamiltonian components equally.
Keeping only its \(z\) component instead incurs the exact error floor \(2\sin(r\sin(2\delta)/4)\) when all controls may drift by a sufficiently small angle \(\delta\).
At \(r=\delta=10^{-3}\), a trusted \(Z\) gate and one drifting pulse already beat the universal lower bound with a sequence of 114 gates (Sec.~\ref{sec:filter}).

\subsection{The cost of reaching a specified accuracy}

Once a target is reachable, how many calls does it need?
To produce a fraction of a step we shift the sampling positions of the \emph{known} controls.
This removes a fraction of the initial evolution and adds a fraction of the final one.
The resulting algorithm uses \(O(b^2\log(2b))\) calls for \(b=1+\log(1/\varepsilon)\) at fixed dimension and radius (Sec.~\ref{sec:powers}).

How special is a change of time?
A transformation of \(k\) gates may depend on all \(m=k(d^2-1)\) real coordinates of their generators.
We insert small rotations during a phase sweep to encode these variations.
For each fixed analytic target \(O(b^m)\) calls suffice.
For any prescribed finite Taylor order, a target agreeing with a half step through that order can still require this many, even with inverse access (Sec.~\ref{sec:analytic}).

Can forward calls also replace the inverses in amplitude amplification?
For an initial state \(s\), suppose \(Us\) has a component of norm at least \(\alpha\) in a known subspace of \(s^\perp\) of dimension at least two.
Preparing its direction with controls that preserve the starting ray requires \(\Omega(1/\alpha^2)\) queries.
Allowing the controls to mix directions gives the optimal \(\Theta(1/\alpha)\) at fixed dimension, radius and accuracy (Sec.~\ref{sec:amp}).

When does noise make inversion more costly than leaving the qubit alone?
On a small ball we find a range of isotropic losses in which every optimum uses the three-query, four-control layout of Fig.~\ref{fig:replay}.
As the loss increases, the optimum switches directly to idle (Sec.~\ref{sec:noise}).

\Needspace{14\baselineskip}
\section{Inversion by a phase sweep}\label{sec:inv}

\subsection{Forward access and uniform error}

A device has \(k\ge1\) repeatable gates \(U_i=e^{X_i}\) on \(\mathbb C^d\), \(d\ge2\), with
\(X_i=-iH_i\in\mathfrak g=\mathfrak{su}(d)\). We absorb the fixed time step into the Hamiltonian and remove its scalar part.
Unless specified otherwise, \(\|X_i\|\le r\), with \(0<r<\pi/d\), and \(\|\cdot\|\) is the operator norm.
We hold this log ball fixed as the tolerance decreases.
Its margin \(\pi/d-r\) controls the inversion rate and separates the eigenvalues used for fractional powers.
At \(r=\pi/2\) even a qubit half step has an error floor (Proposition~\ref{prop:endpoint}).

A program on this register is a \emph{positive word}
\[
 W(U)=C_N U_{i_N} C_{N-1}\cdots C_1 U_{i_1} C_0 .
\]
The rightmost factor acts first. Each of the \(N\) queries applies a full \(U_i\).
The indices and controls are fixed before execution, with no ancillas or intermediate measurements.
We allow the empty word.
Serial length counts both queries and controls.
Exact controls are arbitrary known unitaries, with adjacent controls fused.
For a finite alphabet each physical letter costs one site.
A \emph{signed word} also permits inverses at the cost of one letter of the same kind.

One word must work for all allowed inputs. We measure unitary error up to a global phase, which may depend on the input.
For \(A,B\) in \(G=\PU(d)=U(d)/U(1)\) we use the chord distance and its angular form \(p\),
\begin{equation}\label{eq:dist}
 \dist(A,B)=\min_{|z|=1}\|A-zB\|=2\sin\bigl(p(A,B)/2\bigr).
\end{equation}
Here \(p\) minimizes the largest absolute principal eigenangle of \(A^\dagger B\) over choices of phase.
Both metrics are bi-invariant.
Thus a bound on \(\|A-B\|\) for particular representatives, or lifts, also bounds \(\dist(A,B)\).
Integration along \(e^{(1-u)X+uY}\) gives \(p(e^X,e^Y)\le\|X-Y\|\) for skew-Hermitian \(X,Y\).
Indeed, the derivative of the exponential is an average of unitary translates of \(Y-X\), and we can bound the spherical angle traveled by each eigenvector of \(e^{-X}e^Y\).

When \(p(I,A)<\pi/2\), choose a lift with eigenangles in \((-\pi/2,\pi/2)\) and set
\[
 \ell(A)=\Log A-d^{-1}\tr(\Log A)I .
\]
Changing between such lifts adds a common angle, removed by subtracting the mean.
Thus \(\ell\) is continuous, \(\|\ell(A)\|\le2p(I,A)\), and \(\ell(e^{X_i})=X_i\).
We write \(\Ad_A X=AXA^{-1}\) and \(\ad_C X=[C,X]\).
We use trace distance for state preparation and mean infidelity for noisy channels, defined in Secs.~\ref{sec:amp} and~\ref{sec:noise}.
Let \(0<\varepsilon\le1\) and write \(b=1+\log(1/\varepsilon)\), using natural logarithms unless a base is indicated.

\subsection{Uniform local inversion and randomized global inversion}

On the full group every fixed sequence fails somewhere.
Randomizing one control moves the bad inputs, so each fixed gate is handled with high probability.

\Needspace{4\baselineskip}
\begin{theorem}\label{thm:reverse}
\textup{(a)} With exact controls, the minimum number of forward queries for uniform inversion of \(U=e^X\) on \(\|X\|\le r<\pi/d\) is
\(\Theta_{d,r}(b)\) as \(\varepsilon\downarrow0\).
At \(r=\kappa\pi/d\) with fixed \(0<\kappa<1\), \(O_\kappa(d^2\log(d/\varepsilon))\) queries and controls suffice.

\textup{(b)} For each \(\varepsilon,\beta\) a single distribution over words gives, for every fixed \(U\in SU(d)\),
\begin{equation}\label{eq:prob}
 \Pr\{\|W(U)-U^\dagger\|\le\varepsilon\}\ge1-\beta,\qquad 0<\beta<1,
\end{equation}
with \(dL-1\) queries and \(dL\) controls, where
\[
 L=\left\lceil 2d(d-1)/\beta\right\rceil
   \left\lceil\log_2(8/\varepsilon)\right\rceil .
\]
Both upper bounds hold in operator norm for \(U\in SU(d)\), and up to phase for arbitrary lifts.
At fixed \(d,\beta\) the order in \(b\) of the longest draw is optimal, even for projective error.
\end{theorem}

Each draw gives a coherent sequence with no success flag. On a successful draw the guarantee holds for every state.

\subsection{One phase sweep in every dimension}

For a qubit, a unitary with zero trace has opposite eigenvalues. Squaring it therefore gives a scalar.
For \(d\) levels the analogous configuration is a set of \(d\) equally spaced points on the unit circle.
Its characteristic polynomial has the form \(x^d-\omega\).
Our aim is to make the \(d-1\) intermediate coefficients small so that the \(d\)th power is close to \(\omega I\).

Let \(P\) project onto the last coordinate, \(Q=I-P\), and \(\zeta=e^{2\pi i/L}\).
One step consists of a phase on that coordinate, a known mixing gate \(R\), and a call to \(U\).
Introduce an extra scalar \(z\) for the calculation, with \(z=1\) for the circuit. Write
\[
 C_j=R(Q+\zeta^jP),\qquad
 B(z)=\prod_{j=0}^{L-1}UR(Q+z\zeta^jP),\qquad B=B(1),
\]
with factors in increasing order from the left.
Deleting the leftmost query as in Fig.~\ref{fig:replay} and using the known phase
\(\omega=(-1)^{d+L}(\det R)^L\) gives
\begin{equation}\label{eq:sweep}
 W(U)=\bar\omega\, C_0 (U C_1)\cdots(U C_{L-1}) B^{d-1},
 \qquad UW(U)=\bar\omega B^d .
\end{equation}
For \(d=L=2\) and \(R=\sigma_x\), this is exactly \(W_7\).
More generally, the rate is determined by the eigenvalues \(\lambda_i\) of the compression \(QURQ|_{\ran Q}\).
The reason is that setting \(z=0\) removes the last coordinate on every pass.
Cyclic symmetry and unitarity relate the coefficients of \(B(1)\) to those of \(B(0)\).

\Needspace{7\baselineskip}
\begin{lemma}\label{lem:compression}
For \(U\in SU(d)\) and \(n=d-1\),
\begin{equation}\label{eq:compression}
 \|B^d-\omega I\|\le
 2\left(\prod_{i=1}^n(1+|\lambda_i|^L)-1\right).
\end{equation}
\end{lemma}

\begin{proof}
Write
\[
 \det(xI-B(z))=\sum_{j=0}^{d}(-1)^j f_j(z)x^{d-j}.
\]
The coefficient \(f_j\) is the sum of the principal \(j\)-rowed minors, equivalently the trace of the \(j\)th exterior power.
In each of the \(L\) factors of \(B(z)\) only one column depends on \(z\), and it is linear in \(z\).
Every minor of a factor therefore has degree at most one.
Expanding minors of the product by Cauchy--Binet gives \(\deg f_j\le L\), independent of \(j\).

Replacing \(z\) by \(\zeta z\) cycles the factors, preserving the characteristic polynomial by \(\det(I+AB)=\det(I+BA)\).
Thus \(f_j(\zeta z)=f_j(z)\). Only powers divisible by \(L\) remain, giving
\[
 f_j(z)=a_j+b_j z^L.
\]
At zero, \(B(0)=(URQ)^L\).
In the decomposition \(\ran Q\oplus\ran P\), \(URQ\) has diagonal blocks \(QURQ|_{\ran Q}\) and zero, with zero upper right block.
Hence \(a_j=e_j(\lambda_1^L,\ldots,\lambda_n^L)\) for \(1\le j<d\), with \(e_j\) the elementary symmetric polynomial.

On the unit circle, complementary subsets of eigenvalues give
\(f_j(z)=\det B(z)\,\overline{f_{d-j}(z)}\).
Since \(\det B(z)=(-1)^{L-1}(\det R)^L z^L\), we have \(|b_j|=|a_{d-j}|\).
Thus \((-1)^d\det B=-\omega\) at \(z=1\).
The characteristic equation, with \(\|B\|=1\), yields
\[
 \|UW(U)-I\|=\|B^d-\omega I\|
 \le\sum_{j=1}^{d-1}|f_j(1)|\le2\sum_{j=1}^{d-1}|a_j|.
\]
Expanding the product proves \eqref{eq:compression}.
\end{proof}

For \(d=2\) this recovers the cyclic trace mechanism of quantum-walk revivals and robust phased pulses~\cite{Cedzich,Genov}.
Indeed, with \(R=\sigma_x\) the compression is the single entry \(U_{12}\), and the error bound is \(2|U_{12}|^L\).
In higher dimension we need all the compression eigenvalues to remain strictly inside the unit disk.

\subsection{The mixing gate}

\emph{A shift for the log ball.}
Take \(R=S\) to shift the basis cyclically by one position.
At \(U=I\), removing the final coordinate breaks the cycle, and the compressed shift vanishes after \(n=d-1\) steps.
We need a bound that remains strict all the way to \(r<\pi/d\).
For a unit compression eigenvector \(v\) the line angle \(\arccos|\langle v,Sv\rangle|\) is at least \(\pi/d\).
Indeed the Hermitian part of any phase times the truncated shift is diagonally similar to the tridiagonal matrix with off-diagonals \(1/2\) and zero diagonal.
Its sine eigenvectors give top eigenvalue \(\cos(\pi/d)\).
Also \(\Re U\ge\cos r\,I\), so \(USv\) lies within angle \(r\) of \(Sv\).
As \(QUSv=\lambda_i v\), it follows that
\[
 \arccos|\lambda_i|=\arccos|\langle v,USv\rangle|
 \ge \arccos|\langle v,Sv\rangle|-r\ge\pi/d-r.
\]
For small \(r\) there is a second useful estimate.
Writing \(A=QUSQ\) and \(A_0=QSQ\), both contractions, telescoping gives
\(\|A^n\|=\|A^n-A_0^n\|\le n\|U-I\|\le nr\).
Together the two estimates yield
\begin{equation}\label{eq:rho}
 |\lambda_i|\le\rho=\min\{\cos(\pi/d-r),(nr)^{1/n}\}<1 .
\end{equation}
It suffices to take \(\rho^L\le\varepsilon/(4n)\) in \eqref{eq:compression}.
The resulting \(L=O_{d,r}(b)\) proves the local upper bound.
At fixed fractional margin Appendix~\ref{app:dimension} improves the bound on \(1-\max_i|\lambda_i|\) to order at least \(1/d\).

\emph{One draw for the full group.}
Draw \(R\) once from Haar measure on \(U(d)\) and reuse it throughout \eqref{eq:sweep}.
For each \(U\), \(UR\) is Haar.
By the one-row truncation law~\cite{Zyczkowski} (see also~\cite[Theorem~1.2]{Killip}), the joint density of the \(n\) eigenvalues on the unit polydisk is \(\pi^{-n}|\Delta(\lambda)|^2\) with respect to product area measure, where \(\Delta\) is the Vandermonde determinant.
Expanding both determinants and integrating over phases leaves only identical permutations.
The radii therefore have the law of independent variables of densities \(2j x^{2j-1}\) on \([0,1]\), \(1\le j\le n\), in random order.
For \(S_K=\sum_i|\lambda_i|^K\),
\[
 \mathbb E S_K=\sum_{j=1}^n\frac{2j}{2j+K}\le\frac{d(d-1)}K .
\]
With \(K=\lceil2d(d-1)/\beta\rceil\), Markov's inequality gives \(S_K\le1/2\) except with probability at most \(\beta\).
Put \(h=\lceil\log_2(8/\varepsilon)\rceil\) and \(L=Kh\).
On this event \(S_L\le S_K^h\le\varepsilon/8\), so \eqref{eq:compression} gives error at most \(2(e^{S_L}-1)\le\varepsilon/2\).
A scalar on \(R\) cancels against \(\bar\omega\) in \eqref{eq:sweep}.
Normalize \(R\) to determinant one, then round on an \(SU(d)\) net of mesh \(\varepsilon/(2dL)\).
The phase \(\omega\) is now fixed and the \(dL\) occurrences cost at most \(\varepsilon/2\) by telescoping.

\emph{Refocusing.}
Restoring the omitted query gives a nonempty word approximating identity.
Conversely, cyclically shifting a one-input refocusing word to start with \(U\) and deleting that call gives an inverter with the same error.
The recursive Weyl schedule~\cite[Eqs.~(8)--(14)]{Sardharwalla} uses \(d^2\) copies at each of \(\log_2 b+O_{d,\beta}(1)\) levels after entering a fixed neighborhood.
At fixed dimension and confidence the sweep reduces the sufficient length from \(O(b^{\log_2(d^2)})\) to \(O(b)\).

\subsection{The obstruction to a uniform global inverse}\label{sec:lower}

On an embedded two-level subgroup each occurrence of \(U\) contributes one unit to the winding number of \(UW(U)\).
A map uniformly close to scalars has winding number zero, so every fixed word has a point of constant error.
Along a translated Pauli arc through that point, entries of the conjugation action are trigonometric polynomials of degree linear in the query count.
Interpolation limits how small the error can be on a set of angles of fixed positive length.
The local ball supplies such an arc directly.
For a randomized word, averaging selects a draw that succeeds on a fixed fraction of the subgroup.
Appendix~\ref{app:inverselower} gives the argument.

\section{What the controls let us implement}\label{sec:model}

Rotating an entire inverter by a common change of basis preserves its worst error on a log ball.
Can we reduce independent control errors to one such rotation?

\subsection{Stationary errors and compatible rotations}

The control alphabet consists of nominal gates
\(B=(B_1,\ldots,B_l)\) and a possibly empty trusted list \(T=(T_1,\ldots,T_a)\).
Throughout Secs.~\ref{sec:model} and~\ref{sec:centers} we assume that the \(B_j\) alone generate a dense subgroup of \(G=\PU(d)\).
The trusted gates are exact. The actual device belongs to the compact set
\begin{equation}\label{eq:promise}
 \begin{aligned}
 \mathcal D_\delta=\bigl\{P=(U_1,\ldots,U_k,B',T):\;&
      U_i=e^{X_i},\ B'_j=e^{Y_j}B_j,\\
 &X_i,Y_j\in\mathfrak g,\ \|X_i\|\le r,\ \|Y_j\|\le\delta\bigr\}.
 \end{aligned}
\end{equation}
Each \(Y_j\) is fixed across repetitions. We require uniform accuracy over this full product.
A target \(F(P)\in G\) may depend on the entire device.
Write \(g\cdot P\) for simultaneous conjugation of all entries by \(g\in G\).
A rotation is compatible at \(P\) when \(g\cdot P\in\mathcal D_\delta\).
In particular, it fixes the trusted gates projectively.

An intermediate change of basis cancels between every pair of adjacent gates.
Consequently every word, even one allowed to use inverses, satisfies
\begin{equation}\label{eq:covariance}
 W(g\cdot P)=gW(P)g^{-1}.
\end{equation}
We call a target \emph{covariant} if it satisfies this identity for all compatible rotations.
For example, a half step is covariant. A filter that keeps the \(z\) component of a qubit Hamiltonian is covariant if \(Z\) is trusted, but generally fails the test when everything can drift.

\subsection{Reachability and the cost of an uncertain reference}

For a target \(F(U)\) of the inputs alone, let \(E_Q^{\rm ex}(F)\) be the infimum of uniform projective error with at most \(Q\) forward queries and arbitrary exact controls.
Write \(E_Q^{\rm dr}(F)\) for the corresponding infimum over the physical alphabet on \(\mathcal D_\delta\).
Both quantities allow any finite number of controls.
Let \(H\) consist of the rotations connected to the identity through rotations that fix each \(T_i\) in \(G\).
With no trusted gates, \(H=G\).

\Needspace{12\baselineskip}
\begin{theorem}\label{thm:closure}
There is a \(\delta_*>0\) depending only on \(d,B\) such that, for \(0\le\delta\le\delta_*\), the uniform limits of positive words on \(\mathcal D_\delta\) are exactly the continuous covariant maps into \(G\).

For \(0<\delta\le\delta_*\) and a continuous target \(F(U)\) of the inputs alone, arbitrary accuracy is possible precisely when
\[
 F(h\cdot U)=hF(U)h^{-1}\qquad(h\in H).
\]
For every such target and every integer \(Q\ge0\),
\begin{equation}\label{eq:querytransfer}
 \boxed{E_Q^{\rm dr}(F)=E_Q^{\rm ex}(F).}
\end{equation}
\end{theorem}

Thus even a short inverter retains its full accuracy in the sense of infima.
The additional cost is in control pulses (Sec.~\ref{sec:rates}).

\subsection{Best accuracy for a laboratory target}

If \(F\) fails the covariance test, how closely can it be approximated?
Bring all compatible devices back to the coordinates of \(P\).
There is then one circuit output \(W(P)\), but a set of required outputs.
Its smallest enclosing ball measures the conflict,
\begin{align}
 \mathcal Y(P)&=\{g^{-1}F(g\cdot P)g:\ g\cdot P\in\mathcal D_\delta,\ g\in G\},\label{eq:fibre}\\
 \rad \mathcal Y(P)&=\min_{c\in G}\max_{y\in\mathcal Y(P)}\dist(c,y).\notag
\end{align}
Write \(\rad_p\) for the corresponding angular radius.
A midpoint suffices for two outputs. The general radius is the analogue of the radius of information in optimal recovery~\cite{Hinrichs}.
The challenge is to attain it on all orbits with one circuit.

\Needspace{12\baselineskip}
\begin{theorem}\label{thm:radius}
For \(0\le\delta\le\delta_*\) let \(F:\mathcal D_\delta\to G\) be continuous.
If the largest enclosing radius measured in angle is \(R=\sup_P\rad_p\mathcal Y(P)<\pi/4\), then
\begin{equation}\label{eq:minimax}
 \inf_{W\ {\rm positive}}\ \sup_{P\in\mathcal D_\delta}
 \dist(W(P),F(P))=\sup_{P\in\mathcal D_\delta}\rad\mathcal Y(P)=2\sin(R/2).
\end{equation}
In particular, this formula holds for each fixed continuous target on \(\mathcal D_{\bar\delta}\) restricted to all sufficiently small drift radii \(\delta\le\bar\delta\).
\end{theorem}

The bound on \(R\) concerns only the spread within each orbit.
By \eqref{eq:covariance}, \(W(P)\) must approximate every point of \(\mathcal Y(P)\), giving the lower bound at any drift.
For small drift all compatible rotations approach identity uniformly.
Otherwise a subsequential limit would commute with the dense nominal tuple and so lie in the trivial center of \(G\).
Uniform continuity then gives \(R\to0\) for each fixed target.
For the upper bound we must choose near-optimal centers continuously and consistently across devices.

\section{From relative calibration to a physical sequence}\label{sec:centers}

The controls play two roles. To execute an accurate rotation we need only a common frame \(V\) for all corrected pulses.
But \(V\) may tilt a trusted axis, and a laboratory filter must respect that axis.
We therefore choose a frame \(S\in H\) that preserves the trusted gates and puts equivalent devices in the same coordinates.
The raw pulses let us implement the relative rotation \(\Delta=V^{-1}S\) without estimating either frame.

\subsection{Relative calibration}

\Needspace{7\baselineskip}
\begin{lemma}\label{lem:frame}
Fix a projectively dense finite nominal tuple \(B\) and \(\gamma>0\).
For sufficiently small \(\delta\), any finite list of ordinary controls \(C\) can be realized by positive words in \(B'\) within angle \(\eta>0\) of \(VCV^{-1}\), with the same \(V\) for every control and \(p(I,V)\le\gamma\).
The words are chosen uniformly over \(B'\). The frame \(V=V(B')\) can be fixed independently of the requested list and tolerance.
The cost per control is \(O_{d,B,\gamma}((1+\log(1/\eta))^{O(\log d)})\) letters at small \(\eta\).
\end{lemma}

\begin{proof}
Starting from \(B'\), we first approximate a fixed dense tuple \(D\) of phases, swaps and two-level Hadamards to a constant accuracy.
The essential step is a substitution on this tuple, constructed in Appendix~\ref{app:calibration}.
It replaces each letter by a positive word of at most \(N\) letters. This substitution fixes the nominal tuple \(D\) and transforms infinitesimal left errors \(E_j\) into
\begin{equation}\label{eq:coboundary}
 E'_j=(I-\Ad_{D_j})K(E)
\end{equation}
with the same linear \(K\) for every output.
To see why this particular error is useful, write \(K=K(E)\) and expand
\[
 e^K D_j e^{-K}D_j^{-1}
   =I+K-D_jKD_j^{-1}+O(\|K\|^2).
\]
Undoing this common conjugation cancels the linear error \eqref{eq:coboundary}.
For small maximum log error \(s\), Taylor expansion gives
\[
 s_{\rm new}\le A s^2,\qquad p(I,e^K)\le A s
\]
for a fixed \(A\ge1\).
Products commute with simultaneous conjugation, so we can iterate in the new frame.
If \(As_0\le1/2\), then \(As_j\le2^{-2^j}\) and \(s_{j+1}\le s_j/2\).
The frames converge to a common \(V\), with remaining angle at stage \(j\) at most \(A\sum_{l\ge j}s_l\le2As_j\).

Fix \(s_0\) small enough for this construction and for \(2As_0\le\gamma\).
Positive nominal words in \(B\) approximate \(D\) to angle below \(s_0/4\), since by compact recurrence the inverse of each generator is in the closure of its positive powers.
If the longest such word has length \(M\), take \(M\delta\le s_0/4\).
The actual starting log errors are then at most \(s_0\) by the triangle inequality and the bound on \(\ell\).

A nominal Solovay--Kitaev word~\cite[Theorem~1]{Dawson} has length polynomial in \(\log(1/\eta)\).
The doubly exponential decay of \(s_j\) makes \(j=\log_2\log(1/\eta)+O(1)\) rounds sufficient even after summing the letter errors.
Since \(N\) is polynomial in \(d\), the factor \(N^j\) gives the stated exponent (Appendix~\ref{app:framecost}).
\end{proof}

For a target that respects \emph{all} rotations of the inputs, this already suffices.
In the new coordinates each \(U_i\) becomes \(V^{-1}U_iV\).
An ideal word applied to those inputs produces \(V^{-1}F(U)V\) to the original tolerance, which in laboratory coordinates is the required output.
This argument also transfers the projective guarantee of Theorem~\ref{thm:reverse}(b) to each fixed device, since \(V\) is independent of the random draw.

\subsection{Using the original pulses as inputs}\label{sec:signals}

Corrected pulses give accurate rotations in \(V\). The raw pulses reveal their offsets relative to that frame.
For instance, a synthesized \(B_j^{-1}\) followed by \(B'_j\) gives the small residual \(V^{-1}B'_j V B_j^{-1}\) in ideal internal coordinates.

Choose \(0<\gamma<\pi/(8d)\) and \(\delta\le\gamma\) within Lemma~\ref{lem:frame}.
We design one sequence for all \(V\) with \(p(I,V)\le\gamma\), using the signal tuple
\begin{equation}\label{eq:signals}
 s(P,V)=\left(
   (\Ad_{V^{-1}}X_i)_i,\
   (\ell(V^{-1}B'_jV B_j^{-1}))_j,\
   (\ell(V^{-1}T_i V T_i^{-1}))_i
 \right).
\end{equation}
The three groups give the input generators, the residuals of the drifting controls and the orientation of the trusted controls, all in the internal frame.
The nominal inverses remove the large known rotations.
A signal exponential uses one actual letter and at most one internal nominal inverse.
The last two groups have log norms at most \(2(2\gamma+\delta)\le6\gamma<\pi/d\).

An immediate consequence is that one can reverse even the \emph{actual} control pulses.

\Needspace{7\baselineskip}
\begin{corollary}\label{cor:signed}
For sufficiently small drift, positive and signed words have the same uniform closure as maps \(\mathcal D_\delta\to G\).
A signed word with \(L_+\) positive and \(L_-\) negative letters, including \(Q_+\) forward and \(Q_-\) inverse input queries, can be simulated to error \(\varepsilon\) using at most
\[
 \begin{aligned}
 &Q_++O_{d,r}\bigl(Q_-\log(eQ_-/\varepsilon)\bigr)
 &&\text{input queries},\\
 &L_++L_-\,\polylog(eL_-/\varepsilon)
 &&\text{total sites}
 \end{aligned}
\]
at fixed data. Terms with a zero prefactor are taken as zero.
\end{corollary}

\begin{proof}
Keep positive letters and apply Theorem~\ref{thm:reverse}(a) to inverse inputs in the common frame.
For a control of actual value \(D'\) and nominal value \(D\), including \(D'=D\), write
\[
 V^{-1}(D')^{-1}V=D^{-1}\bigl(V^{-1}D'V D^{-1}\bigr)^{-1}.
\]
The bracket is a signal whose sweep uses only controls.
Divide \(\varepsilon/3\) equally within each nonempty group of inverse inputs and inverse controls.
The sweeps need \(O(L_-\log(eL_-/\varepsilon))\) sites.
Split the remaining third equally among their internal rotations and apply Lemma~\ref{lem:frame}.
The bounds follow by telescoping.
\end{proof}

\subsection{What the signals determine}

Our next step uses separation of signals, as in ensemble control~\cite{Ensemble}.

\Needspace{4\baselineskip}
\begin{lemma}\label{lem:continuous}
Let \(K\) be compact in a product of log balls of radii strictly below \(\pi/d\).
Given positive access to \(e^{s_j}\) and exact ordinary controls, every \(e^{J(s)}\) with \(J:K\to\mathfrak g\) continuous is uniformly approximable by positive words.
\end{lemma}

\begin{proof}
With signed access, the generators whose flows at all real times are approximable form a closed real Lie algebra.
Sums follow by the product formula, and brackets from
\(e^{hA}e^{hB}e^{-hA}e^{-hB}=I+h^2[A,B]+O(h^3)\)
uniformly on bounded sets.
Use \(n\) repetitions at \(h=\sqrt{|t|/n}\), exchanging \(A,B\) for \(t<0\).
The accumulated remainder is \(O(|t|^{3/2}/\sqrt n)\).

Conjugating a constant flow supplies \(\Ad_{e^{s_j}}A\).
Constant adjoints span \(\operatorname{End}_{\mathbb R}(\mathfrak g)\)~\cite{Janzing}, since their span complexifies to the full matrix algebra by irreducibility and Burnside's theorem.
Thus we can put any entry of \(\Ad_{e^{s_j}}\) along any fixed direction.
Brackets multiply these entries, since \([fA,gB]=fg[A,B]\) and \([\mathfrak g,\mathfrak g]=\mathfrak g\).
The entries separate points by faithfulness on \(G\) and the log chart.
Stone--Weierstrass gives continuous coefficients, and Theorem~\ref{thm:reverse}(a) replaces the finitely many inverses in each approximation by positive words to any required total accuracy.
\end{proof}

On a star-shaped set of logarithms \(K\) about zero, this lemma gives \emph{every} continuous \(G\)-valued map \(f\).
Indeed the path from \(f(0)\) to \(f(x)\) through \(f(tx)\) can be divided into uniformly short pieces.
Choose \(n\) by uniform continuity so that consecutive values differ by angle below \(\pi/2\).
Then
\begin{equation}\label{eq:radial}
 \begin{aligned}
 J_j(x)&=\ell\bigl(f(jx/n)f((j-1)x/n)^{-1}\bigr),\\
 f(x)&=e^{J_n(x)}\cdots e^{J_1(x)} f(0).
 \end{aligned}
\end{equation}
This avoids taking a single logarithm of the target on its whole domain.
In particular, with exact controls all continuous targets on the input balls are attainable in the limit.

Now we need coordinates that keep the angle between pulses but discard any common rotation that preserves the trusted gates.
For example, rotating all pulses about a trusted \(z\) axis must leave these coordinates unchanged.
\Needspace{7\baselineskip}
\begin{lemma}\label{lem:slice}
For sufficiently small \(\delta\) depending only on \(d,B\), the actual library admits a continuous frame \(S=S(B')\in H\) near identity and residuals \(w_j\in\mathfrak g\).
Define
\begin{equation}\label{eq:orbitcoordinates}
 S^{-1}B'_j S=e^{w_j}B_j,\qquad x(P)=\bigl((\Ad_{S^{-1}}X_i)_i,w\bigr).
\end{equation}
A compatible \(g\) takes \(S\) to \(gS\) and leaves \(w\) fixed.
Two devices are related by a compatible rotation exactly when their coordinates \(x(P)\) agree.
The set \(\mathcal K\) of these coordinates is compact and star-shaped about zero.
\end{lemma}

The construction uses a linear projection followed by a small nonlinear correction.
Let
\[
 \mathfrak h=\{C\in\mathfrak g:\Ad_{T_i}C=C\ \text{for all }i\},\qquad
 L_B C=((I-\Ad_{B_j})C)_j .
\]
An infinitesimal change of frame \(C\in\mathfrak h\) contributes \(L_B C\) to the offsets.
We choose \(w\) perpendicular to \(L_B\mathfrak h\) in the Hilbert--Schmidt inner product.
Appendix~\ref{app:slice} solves the resulting equations near identity and checks that the coordinates can shrink along a straight line within the promise.

\subsection{One program on the space of devices}\label{sec:centerproof}

\begin{proof}[Proof of Theorem~\ref{thm:closure}]
Uniform limits of words are continuous and obey \eqref{eq:covariance}.
Conversely, for a continuous covariant \(F\), put
\[
 f(x(P))=S^{-1}F(P)S .
\]
This is well defined by Lemma~\ref{lem:slice}. Its graph is the continuous image of the compact device set, hence \(f\) is continuous.
Use \eqref{eq:radial} to factor \(f\) on \(\mathcal K\).

The circuit runs in the frame \(V\) of Lemma~\ref{lem:frame}, whereas \(f\) is expressed in the frame \(S\).
The original control pulses supply the rotation \(\Delta=V^{-1}S\) between them.
Indeed, suppose two pairs \((P,V),(P',V')\) have the same control and trusted signals in \eqref{eq:signals}.
Exponentiating and restoring the nominal factors gives
\[
 (V^{-1}\cdot B',V^{-1}\cdot T)
  =((V')^{-1}\cdot B'',(V')^{-1}\cdot T),
\]
where \(B''\) denotes the actual library of \(P'\).
Thus \(g=V'V^{-1}\) relates the two control tuples.
Taking every input equal to \(I\) makes this a compatible rotation, so Lemma~\ref{lem:slice} gives \(S(B'')=gS(B')\) independently of the actual inputs.
It follows that \(\Delta\) and \(w\) depend only on these signals.
They are continuous functions of the signals by the same compact-graph argument.

Now \(x(P)\) is obtained from the first group of signals by conjugating with \(\Delta^{-1}\) and appending \(w\).
The required output in the internal frame is
\[
 V^{-1}F(P)V=\Delta f(x(P))\Delta^{-1}.
\]
Here \(\Delta\) is near identity, so \(\Delta^{\pm1}=e^{\pm\ell(\Delta)}\).
Each exponential, including the increments in \eqref{eq:radial}, is a continuous function of the signals with a continuous generator.
Lemma~\ref{lem:continuous} implements them with exact internal rotations to total error \(\tau\).
Expand the signals as in \eqref{eq:signals}, then approximate the \(M\) internal rotations to error \(\tau/\max(1,M)\) each by Lemma~\ref{lem:frame}.
Comparing with ideal rotations in the actual common frame puts all the ideal signals exactly in the promised set.
The total error is at most \(2\tau\) by telescoping.

For input-only targets and positive drift, every \(h\in H\) sufficiently near identity is compatible at the nominal library.
These rotations generate \(H\), so covariance forces \(H\)-equivariance on the full input ball.
Conversely all compatible \(g\) belong to \(H\) by Lemma~\ref{lem:slice}.

Finally take any exact-control word with at most \(Q\) queries.
Replace each control \(A\) by an implementation of \(\Delta A\Delta^{-1}\) in the internal frame using only the last two groups of signals.
In laboratory coordinates the resulting control approximates \(SAS^{-1}\).
The whole word therefore acts on the rotated inputs \(S^{-1}\cdot U\), followed by conjugation of its output by \(S\).
Since \(S\in H\), the worst error for an equivariant target increases by at most the sum of the control tolerances.
No additional input query is used.
Conversely fixing \(B'=B\) in any physical word gives an exact-control competitor with the same queries.
Taking infima proves \eqref{eq:querytransfer}.
\end{proof}

\begin{proof}[Proof of the upper bound in Theorem~\ref{thm:radius}]
In the coordinates of Lemma~\ref{lem:slice} the required outputs form the set
\begin{equation}\label{eq:inclusion}
 \mathcal R_{x(P)}
  =\{S(P')^{-1}F(P')S(P'):\ x(P')=x(P)\}
  =S(P)^{-1}\mathcal Y(P)S(P),
\end{equation}
where \(S(P)\) abbreviates the frame of its actual library.
The last equality follows because all preimages are related by compatible rotations.
The graph of \(\mathcal R\) is compact.

Take \(R<q<\pi/4\). At each \(x\) choose a center within angle strictly less than \(q\) of every required output.
By compactness each choice remains valid in a neighborhood.
On overlaps we can join two valid centers by a short arc that stays in every required ball.
A partition of unity then gives a continuous choice \(C(x)\) with error at most \(q\) (Appendix~\ref{app:centers}).
The map \(S C(x(P)) S^{-1}\) is continuous and covariant, so Theorem~\ref{thm:closure} gives positive approximations.
Let \(q\) decrease to \(R\) and use \eqref{eq:dist}.
\end{proof}

\subsection{Linear transformations allowed by the reference}

For linear transformations the symmetry test reduces to linear equations on the generator.
\Needspace{8\baselineskip}
\begin{corollary}\label{cor:linear}
For one input and sufficiently small positive drift, a fixed real-linear \(L:\mathfrak g\to\mathfrak g\)
admits uniform approximation of \(e^{LX}\) to arbitrary accuracy exactly when
\begin{equation}\label{eq:commute}
 [L,\ad_C]=0\qquad\text{for all } C\in\mathfrak g
 \text{ with }\Ad_{T_i}C=C\text{ for every }i .
\end{equation}
Without trusted controls these maps are exactly \(L=tI\), \(t\in\mathbb R\).
\end{corollary}
\begin{proof}
Take \(h=e^{uC}\) with \(C\in\mathfrak h\).
Taking \(X\) to \(vX\), covariance gives
\(e^{vL(\Ad_h X)}=h e^{vLX}h^{-1}\) projectively.
Both sides lift continuously to the identity at \(v=0\) with determinant one.
Differentiation at \(v=0\) gives \(L\Ad_h=\Ad_h L\).
Differentiating this identity at \(u=0\) gives \eqref{eq:commute}.
Conversely, exponentiating \eqref{eq:commute} gives equivariance for every \(e^{uC}\), hence for \(H\).
Apply Theorem~\ref{thm:closure}.
Finally the complexified adjoint representation is irreducible since its invariant subspaces are ideals of \(\mathfrak{sl}_d(\mathbb C)\).
Schur's lemma leaves only real scalars on the real form.
\end{proof}

An irreducible trusted list has zero Lie algebra commutant and allows every \(L\) with the dense drifting library.
For a qubit a single trusted \(Z=\sigma_z\) allows projection onto \(iZ\) and forbids projection onto \(i\sigma_x\).
The nonlinear target \(F(e^X,e^Y)=\exp(t[X,Y])\) is covariant under all changes of frame and can be synthesized without a trusted axis.
Corollary~\ref{cor:analyticdrift} gives polynomial length in \(b\) for the admissible linear maps and this commutator.
For an incompatible projection we can instead compute the positive error floor.

\section{Time rescaling and laboratory filtering}\label{sec:filter}

A change of duration acts equally on all parts of the generator.
To change only a chosen interaction, decompose the system into the two eigenspaces of a Hermitian involution \(Z_0\) with both signs present.
The maps
\[
 \Pi_\pm X=\tfrac12(X\pm Z_0XZ_0)
\]
retain the within-sector and between-sector couplings, respectively.
Give the two parts gains \(t_+,t_-\), so that the target generator is
\begin{equation}\label{eq:gains}
 L X=t_+\Pi_+X+t_-\Pi_-X=\mu X+\lambda\Ad_{Z_0}X,\qquad
 \mu=\tfrac{t_++t_-}{2},\quad\lambda=\tfrac{t_+-t_-}{2}.
\end{equation}
A trusted \(Z_0\) permits both gains to be chosen freely by Corollary~\ref{cor:linear}.
The term \(\mu X\) rescales time in any frame. Only the reflection \(\Ad_{Z_0}X\) depends on the laboratory axis.
When \(|\mu|\ge|\lambda|\cos(2\delta)\), one can choose an input for which two indistinguishable tilts of the axis give commuting generators at maximum separation.
Exponentiation then preserves this separation up to the angular cutoff below.

\Needspace{8\baselineskip}
\begin{theorem}\label{thm:filter}
Fix \(0<r<\pi/d\). For sufficiently small \(0<\delta<\pi/(2d)\), the following holds.
Assume \(|\mu|\ge|\lambda|\cos(2\delta)\), which includes \(t_+t_-\ge0\), and
\(\theta=|t_+-t_-|r\sin(2\delta)\le\pi/2\).
With no trusted control the optimum over all finite nominal alphabets is
\begin{equation}\label{eq:floor}
 \inf_B\inf_W\sup_{\|X\|\le r,\,B'}
 \dist\bigl(W(e^X,B'),e^{LX}\bigr)=2\sin(\theta/4).
\end{equation}
One fixed alphabet suffices for every excess tolerance.
\end{theorem}

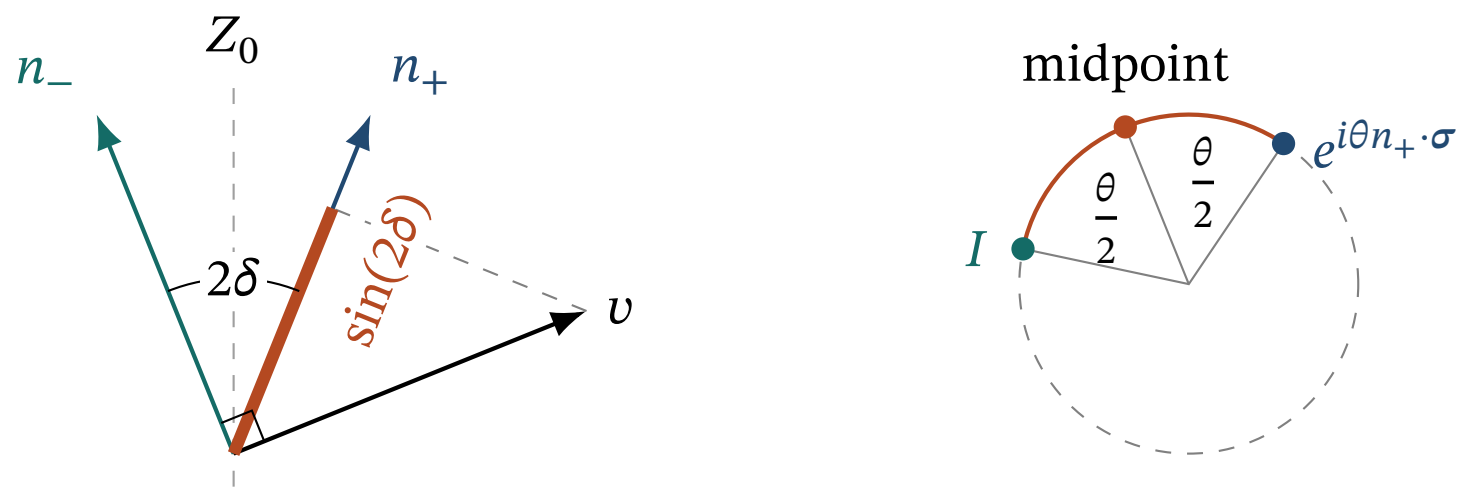
\begin{figure}[!htbp]
\centering
\begin{tikzpicture}[>=Latex,scale=.95,font=\small]
\begin{scope}[shift={(-3.7,0)}]
 \coordinate (o) at (0,0);
 \draw[gray!75,dashed] (0,-.23)--(0,2.59) node[above,black] {\(Z_0\)};
 \draw[->,tealA,thick] (o)--(112:2.55) node[above left] {\(n_-\)};
 \draw[->,navy,thick] (o)--(68:2.55) node[above right] {\(n_+\)};
 \draw[->,black,thick] (o)--(22:2.65) node[right] {\(v\)};
 \draw[gray,dashed] (22:2.65)--(68:1.841);
 \draw[accent,line width=2.3pt] (o)--(68:1.841);
 \node[accent,rotate=68,fill=white,inner sep=1pt] at (1.05,1.28) {\(\sin(2\delta)\)};
 \draw (68:1.22) arc (68:112:1.22);
 \node[fill=white,inner sep=1pt] at (0,1.23) {\(2\delta\)};
 \draw (112:.23)--++(22:.23)--(22:.23);
 \node at (.5,-.65) {\textbf{a}\quad Input and candidate axes};
\end{scope}
\begin{scope}[shift={(2.95,1.18)}]
 \draw[gray,dashed] (0,0) circle (1.18);
 \coordinate (a) at (168:1.18);
 \coordinate (b) at (56:1.18);
 \coordinate (c) at (112:1.18);
 \draw[thick,accent] (a) arc (168:56:1.18);
 \draw[gray] (a)--(0,0)--(b);
 \draw[gray] (0,0)--(c);
 \fill[tealA] (a) circle(2.3pt) node[left=3pt] {\(I\)};
 \fill[navy] (b) circle(2.3pt) node[right=2pt] {\(e^{i\theta n_+\cdot\mathbfit{\sigma}}\)};
 \fill[accent] (c) circle(2.3pt) node[above=3pt,black] {midpoint};
 \node at (141:.74) {\(\frac\theta2\)};
 \node at (82:.72) {\(\frac\theta2\)};
 \node at (.12,-1.83) {\textbf{b}\quad Outputs in one frame};
\end{scope}
\end{tikzpicture}
\caption{Two indistinguishable orientations for the plus filter at positive gain.
The same input direction \(v\) has zero projection on one axis and projection of length \(\sin(2\delta)\) on the other (orange segment).
The pulled-back targets lie on a one-parameter subgroup, drawn as a circle.
Their angular separation \(\theta\) forces error at least \(\theta/2\) on one device.
Angles are enlarged for clarity.}\label{fig:tilt}
\end{figure}

Equal gains give time rescaling and zero limiting error.
Setting either gain to zero gives a projection with the other gain.
The two-level construction in Fig.~\ref{fig:tilt} provides the lower bound.
The upper bound uses just one additional label with a reduced weight.

\begin{proof}[Proof of the error formula]
Choose one line of each sign and use Pauli matrices on their span, zero on its complement.
Here \(Z_0\) restricts to \(\sigma_z\). Write \(s=\sin\delta,\ c=\cos\delta\).
Conjugate all nominal labels and the same input \(X_*=ir\,v\cdot\mathbfit{\sigma}\) by either
\(g_\pm=e^{\pm i\delta\sigma_y/2}\).
Every resulting label is allowed. The path conjugating a label has speed at most \(\delta\) over unit time.
Relative to the nominal label it has determinant one and stays within angle \(\delta<\pi\), so the continuous principal logarithm is traceless.
Pulling both devices back gives an identical word value, while the two target axes are \(n_\pm=(\pm s,0,c)\).

For the plus projection take \(v=(c,0,s)\), perpendicular to \(n_-\).
Its projection on \(n_+\) has length \(2sc\).
For the general lower bound we want the two pulled-back generators to commute, so that their separation is preserved on exponentiation.
Write \(v=(x,0,z)\), \(x^2+z^2=1\), and put \(\kappa=\cos(2\delta)\).
Conjugation by an axis \(n\) acts as the half turn \(v\mapsto2(n\cdot v)n-v\).
Thus the two generator vectors, with the common factor \(ir\) suppressed, are
\[
 u_\pm=\bigl((\mu-\lambda\kappa)x,0,(\mu+\lambda\kappa)z\bigr)
       \ \pm\ \lambda\sin(2\delta)(z,0,x).
\]
When \(\lambda=0\) the lower bound is zero.
Otherwise \(\mu\ne0\), and the hypothesis on the gains lets us choose
\[
 x^2=\frac{\mu+\lambda\kappa}{2\mu},\qquad
 z^2=\frac{\mu-\lambda\kappa}{2\mu}.
\]
Then \((\mu-\lambda\kappa)x^2=(\mu+\lambda\kappa)z^2\), so the two vectors are collinear.
The relative target has extreme eigenangles \(\pm r\|u_+-u_-\|_2=\pm\theta\).
Since \(2\theta\le\pi\), the projective angle between the targets is \(\theta\).
Halving this angle and converting to a chord gives the lower bound for every alphabet.

For the upper bound include a label nominally \(Z_0\) alongside a fixed dense tuple.
Write its actual value as \(A=e^Y Z_0\).
Keep the common term in \eqref{eq:gains} and reduce the weight of the uncertain term,
\begin{equation}\label{eq:surrogate}
 M_A(X)=\mu X+\lambda\kappa\Ad_A X.
\end{equation}
To verify the choice of weight put \(D=i\Ad_{Z_0}X\). This is Hermitian, and
\[
 \|M_A(X)-LX\|=|\lambda|\,\|D-\kappa e^YDe^{-Y}\|.
\]
For any unit vector \(v\), set \(w=e^{-Y}v\) and \(P_v=vv^\dagger\). The matrix element of this difference is bounded by
\[
 \begin{aligned}
 |v^\dagger(D-\kappa e^YDe^{-Y})v|
 &\le\|D\|\,\|P_v-\kappa P_w\|_1\\
 &=\|D\|\sqrt{(1-\kappa)^2+4\kappa(1-|\langle v,w\rangle|^2)}.
 \end{aligned}
\]
Indeed the two eigenvalues on the span have sum \(1-\kappa\) and product \(-\kappa(1-|\langle v,w\rangle|^2)\), allowing a zero eigenvalue for coincident lines.
As \(\Re\langle v,w\rangle\ge\cos\delta\), the expression under the root is bounded by
\[
 (1-\kappa)^2+4\kappa\sin^2\delta
 =(\kappa-\cos(2\delta))^2+\sin^2(2\delta).
\]
Choosing \(\kappa=\cos(2\delta)\) and taking the supremum over \(v\) gives generator error at most \(\theta/2\).
Exponentiation therefore costs at most \(2\sin(\theta/4)\) in chord distance.
The surrogate is continuous and covariant in the actual pair \((U,A)\).
Theorem~\ref{thm:closure} therefore permits arbitrary accuracy.
\end{proof}

At fixed gains the leading error is \(|t_+-t_-|r\delta+O_{r,t_+,t_-}(\delta^3)\).
Section~\ref{sec:rates} bounds the circuit length needed to approach this floor.

\subsection{One trusted pulse at finite precision}

For a qubit take \(Z_0=\sigma_z\), \(r=\delta=10^{-3}\), and unit gain.
The lower-bound construction alone gives chord error greater than \(9.9999\times10^{-7}\) for any fully drifting alphabet.
With a trusted \(Z=Z_0\) and just one drifting pulse \(D\) nominally
\(D_0=\sqrt{3/8}\,I-i\sqrt{5/8}\,\sigma_x\), the plus filter uses \(26+50+38=114\) sites.
The counts are for \(U,D,Z\), respectively, and the uniform bound is
\[
 \dist(W,e^{\Pi_+ X})<7.59375\times10^{-7}.
\]
The nominal angle \(\beta_0\) is chosen so that \(\cos(2\beta_0)=-1/4\).
In the sequence of Appendix~\ref{app:walk}, the coefficients of both the control error and the desired signal vary quadratically with deviations from this angle.

A virtual \(Z\) implemented by phase tracking~\cite{McKay} suffices if the setting conjugates both actual pulses.
Moving the 38 copies of \(Z\) to the end then cancels them in pairs, leaving 76 operations.
If it only switches \(D\) to \(ZDZ^{-1}\) while \(U\) stays unchanged, the minimax chord error with no other controls is \(2\sin(r/2)\) for \(0<r\le\pi/4\).
Indeed, at the nominal \(D_0\) the two controls commute with \(U=e^{-ia\sigma_x}\).
For \(N>0\) calls take \(a=\pm\min(r,\pi/(4N))\).
Both targets are identity, yet the two outputs are separated by angle \(2N|a|=\min(2Nr,\pi/2)\ge2r\), since \(2r\le\pi/2\).
For \(N=0\), longitudinal inputs at \(\pm r\) give target separation \(2r\) and one fixed output.
Idle attains the bound.

\section{Fractional evolution from full steps}\label{sec:powers}

By Theorem~\ref{thm:closure} we may count queries for time rescaling with exact controls.
A positive integer time uses that many calls.
For a fixed negative integer \(t=-n\), concatenating \(n\) inverters suffices, while appending \(n-1\) forward calls to \(U^{-n}\) gives an inverter.
Thus the cost is \(\Theta(b)\).

At fractional times a superposition must acquire a prescribed \emph{fraction} of each relative eigenphase even when the eigenbasis is unknown.
Controlled calls of both signs permit fractional-query algorithms~\cite{Sheridan,Gilyen,Liu}, and phases on a known qubit axis admit ancilla-free dyadic roots on a restricted arc~\cite[Theorem~F.3]{Rossi}.
A qualitative closure theorem for signed words on pairs of unitaries also gives real powers of maps near identity on certain compact domains~\cite[Proposition~6.1]{ChenWords}.
On the entire log ball of a single unknown gate we can vary time by displacing a grid of \emph{known controls}.

\Needspace{6\baselineskip}
\begin{theorem}\label{thm:time}
Fix \(d\), \(0<r<\pi/d\) and \(t\in\mathbb R\).
For uniform error \(\varepsilon\) in \(U^t=e^{tX}\) with exact controls, \(O_{d,r,t}(b^2\log(2b))\) serial sites suffice with forward access and \(O_{d,r,t}(b\log(2b))\) with signed access.
For noninteger \(t\), even a signed word needs \(\Omega_{d,r,t}(b)\) queries.
A dense library with sufficiently small stationary drift achieves the same forward query upper bound with polynomial serial length in \(b\).
\end{theorem}

The construction traverses one path of controls in reverse with inverted gates.
Replacing the inverses one by one costs the extra factor of \(b\).

\subsection{A continuous parameter in a discrete product}

To separate the possibly coincident eigenvalues of \(U\), multiply by a known diagonal clock \(P\) with equally spaced eigenvalues.
One path cycles through the disjoint spectral arcs of \(UP\) to generate fractional phases.
A second path transfers them back to \(U\).
Both use the same displacement rule.

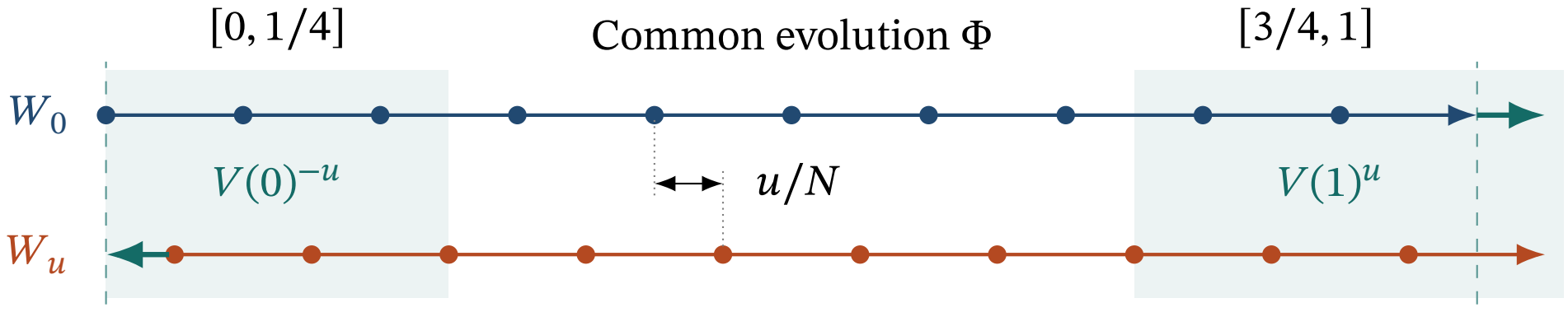
\begin{figure}[!htbp]
\centering
\begin{tikzpicture}[>=Latex,font=\small,x=1.1cm,y=1cm]
\fill[tealA!8] (0,-.35) rectangle (2.5,1.48);
\fill[tealA!8] (7.5,-.35) rectangle (10.63,1.48);
\draw[tealA!70,dashed] (0,-.4)--(0,1.55) (10,-.4)--(10,1.55);
\draw[thick,navy,->] (0,1.12)--(10,1.12);
\draw[thick,accent,->] (.5,0)--(10.5,0);
\foreach \k in {0,...,9}{
 \fill[navy] (\k,1.12) circle (2.1pt);
 \fill[accent] (\k+.5,0) circle (2.1pt);
}
\draw[tealA,very thick,->] (.46,0)--(0,0);
\draw[tealA,very thick,->] (10,1.12)--(10.5,1.12);
\node[navy,left] at (-.16,1.12) {\(W_0\)};
\node[accent,left] at (-.16,0) {\(W_u\)};
\node[tealA] at (1.25,.57) {\(V(0)^{-u}\)};
\node[tealA] at (8.93,.57) {\(V(1)^u\)};
\node[above] at (1.25,1.52) {\([0,1/4]\)};
\node[above] at (8.75,1.52) {\([3/4,1]\)};
\node[above] at (5,1.52) {Common evolution \(\Phi\)};
\draw[gray,densely dotted] (4,1.08)--(4,.47) (4.5,.67)--(4.5,.05);
\draw[<->] (4,.57)--(4.5,.57);
\node[anchor=west] at (4.63,.57) {\(u/N\)};
\end{tikzpicture}
\caption{Two meshes of known controls, shown in execution order for \(u=1/2\).
Each dot starts one step.
The comparison evolution has a constant generator on the shaded endpoint intervals.
Starting the lower traversal later removes an initial segment and adds a final segment, producing the two endpoint factors in \eqref{eq:grid}.}\label{fig:grid}
\end{figure}

Let \(p_*(s)\) be a ramp equal to zero on \([0,1/4]\) and one on \([3/4,1]\).
For a path of gates \(V(s)\) and \(0\le u\le1\), define
\[
 W_u(V)=V((N-1+u)/N)\cdots V((1+u)/N)V(u/N).
\]
For a shift of one whole step the middle factors match exactly,
\[
 W_1(V)=V(1)W_0(V)V(0)^{-1}.
\]
For a fractional shift even the middle factors differ.
The idea is to compare both grids to the \emph{same} continuous evolution \(\Phi\), chosen so that each short interval of length \(1/N\) reproduces the gate sampled at its start to high accuracy (Fig.~\ref{fig:grid}).
A shift by \(u/N\) removes a fraction \(u\) of the first step and adds the same fraction of the final step.
The two endpoint generators are constant there.
This converts a change in sampling position into exact fractional powers for \(\Phi\), leaving only the discretization error.

\Needspace{7\baselineskip}
\begin{lemma}\label{lem:grid}
Suppose \(V\) is a product of constant unitaries and factors \(e^{ip_*(s)H_j}\) with Hermitian \(H_j\) and \(\sum_j\|H_j\|\le g\).
Assume all eigenangles stay in \([-a,a]\) for some \(a<\pi\).
For each \(K\ge2\) the ramp and a common \(N=O_{g,a}(K\log(2K))\) can be chosen so that
\begin{equation}\label{eq:grid}
 \big\| W_u(V)-V(1)^u W_0(V)V(0)^{-u}\big\|\le \eta_K,\qquad
 \eta_K=2\cdot10^4 N2^{-K},
\end{equation}
uniformly in \(u\), using principal powers.
\end{lemma}

The ramp is built by repeated averaging over short intervals, as in adiabatic schedules~\cite{Schmidhuber}.
The common evolution follows by solving for its generator one power of \(1/N\) at a time.
The flat ends keep the endpoint generators equal to the original logarithms.
The estimates require a gap only at the point where we cut the circle to read eigenangles (Appendix~\ref{app:grid}).
The same mesh works for several cuts, so comparing the predictions reveals what happens to each eigenline.
Related endpoint corrections arise in Ref.~\cite{Jarret}.

\subsection{A cycle of eigenlines}\label{sec:cycle}

Index coordinates modulo \(d\). Let \(\omega=e^{2\pi i/d}\),
\(P=\operatorname{diag}(\omega^j)_{j=0}^{d-1}\), and let \(S_-e_j=e_{j-1}\).
Take a Hermitian \(H_S\) with \(e^{iH_S}=S_-\) and \(\|H_S\|\le\pi\).
Set \(D(s)=e^{ip_*(s)H_S}\). Since \(S_- P S_-^\dagger=\omega P\), the path
\[
 G(s)=UD(s)PD(s)^\dagger
\]
runs from \(UP\) to \(\omega UP\).
The end gate has exactly the same eigenvectors as the start gate.
Yet multiplying by \(\omega\) advances every eigenvalue by one clock position.
Following the eigenvalue at a fixed position must therefore take us to a \emph{different} eigenvector, a phenomenon related to Floquet anholonomy~\cite{Miyamoto}.
We use the displaced grids to show that the product \(W_0(G)\) implements this permutation, and to control the phases acquired along the way.

At every \(s\) there is one eigenvalue in each arc of angular radius \(r\) about \(\omega^j\).
Indeed the perturbation from \(D(s)PD(s)^\dagger\) is at most \(2\sin(r/2)\) in norm.
If \(G(s)v=\lambda v\) for a unit vector \(v\), expansion in the eigenbasis of the unperturbed clock gives
\[
 \min_j|\lambda-\omega^j|\le \|(\lambda I-D(s)PD(s)^\dagger)v\|\le 2\sin(r/2).
\]
The arcs are disjoint, and deforming \(U\) from identity through \(e^{vX}\) fixes the counts.
Denote the corresponding rank-one projectors by \(\Pi_j(s)\).

Let \(L_j(s)\) be the logarithm of \(G(s)\) with angles in
\((\beta_j,\beta_j+2\pi)\), where \(\beta_j=(2j-1)\pi/d\).
Apply Lemma~\ref{lem:grid} to \(e^{-i(\beta_j+\pi)}G(s)\), with \(a=\pi-(\pi/d-r)\) and \(g=4d(d-1)\).
The scalar puts the selected cut at \(-1\).
It contributes the same overall phase to both sides of \eqref{eq:grid}, so the same physical product \(A_u=W_u(G)\) obeys
\[
 \big\|A_u-e^{uL_j(1)}A_0e^{-uL_j(0)}\big\|\le\eta_K
 \quad\text{for every cut }j .
\]
Moving the cut from \(\beta_j\) to \(\beta_{j+1}\) adds \(2\pi\) to exactly one lifted eigenangle, so \(L_{j+1}-L_j=2\pi i\Pi_j\).
At \(u=1/2\) this changes the sign on that line alone, because
\(\exp(\pm\pi i\Pi_j)=I-2\Pi_j\).
Subtracting the two comparisons and removing the common unitary factors gives
\begin{equation}\label{eq:reflection}
 \begin{aligned}
 2\eta_K&\ge\|A_0-(I-2\Pi_j(1))A_0(I-2\Pi_j(0))\|\\
 &=2\|\Pi_j(1)A_0-A_0\Pi_j(0)\|.
 \end{aligned}
\end{equation}
The equality follows by multiplying on the left by the terminal reflection, which is its own inverse.

Choose an eigenbasis \(v_j\) of \(UP\) with eigenvalues \(\omega^j e^{i\delta_j}\), \(|\delta_j|\le r\).
Since \(\det U=1\) and \(dr<\pi\), \(\sum_j\delta_j=0\).
The terminal projector on arc \(j\) is the initial projector on arc \(j-1\).
Applying \eqref{eq:reflection} to \(v_j\) gives
\[
 \|(I-\Pi_j(1))A_0v_j\|\le\eta_K .
\]
Thus \(A_0v_j\) lies almost entirely on the line through \(v_{j-1}\).
For \(\eta_K<1/2\), normalize the projection of \(A_0v_j\) onto \(v_{j-1}\) to define \(Tv_j\).
The squared error in this column is at most \(2(1-\sqrt{1-\eta_K^2})\le 2\eta_K^2\).
Summing over columns bounds \(\|A_0-T\|\) by \(\sqrt{2d}\eta_K\).
The map \(T\) is a cyclic permutation with phases, so \(T^d\) is scalar since each starting line visits every phase once.
With cut zero, the initial and terminal lifted angles on this transition have the same clock part \(2\pi j/d\), including the wrap.
It follows that
\[
 \|A_u-T Z_u\|\le(1+\sqrt{2d})\eta_K,\qquad
 Z_uv_j=e^{iu(\delta_{j-1}-\delta_j)}v_j .
\]
Since \(\sum_j\delta_j=0\), the differences \(\delta_{j-1}-\delta_j\) determine every offset.
To recover the offsets in the circuit, use \(d\) traversals for \(0\le f<1\),
\[
 E_f=A_{(d-1)f/d}\cdots A_{f/d}A_0 .
\]
The unknown phases in \(T^d\) are common to all lines. The remaining phase on \(v_j\) is
\[
 \sum_{l=0}^{d-1}\frac{lf}{d}(\delta_{j-l-1}-\delta_{j-l})
  =\frac fd\left(d\delta_j-\sum_{l=0}^{d-1}\delta_l\right)=f\delta_j .
\]
On \(v_j\), the eigenvalue of \((UP)^d\) is \(e^{id\delta_j}\) with \(d|\delta_j|<\pi\).
Its principal \(f/d\) power is exactly the phase just obtained.
Telescoping the \(d\) traversal errors proves
\(\dist(E_f,((UP)^d)^{f/d})\le d(1+\sqrt{2d})\eta_K\).
The controls depend only on the clock, shift and sampling schedule.

\subsection{Removing the clock}

Choose a Hermitian \(H_P\) with \(e^{iH_P}=P\) and \(\|H_P\|\le\pi\).
Now set \(C(s)=e^{ip_*(s)H_P}\) and use the path
\[
 M(s)=\prod_{l=0}^{d-1} C(s)^l U C(s)^{-l}=(UC(s))^d C(s)^{-d}
\]
with factors in increasing order from the left.
It joins \(U^d\) to \((UP)^d\).
Each conjugate moves every unit vector by at most \(r\) in real-sphere angle, so all eigenangles stay within \(dr\le a\).
Its generator budget is at most \(\pi d(d-1)\).
With \(B_u=W_u(M)\), Lemma~\ref{lem:grid} gives
\[
 \big\|B_{f/d}-((UP)^d)^{f/d} B_0 U^{-f}\big\|\le\eta_K .
\]
The initial endpoint contributes \(U^{-f}\) because \(dr<\pi\).
Multiply on the right by \(U^f\) and on the left by \(B_{f/d}^\dagger\), then replace the clocked power by \(E_f\). This gives
\begin{equation}\label{eq:fraction}
 \dist(B_{f/d}^\dagger E_f B_0,U^f)
 \le [1+d(1+\sqrt{2d})]\eta_K .
\end{equation}
In execution order, \(B_0\) follows the path to the clocked endpoint, \(E_f\) inserts the fractional phase, and \(B_{f/d}^\dagger\) reverses the shifted path.
Only the last traversal needs negative queries for \(0\le t<1\).

Take \(K=O_{d,r}(b)\) large enough to make the error in \eqref{eq:fraction} at most \(\varepsilon/4\).
For \(t=m+f\), \(m\in\mathbb Z\), \(0\le f<1\), append \(U^m\).
This uses \(O_{d,r,t}(N)\) signed sites.
If there are \(Q_-\) inverse queries, allow each sweep error \(\varepsilon/(4Q_-)\).
Since \(\log Q_-=O_{d,r,t}(\log(2b))\), Theorem~\ref{thm:reverse} costs \(O_{d,r,t}(b)\) sites per inverse.
Errors add by telescoping, and Lemma~\ref{lem:frame} transfers the word by covariance.
On a single relative phase, every signed word has integer Fourier frequencies while the target has frequency \(t\).
For noninteger \(t\), interpolation on a short arc forces \(\Omega(b)\) queries (Appendix~\ref{app:noninteger}).

\subsection{The sharp qubit boundary}\label{sec:endpoint}
At \(r=\pi/2\) the two antipodal lifts of a boundary input describe the same physical gate.
A word must accommodate both, and its number of queries fixes how it winds around \(SU(2)\).

\begin{proposition}\label{prop:endpoint}
For \(d=2\), \(t\in\mathbb R\) and exactly \(N\ge0\) forward calls with exact controls, the minimum uniform projective error for \(e^{tX}\) over \(\|X\|\le\pi/2\) is
\begin{equation}\label{eq:endpoint}
 2\sin\left(\frac{\pi}{4}\min\{1,|t-N|\}\right).
\end{equation}
The word \(U^N\) attains the minimum.
\end{proposition}

Thus a half step has error at least \(\sqrt{2-\sqrt2}\) at every length.
Appendix~\ref{app:hemisphere} derives the formula from the same winding number that obstructs a global inverse.

\subsection{Certified qubit square roots}

For a qubit, conjugate each \(U\) by a chosen rotation and repeat the list in reverse order.
Replacing \(X\) by \(-X\) inverts this palindrome, so its logarithm near zero has only odd degrees.
Table~\ref{tab:rootcost} gives full-ball certificates for three optimized lists.

\begin{table}[!htbp]
\centering
\renewcommand{\arraystretch}{1.14}
\setlength{\tabcolsep}{5pt}
\caption{Certified qubit square roots. Each program approximates \(e^{X/2}\) uniformly for \(\|X\|\le r\) using forward calls to \(e^X\) and exact programmable controls. Counts include both endpoint controls after fusion.}\label{tab:rootcost}
\small
\begin{tabular*}{0.9\linewidth}{@{\extracolsep{\fill}}rrrrr@{}}
\toprule
\(r\)&Queries&Fused controls&Serial sites&Operator error bound\\
\midrule
0.05&64&64&128&\(8.772\times10^{-9}\)\\
0.10&144&144&288&\(9.387\times10^{-9}\)\\
0.25&480&480&960&\(9.293\times10^{-9}\)\\
\bottomrule
\end{tabular*}
\end{table}

Even allowing \(10^{-12}\) additional operator error per fused control, each total remains below \(10^{-8}\) by telescoping.
The certificate in Appendix~\ref{app:roots} propagates rational polynomials for the quaternion entries and bounds the remainder on the full ball.
At \(r=0.25\) the indexed grid compiler of Appendix~\ref{app:classical} prescribes \(3.66\times10^{27}\) sites before fusion.
Exploiting qubit symmetry and certifying the resulting polynomial directly gives 960 sites for the same half step and tolerance.

\Needspace{13\baselineskip}
\section{The precision cost of analytic transformations}\label{sec:analytic}

A time change applies the same rule to every eigenphase.
What if the desired transformation depends separately on the \(m=k(d^2-1)\) real coordinates of the input generators?

\Needspace{8\baselineskip}
\begin{theorem}\label{thm:analytic}
Let \(F\) be a fixed real analytic map into \(G\) on a neighborhood of the product of closed log balls \(\|X_i\|\le r_i\), \(0<r_i<\pi/d\).
Uniform positive synthesis of \(F\) with exact programmable controls costs \(O_F(b^m)\) queries, controls and serial sites at fixed data.
For each \(d,k\) there exists a single computable analytic target \(e^{J(X)}\) with \(J(0)=0\) and \(DJ(0)=0\) requiring \(\Omega(b^m)\) queries on every product of fixed positive radii for all sufficiently small errors, even with signed access.
For \(k=1\) it also requires \(\Omega(b^m)\) non-scalar controls when signed queries are free.
\end{theorem}

The constants and the onset of the lower bound may depend on the fixed radii.
Even matching any prescribed number of derivatives at identity leaves room for the full cost.

\Needspace{7\baselineskip}
\begin{corollary}\label{cor:nearby}
Fix an analytic target \(F_0\) as above, \(\xi>0\), and any integer \(s\ge0\).
There exists a single analytic \(F\) within uniform distance \(\xi\) of \(F_0\) whose value and derivatives through order \(s\) agree with those of \(F_0\) at zero.
On every smaller product of fixed positive radii this same target requires \(\Omega(b^m)\) signed queries, and for \(k=1\) also \(\Omega(b^m)\) non-scalar controls even when signed queries are free.
It can be chosen computable if \(F_0\) is computable.
\end{corollary}

For example, take \(F_0(X)=e^{X/2}\) on a qubit.
The grid algorithm of Theorem~\ref{thm:time} uses \(O(b^2\log(2b))\) queries.
For any chosen \(s\), a target that differs from this half step by only \(O(\|X\|^{s+1})\) near zero can still require \(\Omega(b^3)\) calls on every fixed ball.
The time construction exploits a single rule on the full spectrum.

\subsection{Why the number of coordinates appears}

For rotations about known axes the data can enter directly as angles~\cite{LiuPira}.
A register holding frequency labels can then let many terms share a query when the output is a polynomial amplitude~\cite[Theorem~3]{Jing}.
Here the circuit must act on the entire register, and the eigenvectors can also vary.
To isolate one coordinate, we build a fixed word close in value and first derivative to a rotation through an affine function of that coordinate.
The largest eigenphase gap of the word then varies monotonically with the desired coordinate and only weakly with the others.
Together these \(m\) gaps define an \emph{exact} analytic coordinate system.

The reason to use eigenphase differences is already visible for a qubit.
In the basis of a gate \(V\) with eigenphase gap \(x\), conjugation by \(V^j\) fixes one Bloch axis and rotates the perpendicular plane by \(jx\).
Its trace on \(\mathfrak{su}(2)\) is \(1+2\cos(jx)\).
Thus integer repetitions supply the cosine frequencies of an unknown angle.
In dimension \(d\) every pair of eigenvalues contributes its own cosine.
We place the largest gap in an interval disjoint from all the others.
A Fourier expansion localized to that interval selects the desired frequencies.
At bandwidth \(N\) in each of the \(m\) coordinates there are \(O(N^m)\) coefficients.
The challenge is to pay only this many sites for a unitary circuit.

\subsection{Encoding the sum in a derivative}

Suppose we insert known small rotations at selected positions in an otherwise fixed word.
Let \(C_j\) be the product to the left of the \(j\)th position when all insertions are identity.
Using \(e^{tT_j}\) for the inserted rotations gives
\[
            W'(0)W(0)^{-1}=\sum_j C_j T_j C_j^{-1}.
\]
Each summand can carry a frequency, and the derivative adds the summands exactly.
For finite \(t\) the rotations need not commute.
To recover a sum with a circuit we encode it in a diagonal phase.
A product of conjugated copies of \(W(t)\) suppresses off-diagonal entries while preserving the diagonal derivative at identity.
Concatenation adds unknown phases with integer weights.
Applying an arbitrary real weight would itself require an algorithm for changing time.
Instead we choose the sample locations so that a sum with signs \(+1,-1\) differentiates every polynomial through a prescribed degree \(q\) exactly.
Only the known rotations change between samples.

For example, a single scan of \(V\) gives prefixes \(I,V,V^2,\ldots\).
The difficulty is returning from the end of a scan so that the next row of frequencies can begin.
Using the phase sweep for the last coordinate lets each row return nearly to identity on its own.
At bandwidth \(J\), this gives \(O(J^{m-1})\) rows of length \(O(J)\).
Neighboring rows share the outer powers, so even the sweeps needed to undo those powers fit in \(O(J^m)\) sites before repetition.
The sweep changes the frequencies slightly, in a way determined by the analytic signal.
We compute coefficients for these changed frequencies and correct the response of the actual sequence on a grid of known test matrices (Appendix~\ref{app:analytic}).

The bounds on the inserted angles decay with frequency, so we allow more samples at low frequencies.
We group frequencies by powers of two so that the most repeated words are also the shortest.
In a band of size \(J\le N\), differentiation uses \(O(q^{3/2})\) samples.
Each round suppressing off-diagonal errors takes \(d^2+1\) copies and raises the error to order \(p_d=3\) for a qubit or \(p_d=2\) otherwise.
Thus \(\lceil\log_{p_d} q\rceil\) rounds give total repetition cost \(O(q^{a_d})\), with
\[
 a_d=\tfrac32+\log_{p_d}(d^2+1)<m .
\]
Even for a single qubit the inequality holds, since \(25<27\).
Analytic decay makes \(q=O((N/J)(1+\log(N/J))^2)\) sufficient.
The factor \((J/N)^{m-a_d}\) then makes the sum over bands converge after division by \(N^m\).
Taking \(N=O(b)\) gives the upper bound.

\subsection{Why local data cannot certify the cost}

To prove Corollary~\ref{cor:nearby}, perturb \(F_0\) by a rotation on a fixed pair of levels,
\[
 F(X)=F_0(X)\exp\bigl(i f(X)\operatorname{diag}(1,-1,0,\ldots,0)\bigr).
\]
We build \(f\) by adding successively smaller polynomial blocks.
A block at precision \(b\) has order \(b^m\) independently adjustable coefficients.
Removing the Taylor terms through order \(s\) leaves these choices distinguishable on a suitable grid.
A finite net of shorter circuits cannot cover all of them, so we choose a block that forces the lower bound at that precision.

To keep one target, choose later blocks too small to spoil earlier separations and revisit every test radius at regular intervals.
Multiplication by \(F_0^{-1}\) occurs only in the test of the candidate word on the grid, so the baseline itself can be costly to synthesize.
The proof in Appendix~\ref{app:hard} gives the counting and the choice of scales, including the case of arbitrarily long free runs of a single input.
The identity baseline and \(s=1\) give the lower bound of Theorem~\ref{thm:analytic}.

\subsection{Rates with drifting controls}\label{sec:rates}

Can alignment with the trusted gates consume additional input queries?
All the information needed for alignment is already present in the control signals.

\Needspace{8\baselineskip}
\begin{corollary}\label{cor:analyticdrift}
Fix \(d,T\) and a finite projectively dense \(B\) as in Sec.~\ref{sec:model}.
For sufficiently small stationary drift, any \(Q\)-query exact-control word for an \(H\)-equivariant input target transfers with at most \(\eta\) additional uniform error, the same \(Q\) input queries and
\(O((Q+1)\polylog((Q+1)/\eta))\) physical controls.
Consequently every analytic \(H\)-equivariant input target admits the query bound of Theorem~\ref{thm:analytic} with polynomial serial length in \(b\).
This includes all \(e^{LX}\) satisfying \eqref{eq:commute}, and \(e^{t[X_1,X_2]}\) with no trusted controls.
For the filters in Theorem~\ref{thm:filter}, a fixed entirely drifting alphabet attains excess \(\eta\) over \eqref{eq:floor} with length polynomial in \(1+\log(1/\eta)\).
\end{corollary}

\begin{proof}
For a quantitative form of Theorem~\ref{thm:closure} we need the relative rotation \(\Delta=V^{-1}S\) as an analytic function of the control signals.
Write \(\Delta=e^A\) and \(E=(L_B\mathfrak h)^\perp\) as in Appendix~\ref{app:slice}.
The last two groups in \eqref{eq:signals} are the value at \((A,w)\) of
\[
 \Psi(A,w)=
 \left((\ell(e^A e^{w_j} B_j e^{-A} B_j^{-1}))_j,\
       (\ell(e^A T_i e^{-A} T_i^{-1}))_i\right).
\]
Here \(A\in\mathfrak g\) is unrestricted near zero, while \(w\in E\).
The derivative at zero is
\[
 (A,w)\longmapsto (L_B A+w,L_T A),\qquad
 L_T A=((I-\Ad_{T_i})A)_i .
\]
If this vanishes, the second component gives \(A\in\mathfrak h\).
Orthogonality in the first component then gives \(w=0\) and \(A=0\).
For a linear left inverse \(J_0\) of this derivative, the map
\(y\mapsto(J_0\Psi)^{-1}(J_0 y)\)
is analytic on an open neighborhood of zero, including points off the signal image.
Choose the frame tolerance \(\gamma\) and then \(\delta\) small enough for a product of signal balls to lie inside this neighborhood and for the local inverse to recover \((A,w)\).

Synthesize \(\Delta^{\pm1}\) there by Theorem~\ref{thm:analytic}.
For each of at most \(Q+1\) fused controls \(C\), implement \(\Delta C\Delta^{-1}\) to internal error at most \(\eta/(2(Q+1))\).
These two fixed analytic functions of control signals are independent of \(C\) and use no input queries.
Expanding all signals gives \(M=O((Q+1)\polylog((Q+1)/\eta))\) internal controls.
Lemma~\ref{lem:frame} at tolerance \(\eta/(2\max(1,M))\) gives the asserted physical cost by telescoping.

For the filter, let \(A_0\) be the actual label nominally equal to \(Z_0\).
The signals include \(Y=\Ad_{V^{-1}}X\) and \(Z=\ell(V^{-1}A_0V Z_0^{-1})\).
Since \(V^{-1}A_0V=e^Z Z_0\) projectively,
\[
 \Ad_{V^{-1}}M_{A_0}(X)=\mu Y+\lambda\cos(2\delta)\Ad_{e^Z Z_0}Y .
\]
This is the internal form of \eqref{eq:surrogate}, analytic on the signal balls.
Allocate \(\eta/2\) to Theorem~\ref{thm:analytic} and \(\eta/2\) to relative calibration as above.
\end{proof}

With \(X_j=-iH_j\) the commutator implements the Hamiltonian \(-i[H_1,H_2]\).
Two unknown inputs thus supply a relative orientation even when no laboratory axis is trusted.

\section{Coherent amplification of an unknown component}\label{sec:amp}

Amplitude amplification uses an inverse to turn a phase about a known state \(s\) into a phase about \(Us\).
On unrestricted input families, forward and two-way access can have different costs~\cite{Tang,Allen}.
On a log ball we can implement the inverse by a sweep.
Which feature of the controls lets that sweep accelerate preparation?

In a \(d\)-level system, \(d\ge3\), let \(s\) be a known unit vector, \(\Pi_s=ss^\dagger\), and \(P\) a known orthogonal projector of rank \(h\ge2\) with \(Ps=0\).
Given the same \(U=e^X\) with \(\|X\|\le r<\pi/d\), prepare the ray
\begin{equation}\label{eq:state}
 g=\frac{PUs}{a},\qquad a=\|PUs\|\ge\alpha>0,
\end{equation}
starting from \(s\).
The trace error of the output state \(\rho_{\rm out}\) is \(\frac12\|\rho_{\rm out}-gg^\dagger\|_1\).
Rank \(h\ge2\) makes the direction within \(\ran P\) part of the unknown information.
A measurement of \(P\) on a fresh copy of \(Us\) succeeds with probability \(a^2\).
We compare deterministic words with exact controls to protocols given independent copies and required to return a state on every run.

Replace every query in a word by identity and let \(u_l\) be the state just before call \(l\) on this trajectory.
The quantity \(M_P=\sum_{l=1}^Q\|Pu_l\|^2\) measures how much the controls alone populate the target subspace at the query times.

\Needspace{9\baselineskip}
\begin{theorem}\label{thm:amplify}
Let \(0<\alpha\le r/32\) and \(0<\nu\le0.01\).
The optimal number of forward queries to prepare \eqref{eq:state} from \(s\) to trace error \(\nu\) is \(\Theta_{d,r,\nu}(1/\alpha)\).
The upper bound also holds for the control count and serial depth.
Allowing the error to vary, every such word requires
\[
 Q=\Omega\!\left(\min\left\{\frac{\sqrt h}{\alpha},\frac r{\alpha^2}\right\}
                       \log(1/\nu)\right).
\]
If \(M_P=0\), the lower bound is \(\Omega(r\alpha^{-2}\log(1/\nu))\), even with an arbitrary final control.
With copies of \(Us\) and arbitrary joint processing, the optimal fixed cap for unconditional preparation is \(\Theta(\alpha^{-2}\log(1/\nu))\).
\end{theorem}

\subsection{The role of mixing}

A single inequality gives both query lower bounds.
For any \(4\alpha\le T\le r/8\),
\begin{equation}\label{eq:mixing}
 \frac{4\alpha^2}{T^2}Q+\frac{M_P}{h-1}
 \ \ge\ \frac{0.64}{\log 100}\frac{\log(1/\nu)}{T}.
\end{equation}
The parameter \(T\) sets the size of a test phase.
One can put that phase along a vector with overlap \(2\alpha/T\) with \(s\) and with the rest of its amplitude in an unknown target direction.
The word must therefore sample either the initial state many times or the possible target directions themselves.
The proof tracks the overlap of the identity trajectory with a second trajectory on which that direction is attenuated (Appendix~\ref{app:mixlower}).

If \(M_P=0\), take \(T=r/8\).
This covers all controls preserving \(\mathbb Cs\) and even allows them to mix \(s\) with other directions outside \(\ran P\).
For unrestricted controls, use \(M_P\le Q\) and take \(T=\min(r/8,4\alpha\sqrt{h-1})\).
Since \(1/(h-1)\le16\alpha^2/T^2\), the left side is at most \(20\alpha^2Q/T^2\), giving the general bound.

\subsection{A finite comparison with copies}

For the copy lower bound take two rotations sending \(s\) toward orthogonal vectors \(g_1,g_2\) in the range of \(P\) by angle \(\arcsin\alpha\le r\).
Their outputs on \(s\) have overlap \(1-\alpha^2\).
Contractivity of trace distance with \(n\) copies gives
\[
 1-2\nu\le\sqrt{1-(1-\alpha^2)^{2n}},\qquad
 n\ge\frac{\log(4\nu(1-\nu))}{2\log(1-\alpha^2)} .
\]
Measuring \(P\) on each copy and retaining the first success gives the matching order, using a fallback on failure after the cap.
The probability of this failure is at most \(e^{-n\alpha^2}\).

The usual selective phases about \(s\) and \(\ran P\) both preserve the initial ray.
In fixed-point search~\cite{Yoder}, \(U e^{i\varphi\Pi_s}U^\dagger\) phases the unknown vector \(Us\).
The ideal rotation stays in the plane of \(g\) and \((I-P)Us\).
For odd \(L=2q+1\) the sequence of Ref.~\cite[Theorem~1 and Eq.~(23)]{Li} uses \(q\) inverse calls and \(q+1\) forward calls, with final amplitude outside \(\ran P\) bounded by
\[
 \frac{|T_L(\sqrt{1-a^2}/\sqrt{1-\alpha^2})|}
      {T_L(1/\sqrt{1-\alpha^2})}
 \le 2e^{-L\alpha},
\]
where \(T_L\) is the Chebyshev polynomial and \(\operatorname{arccosh}(1/\sqrt{1-\alpha^2})=\operatorname{arctanh}\alpha\ge\alpha\).
Take \(q=\lceil\log(4/\nu)/(2\alpha)\rceil\) to bound the ideal trace error by \(\nu/2\).
Implement each inverse to error \(\nu/(2q)\) by Theorem~\ref{thm:reverse}(a).
The cyclic shift in the sweep lets the controls mix the initial and target directions.
Telescoping gives total error at most \(\nu\) in \(O_{d,r}(q\log(q/\nu))\) sites.

For comparison at finite precision take \(d=3,\ r=1/8,\ P=I-\Pi_s,\ \alpha=10^{-4}\) and \(\nu=.01\).
In the fixed-point construction \(q=30\,000\) suffices and \(\rho\le1/2\) in \eqref{eq:rho}.
Taking sweep parameter \(26\) gives \(\rho^{26}\le\nu/[8q(d-1)]\), sufficient for the allocated inverse error by \eqref{eq:compression}.
This explicit program uses \(1+26dq=2\,340\,001\) queries and \(q(26d+2)=2\,400\,000\) controls before fusion.
The copy bound requires at least \(161\,446\,308\) copies.

\subsection{Why the logarithmic overhead can be removed}

The finite program divides its error budget among \(q\) inversions, paying an extra \(\log(1/\alpha)\) at fixed error.
To attain the sharp order we rotate \(s\) directly toward the vector \(y=(Us)^\dagger s\,PUs\), which has the required ray.
Its coordinates are analytic and \(\alpha\cos r\le\|y\|\le1/2\).
Successive doublings bring its norm through a fixed interval.
We split a quarter turn among those scales, using earlier scales to suppress false returns of the periodic phases.
Expanding each coordinate in the actual eigenphase gaps of constructed words lets us double the phases by repetition.
With higher accuracy at the cheaper scales, the total cost at fixed error is proportional to the largest multiplier.
The construction in Appendices~\ref{app:rotate}--\ref{app:periodic} costs \(O_{d,r}(\nu^{-c}/\alpha)\) sites for a fixed \(c\), while the fixed-point program costs \(O_{d,r,\alpha}(\log^2(1/\nu))\) at fixed \(\alpha\).

\section{Optimal inversion at finite depth}\label{sec:noise}

Consider the qubit inverter of Fig.~\ref{fig:replay} with a cost for every gate.
Each gate is followed independently by an isotropic channel that multiplies the Bloch vector by \(1-q\), \(0\le q<1\).
The site loss \(q\) gives mean infidelity \(q/2\) for an otherwise ideal gate.
For the coherent error angle \(z=p(W,U^{-1})\) and length \(L\), the mean infidelity over pure input states is
\begin{equation}\label{eq:noise}
 D_L(q,H)=\frac{1-(1-q)^L}{2}+(1-q)^L H,\qquad H=\tfrac23\sin^2 z .
\end{equation}
Indeed the channel commutes with rotations, the coherent error rotates by \(2z\), and the uniform Bloch second moment is \(I_3/3\).

The intended controls are arbitrary and exact.
Let \(N\) count queries and \(C\le N+1\) count non-scalar fused controls, including both ends.
Each occurrence of \(U\) costs one site, so \(L=N+C\).
The risk is the maximum of \eqref{eq:noise} over the input ball.
Write \(\rho=\sin^2r\).
Idle has risk \(I_0=2\rho/3\).
For three queries let \(H_*\) be the minimum worst coherent loss over all four control slots.
It exists by compactness and is positive by Theorem~\ref{thm:reverse}.
Figure~\ref{fig:replay} gives the comparison
\[
  H_*\le H_7=\tfrac83\rho^2(1-\rho^2),
\]
where \(|U_{12}|=\sin r\) at phase \(\pi/4\) attains the worst case for \(W_7\) in the range below.

\Needspace{9\baselineskip}
\begin{theorem}\label{thm:seven}
On a qubit ball with \(0<r\le\arcsin(1/\sqrt{18})\), set
\[
 q_9=1-\sqrt{1-2H_*},\qquad
 q_*=1-\left(\frac{1-2I_0}{1-2H_*}\right)^{1/7}.
\]
For \(q_9\le q<1\) the minimum risk over all forward words is \(\min\{D_7(q,H_*), I_0\}\).
Every optimizer uses three queries and four controls for \(q_9\le q<q_*\).
Only idle is optimal for \(q_*<q<1\).
At \(q=q_*\) precisely these two count pairs are optimal.
\end{theorem}

The switch follows from two constraints.
In a short circuit the input can make two adjacent runs reinforce one another.
For long circuits the noise floor already matches or exceeds the best seven-site risk.

\begin{proof}
First consider a word with at most eight sites.
Insert the missing query as in Fig.~\ref{fig:replay} and arrange \(UW(U)\) on a circle.
Cyclic shifts preserve its distance to identity.
The extra \(U\) separates the endpoint controls.
The calls therefore form \(C\) nonempty runs of total length \(N+1\), or one run if \(C=0\).

If \(C\le3\), select two adjacent runs containing at least two thirds of the calls, or all calls if there are fewer than two runs.
If \(C\ge4\), the only count pairs are \((3,4)\) and \((4,4)\).
In the latter case the runs have lengths \(2,1,1,1\) in cyclic order, so a neighboring pair contains three of the five calls.
Thus, except for \((3,4)\), the selected length \(a\) and remaining length \(b'\) satisfy \(a>b'\) and \(a/(a-b')\le3\).

Cut just before the selected runs and move the controls to the right, conjugating each run by its preceding controls.
For \(U=e^{tx}\) with \(x\) a unit pure quaternion \(-i\mathbf n\cdot\mathbfit{\sigma}\), each run now rotates about \(R_jx\) for a fixed \(R_j\in SO(3)\).
Choose \(x\) fixed by \(R_1^{-1}R_2\). Such an axis exists for every rotation, so the two runs now add exactly.
For a single run any axis works.
The product has the form
\[
 V(t)=e^{at y}B(t)C_0,\qquad p(B(t),I)\le b'|t|,
\]
with \(y\) a unit axis and \(C_0\) the product of the controls.
At \(t=r/(a-b')\le r\), we have \(2at\le6r<\pi/2\).
Thus \(p(e^{aty},e^{-aty})=2at\).
By bi-invariance and the triangle inequality,
\[
 p(V(t),V(-t))\ge 2at-2b't=2r .
\]
One input therefore has error angle at least \(r\).
Every nonempty word of these counts loses to idle at \(q>0\), since \(I_0<1/2\).
In particular \(H_*\le H_7<I_0\) forces all four control slots to be active.

For nine or more sites the risk is at least \(D_9(q,0)\), and
\[
 D_9(q,0)-D_7(q,H_*)=(1-q)^7(q-q^2/2-H_*)\ge0
 \quad(q\ge q_9).
\]
Equality with the floor would require exact inversion.
At \(q_9\) the seven-site risk is
\[
 \tfrac12[1-(1-2H_*)^{9/2}]\le\tfrac92 H_*\le\tfrac92 H_7<12\rho^2\le I_0 .
\]
It increases strictly to \(1/2\), crossing \(I_0\) once at \(q_*\).
\end{proof}

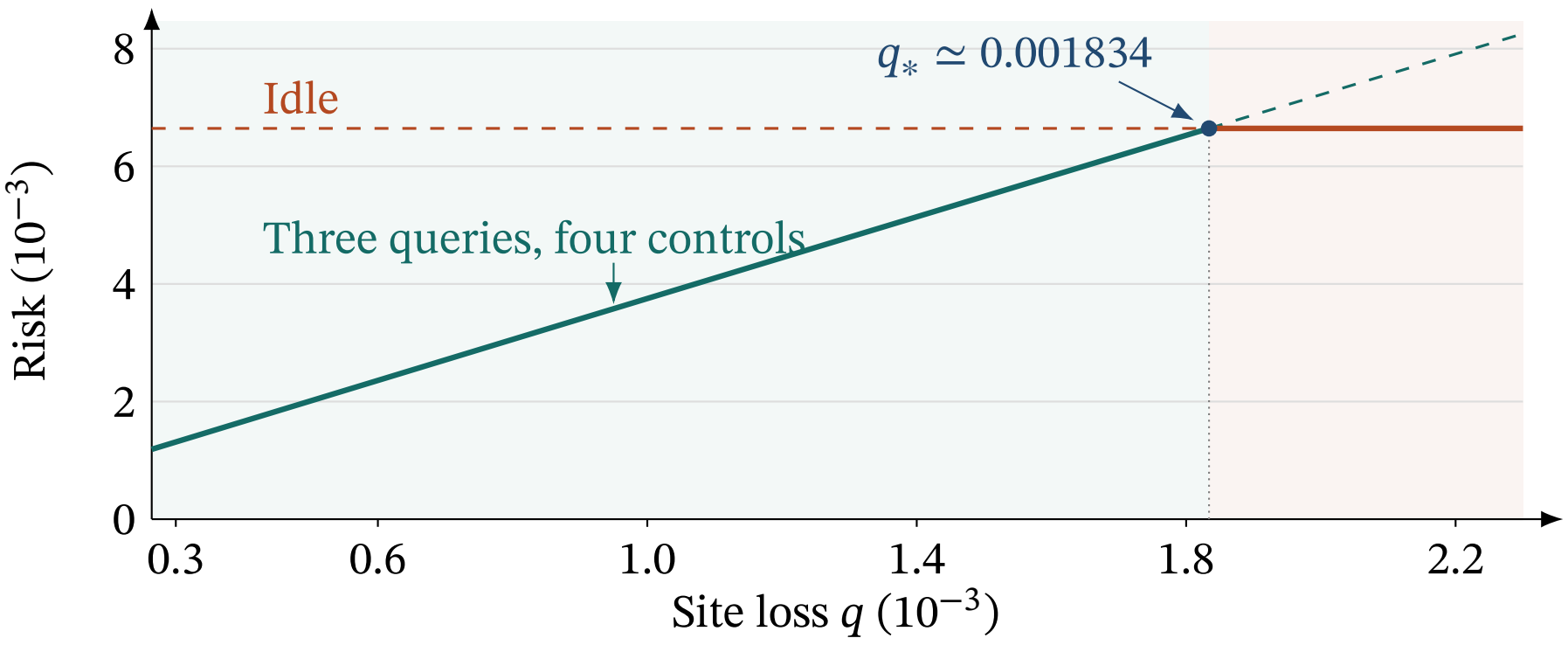
\begin{figure}[!htbp]
\centering
\begin{tikzpicture}[font=\small,x=5.10cm,y=.445cm,>=Latex]
 \fill[tealA!5] (.26425266,0) rectangle (1.83395356,8.47);
 \fill[accent!6] (1.83395356,0) rectangle (2.30,8.47);
 \foreach \y in {0,2,4,6,8}{
   \draw[gray!27] (.26425266,\y)--(2.30,\y);
   \node[left] at (.26425266,\y) {\(\y\)};
 }
 \draw[->] (.26425266,0)--(.26425266,8.7);
 \draw[->] (.26425266,0)--(2.36,0);
 \foreach \x in {0.3,0.6,1.0,1.4,1.8,2.2}{\draw (\x,0)--(\x,-.13) node[below] {\(\x\)};}
 \draw[accent,dashed,semithick] (.26425266,6.64447405)--(1.83395356,6.64447405);
 \draw[tealA,dashed,semithick] plot coordinates {(1.83395356,6.64447405) (1.89220936,6.84599417) (1.95046517,7.04744374) (2.00872097,7.24882276) (2.06697678,7.45013126) (2.12523258,7.65136927) (2.18348839,7.85253680) (2.24174419,8.05363387) (2.30000000,8.25466051)};
 \draw[tealA,very thick] plot coordinates {(0.26425266,1.18788081) (0.32462577,1.39870221) (0.38499888,1.60944723) (0.44537199,1.82011590) (0.50574510,2.03070823) (0.56611822,2.24122426) (0.62649133,2.45166399) (0.68686444,2.66202747) (0.74723755,2.87231470) (0.80761066,3.08252572) (0.86798377,3.29266054) (0.92835688,3.50271920) (0.98873000,3.71270170) (1.04910311,3.92260808) (1.10947622,4.13243835) (1.16984933,4.34219255) (1.23022244,4.55187069) (1.29059555,4.76147280) (1.35096866,4.97099889) (1.41134178,5.18044900) (1.47171489,5.38982315) (1.53208800,5.59912135) (1.59246111,5.80834364) (1.65283422,6.01749003) (1.71320733,6.22656054) (1.77358044,6.43555521) (1.83395356,6.64447405)};
 \draw[accent,very thick] (1.83395356,6.64447405)--(2.30,6.64447405);
 \draw[black!50,densely dotted] (1.83395356,0)--(1.83395356,6.64447405);
 \fill[navy] (1.83395356,6.64447405) circle (1.75pt);
 \node[tealA,anchor=west] at (.405,4.72) {Three queries, four controls};
 \draw[tealA,->] (.95,4.36)--(.95,3.65);
 \node[accent,anchor=west] at (.405,7.18) {Idle};
 \node[navy] at (1.545,7.86) {\(q_*\simeq 0.001834\)};
 \draw[navy,->] (1.70,7.44)--(1.812,6.78);
 \node[rotate=90] at (.082,4.22) {Risk \((10^{-3})\)};
 \node at (1.28,-1.58) {Site loss \(q\) \((10^{-3})\)};
\end{tikzpicture}
\caption{When to stop applying gates at \(r=0.1\).
The solid curve is the minimum worst-gate mean infidelity over \emph{all} lengths for \(q\ge q_9\).
The dashed lines continue each choice past the point where the other becomes preferable.
The left endpoint \(q_9\simeq0.000264253\) is where the noise floor of a nine-site circuit meets the optimized seven-site risk.}\label{fig:decision}
\end{figure}

Even without optimizing the angles, \(W_7\) certifies the count pair \((3,4)\) whenever \(D_7(q,H_7)<\min\{I_0,D_9(q,0)\}\).
To locate the switch exactly we need \(H_*\).
For \(0<r\le0.11\), Appendix~\ref{app:minimax} gives its value and all optimal rotations.
At \(r=0.1\) optimizing the four controls reduces the worst coherent loss from \(0.000264868\) to \(0.000264218\).
The unadjusted circuit meets idle at \(q\simeq0.001833768\), whereas the optimal switch occurs at \(q_*\simeq0.001833954\) (Fig.~\ref{fig:decision}).

\section{Discussion}

Stopping a return sequence early reverses an unknown pulse.
Inserting rotations along the way encodes functions of its motion.
Selecting a laboratory direction also requires a reference.
Even after relative calibration the device may rotate as a whole, and the spread of the required outputs under those rotations sets the error floor.

For a many-qubit device the relevant dimension depends on which pulses can be replayed separately.
Suppose a known circuit layout has \(M\) individually callable unknown gates on at most \(\ell\) qubits each, in \(D\) layers of disjoint supports.
With exact local controls, parallel access on disjoint supports and a common local log bound \(r<\pi/2^\ell\), invert the gates to error \(\varepsilon/M\) and reverse the layers.
Telescoping gives error at most \(\varepsilon\) with \(O_{\ell,r}(M\log(eM/\varepsilon))\) sites and \(O_{\ell,r}(D\log(eM/\varepsilon))\) depth.
The margin here is set by the largest callable gate.

Two precision questions remain.
Can a fractional step match the logarithmic query cost of reversal?
Can coherent projection achieve \(O_{d,r}(\alpha^{-1}\log(1/\nu))\) calls uniformly as both amplitude and error decrease?

\section*{Data and code availability}
The accompanying files give the indexed time-scaling algorithm, uniform qubit root certificates, the finite axial filter, the fixed-point resource comparison and interval calculations for the optimal control angles and noise threshold.

\Needspace{10\baselineskip}
\appendix
\makeatletter
\def\p@subsection{\thesection.}
\makeatother

\section{Bounds for inversion}\label{app:dimension}

\subsection{Dependence on dimension}

Lemma~\ref{lem:compression} reduces the dimension dependence to a spectral gap for the compressed shift.
A vector with compression eigenvalue near the unit circle loses very little amplitude at the deleted coordinate.
We show that this would force the remaining coordinates to vary too rapidly along the shift for the angle bound on \(U\).
Write \(n=d-1\), \(\gamma=1-\sin(r/2)/\sin(\pi/(2d))\).
If \(v\) is a unit compression eigenvector with eigenvalue of modulus \(u>0\), then
\(USv=\lambda v+y e_d\) with \(|y|=z=\sqrt{1-u^2}\).
Set \(x_j=|v_j|\) on \(1\le j\le n\), \(x_0=0\), \(x_d=z/u\).
Taking real inner products with \(Sv\) gives
\[
 \cos r\le f=u\sum_{j=1}^{n-1}x_jx_{j+1}+zx_n,\qquad
 2(1-f)=u\sum_{j=1}^d(x_j-x_{j-1})^2-(1-u)^2/u .
\]
Suppose \(u\ge1-\gamma^2/(2d)\), so \(u\ge3/4\) and \(z\le\gamma/\sqrt d\).
Subtract the ramp \(w_j=jz/(du)\). Its difference energy \(z^2/(du^2)\) adds orthogonally to that of \(x-w\) by telescoping, and \(u\) times this energy covers \((1-u)^2/u\) since \((1+u)/d\ge1-u\).
On the interior \(\|w\|_2\le\sqrt{d/3}\,z/u\).
Diagonalizing the Dirichlet difference matrix in the sine basis gives
\[
 2(1-f)\ge4\sin^2(\pi/(2d))
   \bigl(\sqrt u-\sqrt{d/3}\,z/\sqrt u\bigr)^2 .
\]
The parenthesis is at least \(1-\gamma/4-2\gamma/3>1-\gamma\).
This contradicts \(f\ge\cos r\).
Thus \(L=\lceil 2d\log(4n/\varepsilon)/\gamma^2\rceil\) suffices.
For \(r=\kappa\pi/d\), \(\gamma\ge1-\sqrt2\sin(\kappa\pi/4)>0\), since \(x\cot x\) decreases on \((0,\pi/4]\).

\subsection{A lower bound from a two-level subgroup}\label{app:inverselower}

Restrict \(U\) to the embedded \(K=SU(2)\) on two levels.
A word with \(N\) forward queries gives \(D(U)=UW(U)\) with \(N+1\) occurrences.
At some \(U_*\in K\),
\begin{equation}\label{eq:defect}
 \|\Ad_{D(U_*)}-I\|_{\mathrm{HS}\to\mathrm{HS}}\ge1
\end{equation}
on the Hilbert--Schmidt space of matrices.
Indeed, integrate the three-form \(\tr[(g^{-1}dg)^3]\) for a map \(g:K\to U(d)\).
With exterior products understood, \(A=g^{-1}dg\) satisfies \(dA=-A^2\) and \(\tr A^4=0\) by graded cyclicity.
Thus the integral is homotopy invariant by Stokes' theorem.
For \(B=dh\,h^{-1}\) the form for \(gh\) is
\[
 \tr A^3+\tr B^3-3\,d\tr(AB).
\]
The exact term integrates to zero on the closed subgroup, so the integral is additive.
On the inclusion of \(K\), the value of the three-form on \(A_j=i\sigma_j\), \(j=x,y,z\), is \(3\tr(A_x[A_y,A_z])=12\).
By left invariance this is a nonzero multiple of the volume form.
The integral for \(D\) equals \(N+1\) times that value.
If \eqref{eq:defect} failed everywhere, every pair of eigenvalues of \(D\) would have chord distance below one.
Then \(c=\tr D/d\) is nonzero and \(\|D-cI\|<1\).
The straight segment to \(cI\) stays invertible. Taking its polar unitary yields a homotopy to a scalar map, whose three-form vanishes.

Choose Hilbert--Schmidt unit vectors \(A,B\) so that
\(f(U)=\langle A,(\Ad_{D(U)}-I)B\rangle_{\rm HS}\) has modulus at least one at \(U_*\).
On a translated Pauli arc \(U=U_0\exp(i\theta\,\mathbf n\cdot\mathbfit{\sigma})\) it is a trigonometric polynomial of degree at most \(m=2(N+1)\).
On successful inputs its modulus is at most \(2\varepsilon\) by telescoping the two sides of the conjugation.
Suppose a closed set of successful angles of length \(s>0\) lies in an interval of length \(\pi\).
Choose \(D_0+1\) quantiles of its length measure, including endpoints, for \(D_0=2m\).
Their chord separations are at least \(2s|j-k|/(\pi D_0)\).
Lagrange interpolation of \(e^{im\theta}f(\theta)\) in \(e^{i\theta}\), with numerators bounded by two per factor, gives
\begin{equation}\label{eq:interp}
 \|f\|_\infty\le2\varepsilon
 \left(\frac{\pi D_0}{s}\right)^{D_0}\frac{2^{D_0}}{D_0!}
 \le2\varepsilon(2\pi e/s)^{D_0}.
\end{equation}
For the local guarantee take the arc from \(I\) through \(U_*\) and \(s=r\).
For \eqref{eq:prob}, averaging over Haar measure on \(K\) selects a realized word successful on measure at least \(1-\beta\).
In polar coordinates about its own \(U_*\), Haar measure has angular density \(2\sin^2\theta/\pi\) on \([0,\pi]\) with uniform direction.
Some direction has \(s\ge\pi(1-\beta)/2\).
In either case \(\|f\|_\infty\ge1\), so \eqref{eq:interp} proves the lower bounds of Theorem~\ref{thm:reverse}.

\subsection{The closed qubit hemisphere}\label{app:hemisphere}

\begin{proof}[Proof of Proposition~\ref{prop:endpoint}]
The largest projective angle between \(U^N\) and \(e^{tX}\) is \(\min(\pi/2,|t-N|\pi/2)\), since the generator angle ranges from zero to \(\pi/2\).

To see optimality, use unit quaternions and lift all controls to \(SU(2)\).
Two lifts have projective distance \(\sqrt{2-2|\langle V,W\rangle|}\) with real inner product.
If a word has worst error strictly below \(\sqrt2\), one constant sign makes its overlap with \(F_t(e^{\theta A})=e^{t\theta A}\) positive throughout the hemisphere, \(0\le\theta\le\pi/2\) and \(A\) a pure unit quaternion.
The word satisfies \(W(-U)=(-1)^NW(U)\).
Choose an integer \(j\) of parity \(N\) nearest to \(t\).

At the boundary inputs \(A,-A\), the two targets compared with the same lift \(W(A)\) are \(e^{t\pi A/2}\) and \((-1)^j e^{-t\pi A/2}\).
Their real inner product is \(\cos(\pi(t-j))\).
If \(|t-j|=1\), they are antipodal, contradicting positive overlap.

Thus \(|t-j|<1\), so \(U^j\) also has positive overlap with \(F_t\).
The segment from \(W(U)\) to \(U^j\) never vanishes on the hemisphere, and by parity neither does it on the opposite hemisphere.
Normalizing gives a homotopy on \(SU(2)\).
For maps from \(SU(2)\) to itself, the additive three-form integral in Appendix~\ref{app:inverselower} assigns one unit to \(U\), zero to constants and minus one to \(U^{-1}\).
Applied directly to \(W\) and \(U^j\), homotopy invariance therefore gives \(j=N\).
At \(A,-A\) the two required lifts after parity adjustment are separated by spherical angle \(\pi|t-N|\).
Their common approximant incurs at least half that angle, proving \eqref{eq:endpoint}.
\end{proof}

\section{Calibration and compatible frames}\label{app:calibration}

The substitution must make every relative error quadratic while allowing the entire library to rotate together.
Dyadic averaging gives fractional weights on first-order errors.
Correcting phases, swaps and two-level rotations successively then leaves a common change of frame.
Cyclic permutations turn the resulting signed expressions into positive words with the same differential.

Use phase gates \(A_i\) with entry \(e^{i\pi/4}\) at coordinate \(i\) and ones elsewhere, adjacent swaps \(S_i\), and real two-level Hadamards \(H_{ab}\) on each pair \(a<b\), identity outside.
All have order two or eight. On any pair the phase and its Hadamard conjugate give, after removing pair phases, perpendicular \(\pi/4\) rotations on the Bloch sphere.
The product of their determinant-one lifts has trace \(1+\sqrt2/2\), of field norm \(1/2\).
It has infinite order, since a sum of roots of unity would be an algebraic integer.
A finite power removes the pair determinant and still has infinite order. Its closure contains a circle on the pair.
The two rotations have no common invariant real line in the adjoint space.
Conjugating the circle therefore yields two independent Lie directions and their bracket supplies the third.
Each embedded \(SU(2)\) is in the closure, proving density by two-level elimination.

In this appendix a letter denotes its actual value in a word and its nominal value in an adjoint \(R_g=\Ad_{g(0)}\).
Along \(e^{tE_j}D_j\) write \(\partial w=w'(0)w(0)^{-1}\).
Then
\[
 \partial(uv)=\partial u+R_u\partial v,\qquad
 \partial(u^{-1})=-R_u^{-1}\partial u .
\]
Initially allow signed letters. For a nominal identity word \(w\), the derivative of \(gwg^{-1}\) is \(R_g\partial w\).
Thus integer sums of nominal adjoints act on the derivative of \(w\) by concatenating conjugated copies of \(w\) and \(w^{-1}\). These sums form a ring since adjoints multiply by concatenation.

\subsection{Dyadic averaging of a residual}

For a word whose nominal value is identity, concatenating copies adds its first-order errors.
The corrections below also require taking averages over lists with a power of two entries.
We realize \(2^{-j}I\) directly for \(j\ge1\).
This keeps the number of terms polynomial in \(d\) when \(j=O(\log d)\).
On a pair, let \(P_x,P_y,P_z\) be the Hilbert--Schmidt projections onto the embedded \(i\sigma_x,i\sigma_y,i\sigma_z\).
For the swap \(S_{ab}\) built from adjacent swaps,
\[
 (I-R_{A_a^4})(I-R_{A_b^4})(I+R_{S_{ab}})=8P_x .
\]
The two signs select the pair off-diagonal entries, and the swap selects the symmetric combination.
Conjugation by \(H_{ab}\) and \(A_a^2\) gives \(8P_z\) and \(8P_y\).

On these three coordinates alternate \(2m\) rotations about \(x,y\) by \(\pi/4\) up to sign, using conjugates of \(A_a\) by \(H_{ab}\) and \(A_a^2 H_{ab}\).
Sandwich the product between two copies of \(8P_z\).
This gives \(64p(t)P_z\) where \(t=1/\sqrt2\) and \(p\) is a monic integral polynomial of degree \(2m\).
Indeed the axial entry of each rotation is one and every nonzero transverse entry is \(\pm t\).
A path of full degree must be transverse to both axes at each intermediate step.
Only the path staying at \(z\) qualifies, with diagonal entry \(t\) at every step.
Using \(A_a^5\) in place of the rotated letter gives \(p(-t)\) with the conjugators unchanged.
Adding yields \(2^{7-m}a_0 P_z\) for an odd integer \(a_0\), since after multiplication of the even part by \(2^m\) only its leading term contributes modulo two.
Use the same construction on all pairs and conjugate to the other axes.

Write \(d=2^s q\) with \(q\) odd and choose \(m=s+7+j\).
On traceless matrices the identity
\[
 \sum_{a<b}\bigl(2P_z+d(P_x+P_y)\bigr)=d I
\]
follows by summing diagonal differences and then the orthogonal off-diagonal components.
This produces \(a_0 q I/2^j\).
The integer \(a_0q\) is odd, so some \(0<h<2^j\) satisfies \(h a_0 q=1+n2^j\) with \(n\) integral.
Take \(h\) copies and subtract \(nI\).
This gives \(2^{-j}I\) exactly.
Moreover \(|a_0|\le 2^m\), since \(p(t)\) and \(p(-t)\) are entries of orthogonal matrices.
For \(j=O(\log d)\) all multiplicities are therefore polynomial in \(d\).
Each pair uses a bounded number of adjoint sums with conjugating words of length \(O(d+m)\), including a swap built along the path of adjacent coordinates.
Write \(\Phi_j(w)\) for the corresponding operation with derivative \(2^{-j}\partial w\) on any nominal identity residual.
All conjugators inside it can use raw letters.

\subsection{Three successive corrections}

For a generator \(r\) of order \(q_0\), choose two lists of words \(b_j,b'_j\) of size \(M\), a power of two, with nominal values related by \(b'_j=rb_jr^{-1}\).
Use the signed update
\[
 Z_r=\left(\prod_j rb_jr^{-1}(b'_j)^{-1}\right)^{q_0}
                 \prod_j b_jr^{q_0}b_j^{-1},\qquad
 \bar r=\Phi_{\log_2(Mq_0)}(Z_r)^{-1}r .
\]
Let \(P=M^{-1}\sum_jR_{b_j}\). In the lists below \(P\) commutes with \(R_r\).
The derivative subtracted from the error \(E\) of \(r\) is
\begin{equation}\label{eq:rels}
 (I-P)E+P\left(\frac1{q_0}\sum_{h=0}^{q_0-1}R_r^h\right)E
     +\frac1M\sum_j(R_r\partial b_j-\partial b'_j).
\end{equation}
Indeed each conjugation relator contributes \((I-R_{b'_j})E+R_r\partial b_j-\partial b'_j\).
The remaining factors conjugate a nominal identity whose derivative is \(\sum_h R_r^h E\).

To project onto the diagonal, take \(n=\lceil\log_2 d\rceil\) and choose distinct binary vectors \(a_1,\ldots,a_d\in\mathbb F_2^n\).
Use the \(M_0=2^n<2d\) diagonal signs
\[
 D_u=\operatorname{diag}\bigl((-1)^{a_i\cdot u}\bigr)_{i=1}^d,\qquad u\in\mathbb F_2^n .
\]
Averaging the conjugations kills entry \(i,j\) for \(i\ne j\), since the nonzero linear form \((a_i+a_j)\cdot u\) takes both values equally often.
For \(A_i\) take both lists to be these same words in the raw \(A_j^4\).
Thus \(\partial\bar A_i=(I-R_{A_i})K_0\) for \(K_0=M^{-1}\sum_j\partial b_j\).
Pass for the calculation to the frame conjugated by \(e^{-tK_0}\). All corrected phases have zero derivative there.

For \(S_i\) use the signs \(D_u\) built from corrected phases.
Construct the permuted signs separately for the second list.
Both lists have zero derivative in the current frame.
By \eqref{eq:rels} the remaining error is
\((I-R_{S_i})PE/2\), diagonal and antisymmetric on the edge \(i,i+1\).
These errors are \((I-R_{S_i})K_1\) for one traceless diagonal \(K_1\).
Prescribe its successive differences along the path and subtract the mean.
In the further frame conjugated by \(e^{-tK_1}\) both corrected sets are stationary to first order.

For \(H_{ab}\) use the eight signed real pair Paulis \(X^x Z^z(-I_{ab})^u\) extended by identity, with \(x,z,u\in\{0,1\}\).
Multiply each by the \(M_0\) signs just constructed, restricted to the outside coordinates and extended by identity on the pair.
Use the corrected swaps and phases for \(X=S_{ab},Z=A_b^4,-I_{ab}=A_a^4 A_b^4\).
Interchange \(X,Z\) in the second list because the pair Hadamard exchanges them.
Averaging over \(u\) removes entries crossing the pair boundary.
The Pauli average leaves the pair block scalar, and the outside signs leave only the diagonal outside.
The Hadamard fixes this range pointwise, so \eqref{eq:rels} removes the full error.
Returning to the original coordinates proves \eqref{eq:coboundary} with \(K=K_0+K_1\).

\subsection{Removing all signed letters}

The last operation needs the inverse of an actual letter only through first order.
We adapt the cyclic shifts in the proof of Ref.~\cite[Proposition~4.3]{ChenWords}, related to inverse-free synthesis~\cite{Bouland}.
Here a finite average cancels the derivative exactly.
List the nominal products \(p_i\) of a cyclic coordinate shift power and one of the \(D_u\), with \(p_1=I\).
Averaging the adjoints first kills off-diagonal entries and then averages the diagonal, so \(\sum_i R_{p_i}=0\) on \(\mathfrak g\).
Its Hilbert--Schmidt adjoint is also zero.
Choose positive words \(h_i\) with nominal values \(p_i^{-1}p_{i+1}\), using cyclic indices and finite nominal orders.
Form \(w=r^{q_0}h_1\cdots h_l\) where \(l\) is the list size.
Mark the empty prefix and the prefixes before \(h_i\) for \(i\ge2\). Their values are \(p_i\).
At a marked cut write \(w=uv\), \(u(0)=p_i\).
The positive cyclic shift \(vu=u^{-1}wu\) has derivative \(R_{p_i}^{-1}\partial w\), since \(w(0)=I\) cancels both terms containing \(\partial u\).
Concatenate all shifts, starting with the empty cut. The product starts with \(r\), is nominally identity and has zero derivative.
Writing this product as \(rf\) gives \(f(0)=r(0)^{-1}\) and \(0=\partial r+R_r\partial f\).
Hence the positive suffix \(f\) agrees with the actual \(r^{-1}\) in value and derivative at zero.
Substitute it for every inverse after expanding the signed expressions.
The lists of relators have \(M\le8M_0\), so each dyadic division uses \(j=\log_2(Mq_0)=O(\log d)\).
Each of the three successive corrections expands lengths by at most a polynomial in \(d\), giving maximum signed length \(N_{\rm s}=d^{O(1)}\).
The final list has \(l=dM_0\) cuts.
A permutation uses at most \(d(d-1)/2\) adjacent swaps, and a sign needs at most \(4d\) letters.
Thus \(H_0=\max_i|h_i|=O(d^2)\) and the positive substitution has length at most
\(N=N_{\rm s}l(8+lH_0)=d^{O(1)}\).

\subsection{Control cost in the common frame}\label{app:framecost}

In Lemma~\ref{lem:frame} let \(M\) bound the starting word lengths and \(s_j\) the maximum log error after \(j\) substitutions.
The nominal tuple \(D\) is projectively dense with finite-order generators.
Determinant-one lifts together with the finite center generate a dense subgroup of \(SU(d)\).
Solovay--Kitaev synthesis~\cite[Theorem~1]{Dawson} gives accuracy \(\eta/2\) in angle with \(\ell_0=\polylog(1/\eta)\) letters, using positive powers for nominal inverses and dropping central factors projectively.
Changing from the current frame to its limit costs at most \(4As_j\) per corrected letter by bi-invariance.
Choose \(j\) with \((1+4A)s_j\ell_0\le\eta/2\).
Since \(As_j\le 2^{-2^j}\), we may take \(j=\log_2\log(1/\eta)+O(1)\) up to rounding.
The length is at most \(M\ell_0 N^j\), with \(\log_2 N=O(\log d)\) and an absolute exponent in \(\ell_0\).

\subsection{Coordinates for a compatible change of basis}\label{app:slice}

We prove Lemma~\ref{lem:slice}.
A rotation \(g\) near identity that fixes \(T\) projectively has a logarithm in \(\mathfrak h\).
Indeed, the commutator of a lift of \(g\) with a lift of \(T_i\) is a scalar \(d\)th root of unity.
Its distance to identity is bounded by \(2\dist(g,I)\), so it is identity for all sufficiently small \(g\), uniformly in \(T\).
The logarithm \(\ell(g)\) then commutes with each \(T_i\).
In particular \(g\in H\).
As shown after Theorem~\ref{thm:radius}, compatibility forces this closeness for small \(\delta\) by density of the fixed tuple \(B\).

Use the product Hilbert--Schmidt inner product and set \(E=(L_B\mathfrak h)^\perp\).
For \(C\in\mathfrak h,\ w\in E\), define the actual offset coordinates
\[
 \Phi(C,w)_j=\ell(e^C e^{w_j}B_j e^{-C}B_j^{-1}).
\]
At zero the derivative is \(A(C,w)=L_B C+w\).
The map \(L_B\) is injective on all of \(\mathfrak g\), since a traceless matrix commuting with the dense tuple is zero.
Orthogonality gives
\(\|A(C,w)\|_2^2=\|L_B C\|_2^2+\|w\|_2^2\).
Thus \(A\) is invertible with inverse norm bounded independently of the subspace \(\mathfrak h\).

The inverse function theorem gives unique small \((C,w)\) for every tuple of sufficiently small offsets \(Y\).
The neighborhood can be chosen uniformly in \(T\).
Indeed \(\Phi\) is a restriction of one fixed analytic map on the ambient product.
On a small ball the derivative of \(z\mapsto z+A^{-1}(Y-\Phi(z))\) has norm at most \(1/2\), and the map takes the ball into itself when \(\|A^{-1}Y\|\) is at most half its radius.
It follows that \(\|(C,w)\|_2\le 2\|A^{-1}Y\|_2=O_{d,B}(\delta)\).

Put \(S=e^C\).
For compatible \(g\), the near-identity product \(gS\) has logarithm in \(\mathfrak h\).
It gives the same residual \(w\) for the rotated library.
Shrinking the threshold ensures that this second factorization lies in the uniqueness neighborhood, proving the frame identity.
Conversely, matching coordinates in \eqref{eq:orbitcoordinates} imply that \(S'S^{-1}\) sends one entire tuple to the other, including the trusted gates.

Compactness follows by continuity.
To see why the coordinate set is star-shaped, consider \(\Phi(tC,tw)\) for \(0\le t\le1\).
Its second derivative in \(t\) is bounded by \(K\delta^2\) in the maximum operator norm, for a constant depending only on \(d,B\).
The error of linear interpolation between the two endpoints therefore satisfies
\[
 \max_j\|\Phi(tC,tw)_j-tY_j\|
 \le \tfrac12K t(1-t)\delta^2 .
\]
Hence the intermediate offsets have norm at most \(t\delta+\tfrac12K t(1-t)\delta^2\le\delta\) for small \(\delta\).
In the intermediate frame \(e^{tC}\), take each input logarithm to be \(t\Ad_{S^{-1}}X_i\).
This is an allowed device with coordinates \(t x(P)\), as required.

\subsection{Continuous interpolation of the centers}\label{app:centers}

Use the tolerance \(q\) of Sec.~\ref{sec:centerproof} and the compact graph of \(\mathcal R\) from \eqref{eq:inclusion}.
For each \(x\in\mathcal K\), choose a center at angular distance strictly less than \(q\) from all members of \(\mathcal R_x\).
A fixed center works throughout a relatively open neighborhood, since the projection of the compact set of violating pairs with distance at least \(q\) is closed.
Take finitely many such neighborhoods and centers \(c_j\), with continuous nonnegative weights \(\lambda_j\) summing to one and positive only in the corresponding neighborhoods.
Normalized distances to the complements give such weights, using one for an empty complement before normalization.

The needed convexity fact is the projective version of operator-angle ball convexity~\cite[Prop.~3.5]{Miglioli}.
For \(p(c_0,c_1)<\pi/2\) choose lifts \(A,B\) with ordinary angle below \(\pi/2\).
The path
\[
 c_0\#_u c_1=[A\exp(u\Log(A^\dagger B))],\qquad 0\le u\le1,
\]
is independent of the chosen lifts by the same argument as for \(\ell\).
If both endpoints have distance at most \(q\) from \(y\), choose lifts separately within angle \(q\) of one lift \(D\) of \(y\).
Their mutual angle is at most \(2q<\pi/2\).
The polar factor \(P_0\) of \(S=(A+B)/2\) is the midpoint by diagonalizing \(A^\dagger B\).
For each unit eigenvector \(v\) of \(D^\dagger P_0\) with eigenvalue \(e^{i\theta}\),
\[
 \cos q\le\Re\langle v,D^\dagger Sv\rangle
    =\cos\theta\,\langle v,|S|v\rangle,\qquad |S|\le I .
\]
Hence the midpoint stays in the ball. Dyadic subdivision and continuity give the full path.
Because its projective class is independent of the lifts, it preserves all the required balls simultaneously.

Start with the first center of positive weight and combine successive active centers by
\(c\gets c\#_{\lambda_j/(\sum_{i\le j}\lambda_i)}c_j\).
Each interpolation stays within \(q\) of every \(y\in\mathcal R_x\).
The resulting \(C(x)\) is continuous even when the first active index changes.
If \(j\) is first at a given point, the distance just after processing it at nearby points from \(c_j\) is at most
\(2q\sum_{i<j}\lambda_i/\sum_{i\le j}\lambda_i\), which tends to zero.
Subsequent weights tending to zero produce vanishing displacements.
This supplies the continuous \(C(x)\) used to implement the upper bound in Theorem~\ref{thm:radius}.

\section{A finite axial filter}\label{app:walk}

Use unit quaternions with pure basis \(-i\mathbfit{\sigma}\), in particular \(Z=-i\sigma_z\).
Define the tokens \(+=D,\ -=ZDZ^{-1},\ \mathtt a=U\Ad_Z U,\ \mathtt b=(\Ad_Z U)U\), where \(\Ad_Z U=ZUZ^{-1}\).
In matrix order take
\[
 h=\texttt{+-{}-{}-\,a+a+a+a\,++-{}-{}-\,a++a\,+-{}-{}-\,+-{}-{}-\,+++},\qquad
 W=Uhh^*(\Ad_Z U).
\]
The half word \(h\) has 31 tokens, with spaces for readability.
Here \(h^*\) reverses tokens and interchanges \(+\) with \(-\) and \(\mathtt a\) with \(\mathtt b\).
Expand \(Z^{-1}\) as \(Z\) up to phase and cancel adjacent pairs \(ZZ\).
The resulting counts are \(26,50,38\) for \(U,D,Z\), respectively.

Write the actual \(D=\cos t\,R+\sin t\,Z\) with \(R=e^{\beta N}\) and \(N\) a transverse unit pure quaternion.
Indeed take \(\sin t\) equal to the axial component and normalize the rest.
With \(\cos\beta_0=\sqrt{3/8}\) and \(0<\beta,\beta_0<\pi\), the inner product with the nominal lift is at least \(\cos\delta\) and at most \(\cos t\cos(\beta-\beta_0)\).
Thus \(|t|,|\beta-\beta_0|\le\delta\), and \(|c+1/4|\le2\delta\) for \(c=\cos(2\beta)\).
Since \(ZRZ^{-1}=R^{-1}\), the two step tokens are \(e^{tR^{\pm1}Z}R^{\pm1}\).

Starting at level zero, move the powers of \(R\) to the right. Each step up or down with lower endpoint \(k\) leaves generator \(tR^{2k+1}Z\).
Each query pair at level \(k\) leaves two generators of norm at most \(r\) with sum \(2R^{2k}\Pi_+ X\).
The walk ends at one, with edge counts \((4,4,9,4,4)\) at \(k=-2,\ldots,2\), and pair levels \((-2,-1,0,0,1,2)\) as a multiset.
At fixed \(R\), \(h^*(X,t)=h(-X,-t)^{-1}\), so \(hh^*\) consists of the resulting exponentials \(e^{A_j}\) followed by their reverse.

In the plane spanned by \(Z,NZ\), multiplication by \(R^2\) is rotation by \(2\beta\).
Putting \(\lambda=e^{2i\beta}\), the two sums of weights in \(h\) are
\[
 \begin{split}
 4\lambda^{-2}+4\lambda^{-1}+9+4\lambda+4\lambda^2&=(1+4c)^2,\\
 2(\lambda^{-2}+\lambda^{-1}+2+\lambda+\lambda^2)&=-1/2+8(c+1/4)^2 .
 \end{split}
\]
Hence \(2\sum_j A_j\) differs from \(-\Pi_+X\) by at most \(128\delta^3+64\delta^2r\).
The outer product \(Ue^{-\Pi_+X}(\Ad_Z U)\) agrees with \(e^{\Pi_+X}\) through degree two, since the middle generator is minus half the sum of the outer two.
Bounding the third derivatives under a common scaling gives error at most \(28r^3/6\).

For skew-Hermitian \(A,B\) the error of \(e^{A/2}e^Be^{A/2}\) relative to \(e^{A+B}\) is at most
\(\|[A,[A,B]]\|/24+\|[B,[B,A]]\|/12\).
Indeed, under scaling by \(u\), conjugate the left logarithmic derivative minus \(A+B\) by \(e^{-uA/2}\).
The result \(B-\Ad_{e^{-uA/2}}B+(\Ad_{e^{uB}}A-A)/2\) vanishes through first order. Integrate the second derivative bound twice and then integrate the error velocity.
Applying the inequality from the inside out with \(A=2A_j,\ B=2\sum_{l>j}A_l\) bounds the additional error by
\[
 \tfrac23\sum_j a_js_j(a_j+s_j),\qquad a_j\ge\|A_j\|,\quad s_j\ge\left\|2\sum_{l>j}A_l\right\|.
\]
For a multiset \(L\) of levels put
\(M(L)=|\sum_{k\in L}\lambda_0^k|+2\delta\sum_{k\in L}|k-m_L|\), where \(\lambda_0=(-1+i\sqrt{15})/4\), \(m_L\) is a median and \(M(\varnothing)=0\).
Removing the median phase proves \(|\sum_{k\in L}\lambda^k|\le M(L)\).
For edge and pair multisets \(E,J\) strictly after a token set \(s=2\delta M(E)+4rM(J)\).
Use \((a_j,s_j)=(\delta,s)\) for an edge, and \((r,s+2r),(r,s)\) for a pair.
At \(r=\delta=10^{-3}\), rounding each square root in \(M\) upward to a multiple of \(10^{-9}\) gives total error below \(7.59375\times10^{-7}\), including the two previous contributions.

\Needspace{8\baselineskip}
\section{A common evolution for displaced samples}\label{app:grid}

To prove Lemma~\ref{lem:grid} we choose a ramp with flat endpoints and prescribe a target one-step propagator.
We invert the map from a generator to that propagator as a truncated series, then bound the accumulated remainder.
Only the ramp and mesh size enter the circuit.
Appendix~\ref{app:classical} gives the bit cost of generating the samples, followed by an independent frequency argument for the lower bound.

\subsection{Flat endpoints and a finite derivative norm}

Here \(K\) is the order of the approximation in Lemma~\ref{lem:grid} and \(N\) is the number of grid points.
We need a ramp whose first \(K\) derivatives can be controlled simultaneously.
Put \(L=K+1,\ D_L=1+\lfloor\log_2 L\rfloor\).
Convolve the unit step at \(1/4\) with normalized uniform densities on \([0,\lambda_j]\), where
\[
 \lambda_j=2^{-1-\lceil\log_2 D_L\rceil-\lfloor\log_2 j\rfloor},
 \qquad 1\le j\le L .
\]
The total width is at most \(1/2\) by dyadic grouping.
Restrict to \([0,1]\), extend evenly and then with period two to obtain \(p_*\).
It is constant within \(1/4\) of both endpoints.
Differentiating \(m\le K\) distinct boxes gives differences of translates divided by their widths, leaving a continuous convolution.
Since \(2/\lambda_j\le8D_L j\),
\(\|p_*^{(m)}\|_\infty\le D^m m!\) with \(D=8D_L\).

Choose \(g\ge1\) and \(0<c\le\cos(a/2)\), and set
\[
 R=\frac{10^{-8}c^3}{gD},\qquad q=10^{-8}c^3 R,\qquad
 N=\lceil4K/q\rceil,\qquad h=1/N .
\]
We first treat the step size as a formal variable \(z\), reserving \(h\) for its numerical value.
Seek a modified generator \(A(s,z)=\sum_{n=0}^K z^n A_n(s)\) with periodic coefficients \(A_n\in C^{K-n}\), working modulo \(z^{K+1}\).
Translation by one step exchanges a derivative for a power of \(z\), which explains the total degree \(n+m\) below.
The norm
\[
 \|A\|_*=\sum_{n+m\le K}\frac{q^n R^m}{(n+m)!}\|A_n^{(m)}\|_\infty
\]
is submultiplicative, since the derivative binomial in Leibniz's rule is bounded by the corresponding total-degree binomial.
This finite product of complete function spaces is a Banach algebra.
Let \(v\) measure the fraction of a single step.
We compare the translated generator \(A(s+vz,z)\) with its value frozen at the beginning of that step.
In the truncated algebra the two families are
\[
 S_v A=\sum_{n+j\le K}z^{n+j}\frac{v^j}{j!}A_n^{(j)},\qquad
 (SA)(v)=S_v A,\qquad (JA)(v)=A .
\]
In the family supremum norm, \(\|S-J\|\le d_0=e^{q/R}-1\le10^{-7}c^3\), since the total degree in the norm stays fixed under each translation term.

\subsection{Inverting the one-step map}

For a generator frozen during each step, the exact solution of the inverse problem is \(\Log V\).
We first control the logarithm near \(V\).
Then we show that replacing the frozen generator by the translated one is a small perturbation and solve for the required correction by contraction.

Write \(\tau\) for the norm sum after omitting \(n=m=0\).
Expanding \(p_*(s+\xi)-p_*(s)\) through degree \(K\), the sum of the coefficient bounds weighted by \(R^m\) is at most \(RD/(1-RD)\).
Factoring out the zeroth-order unitaries before multiplying gives
\[
 \tau(V)\le\exp(gRD/(1-RD))-1\le10^{-6}c^3 .
\]
For \(0\le w\le1\) let \(T_w(Y)=((1-w)I+wY)^{-1}\).
The pointwise inverse at \(V\) has norm at most \(1/c\) by the spectral arc.
A geometric expansion at each point in the same derivative weights gives
\[
 \|T_w(V)\|_*\le(c-\tau(V))^{-1},\qquad
 \tau(T_w(V))\le\frac{\tau(V)}{c(c-\tau(V))}.
\]
Thus on \(\|Y-V\|_*\le c/4\), the inverse series gives \(\|T_w(Y)\|_*\le2/c\).
Use
\[
 \mathcal L(Y)=\int_0^1 (Y-I)T_w(Y)\,dw,\qquad X_V=\mathcal L(V).
\]
The scalar logarithm identity gives the principal matrix logarithm by analytic functional calculus, also coefficientwise by taking Taylor series in \(z\) near zero.
The bounds just proved yield
\(\tau(X_V)\le\tau(V)(1+2/c)/(c-\tau(V))\le6\cdot10^{-6}c\)
and \(\|X_V\|_*\le a+6\cdot10^{-6}c\).
The integrand has derivative \(T_w(Y)H T_w(Y)\) in direction \(H\).
Hence \(\|D\mathcal L\|\le4/c^2\) and \(\|D^2\mathcal L\|\le16/c^3\).

Let \(Y(B)\) denote the endpoint of \(Y'=B(v)Y,\ Y(0)=I\), and put \(F(B)=\mathcal L(Y(B))\).
For \(\|B-JX_V\|\le2\cdot10^{-3}c\), \(\|B\|\le4\).
Marking up to two factors in the ordered integral series bounds \(Y\) and its first two derivatives by \(e^4\).
Thus \(\|Y(B)-V\|_*\le2\cdot10^{-3}ce^4<c/4\) and
\[
 \|DF\|\le220/c^2,\qquad \|D^2 F\|\le50000/c^3 .
\]
For \(\|A-X_V\|_*\le10^{-3}c\), the segment from \(JA\) to \(SA\) lies in this family ball.
Also \(F(JA)=A\) since \(\|A_0\|_\infty\le a+10^{-3}c<\pi\), and the same strip condition holds pointwise for sufficiently small complex \(z\).
For \(\mathcal P(A)=F(SA)-F(JA)\) it follows that
\[
 \|\mathcal P(A)\|_*\le880c^{-2}d_0<10^{-3}c,\qquad
 \|D\mathcal P(A)\|\le(220c^{-2}+4\cdot50000c^{-3})d_0<0.03 .
\]
For the second estimate insert \(DF(SA)J\) between the derivative terms.
The map \(A\mapsto X_V-\mathcal P(A)\) contracts this closed ball into itself.
At its unique fixed point,
\begin{equation}\label{eq:formal}
 F(SA)=X_V,\qquad Y(SA)=V\pmod {z^{K+1}} .
\end{equation}
The coefficients are skew-Hermitian. Taking coefficientwise negative adjoints stays in the ball and gives the inverse adjoint flow with the same endpoint, so uniqueness applies.
On every interval where \(V\) is constant the fixed point equals \(X_V\), as follows by iterating from \(X_V\) and using locality of formal differentiation.

\subsection{Controlling the remainder}

Set \(A_*(s)=\sum_{n<K}h^n A_n(s)\), and let \(\Phi(s,t)\) propagate from \(t\) to \(s\) under \(h^{-1}A_*\).
On a rescaled step \(0\le v\le1\) compare \(A_*(s+hv)\) with
\[
 B_*(v)=\sum_{n+j<K}h^{n+j}\frac{v^j}{j!}A_n^{(j)}(s).
\]
Taylor's remainder, summed over \(n\), is bounded by
\(4h^KK!q^{-K}\sum_{j=1}^K(q/R)^j/j!\le4d_0\,4^{-K}\).
Both generators are skew-Hermitian, so integration gives the same bound for the endpoint error.

Attach a variable \(y^{n+j}\) to each term in \(B_*\).
The coefficient of degree \(l<K\) has norm at most \(4(1+d_0)h^l l! q^{-l}\le4(1+d_0)4^{-l}\).
Thus the sum of norms weighted by \(2^l\) is at most nine.
The corresponding sum for the endpoint is at most \(e^9\) by the ordered integral series.
Through degree \(K-1\) its coefficients equal those of the constant \(V(s)\) by \eqref{eq:formal}.
The remaining tail at \(y=1\) is at most \(e^9 2^{-K}\).
Combining errors gives \(\|\Phi(s+h,s)-V(s)\|\le10^4\,2^{-K}\).
Telescoping \(N\) steps compares \(W_u(V)\) to \(\Phi(1+uh,uh)\).
On both endpoint plateaus the generator equals \(h^{-1}X_V\), hence
\[
 \Phi(1+uh,uh)=V(1)^u\Phi(1,0)V(0)^{-u}.
\]
Each mesh contributes at most \(10^4N2^{-K}\) to the error.
The triangle inequality now gives \eqref{eq:grid}.

\subsection{Classical generation}\label{app:classical}

For \eqref{eq:fraction} choose \(K\) so that \([1+d(1+\sqrt{2d})]\eta_K\le\varepsilon/4\).
Round \(t\) to a dyadic \(m+f\) with \(m\) integral, \(0\le f<1\), and error at most \(\varepsilon/(8\max(1,r))\).
Appending \(U^m\) gives counts \(Q_+=2dN+\max(m,0)\), \(Q_-=dN+\max(-m,0)\), and at most \(3dN\) ordinary controls before cancellation.
Use the sweep \eqref{eq:sweep} with parameter \(J\) chosen from \eqref{eq:rho} at error \(\varepsilon/(4Q_-)\).
This gives \(Q_++(dJ-1)Q_-\) queries and at most \(3dN+dJQ_-\) controls.

For rational samples \(s\) set \(Q_0=2^{1+\lceil\log_2D_L\rceil+\lfloor\log_2L\rfloor}\),
\(d_j=Q_0\lambda_j\), and \(\prod_j(1-z^{d_j})=\sum_k a_k z^k\).
Inclusion-exclusion on the box volume gives
\[
 p_*(s)=\frac{\sum_k a_k \bigl(Q_0(s-1/4)-k\bigr)_+^L}
                     {L!\prod_j d_j},\qquad x_+=\max(x,0).
\]
The coefficients have absolute sum at most \(2^L\) and degree at most \(Q_0/2=O(L\log(2L))\).
Clearing denominators before taking powers uses \(O(L(P+\log(dNQ_0+2)))\) bits with \(P\) fractional bits in the rounded time.
Thus the schedule has polynomial bit cost in \(b\) at fixed parameters with a supplied positive lower bound \(\kappa_*\le\pi/d-r\) and access to \(O_r(b)\) bits of \(t\).
For example use \(c=\kappa_*/4\) and bound \(\rho\) in \eqref{eq:rho} by \(1-\kappa_*^2/5\).
The controls admit descriptions by rational turns and fixed Fourier changes of basis.
Rounding the ramp to error \(\varepsilon/(8g(d+2)N)\) costs at most \(\varepsilon/8\) across all traversals.
Another \(\varepsilon/4\) can be divided among all control occurrences for unitary synthesis.

For the parameters \(d=2,\ r=1/4,\ t=1/2,\ \varepsilon=10^{-8}\), the indexed compiler uses \(K=127,\ N\simeq2.007\times10^{24}\) and \(J=227\).
The large value of \(N\) comes mainly from the factor \(10^{16}c^{-6}\) in the reciprocal of \(q\).
Substitution in the counts above gives the length quoted in Sec.~\ref{sec:powers}.

\subsection{The query lower bound for noninteger time}\label{app:noninteger}

For the lower bound restrict to \(U=e^{i\theta H}\), \(H=P_1-I/d\) for a rank-one projector \(P_1\).
Test the adjoint action on a unit matrix linking its two eigenspaces.
The target coefficient is \(e^{it\theta}\), while a signed word of \(n\) queries gives an integer-frequency polynomial \(p(\theta)\) of degree at most \(n\).
Let \(E=p-e^{it\theta}\), \(h=2n+2\), \(M=\lceil2\pi h/r\rceil\).
The sequence \(E(2\pi j/M)\) is a sum of at most \(h\) geometric progressions with unit-modulus ratios \(z_l\).
The first \(h\) angles lie in \([0,r]\), so \(|E|\le2\varepsilon\) there by the adjoint error bound.
Multiplying its generating function by \(\prod_{l=1}^h(1-z_l x)\), padding if necessary, leaves a polynomial of degree below \(h\) with coefficients bounded by \(2^{h+1}\varepsilon\) from the first \(h\) samples.
Expanding the reciprocal gives
\[
 |E(2\pi)|\le h\,2^{h+1}\varepsilon\binom{M+h-1}{h-1}
 \le e^{O_r(h)}\varepsilon .
\]
But \(|E(2\pi)-E(0)|=|e^{2\pi i t}-1|>0\) for noninteger \(t\).
This proves the lower bound in Theorem~\ref{thm:time}.

\section{Uniform certificates for the qubit square roots}\label{app:roots}

The files \texttt{y32.txt}, \texttt{y72.txt} and \texttt{y240.txt} in the accompanying data specify the three programs in order of increasing radius.
Their names specify half lengths \(n=32,72,240\), giving \(64,144,480\) queries in Table~\ref{tab:rootcost}.
Each row is a nonzero integer quaternion \((a,v)\) representing \(V=(aI-i v\cdot\mathbfit{\sigma})/\sqrt{a^2+|v|^2}\).
Append the reverse of the \(n\) rows and take the product of \(V_j U V_j^\dagger\) from left to right.
Fuse adjacent controls and drop the central identity.
Checking the integer products gives exactly \(2n\) non-scalar controls and \(2n\) queries.

Write \(U=(c,x)\) in unit quaternion coordinates, \(x=\sin(\theta)u,\ c=\sqrt{1-|x|^2}\), \(|u|=1,\ 0\le\theta\le r\).
Use \(|x|\le R\) with \(R\) as in Table~\ref{tab:roots}.
The first two bounds follow from \(\sin r\le r\), the last from the fifth-degree Taylor upper bound.
Start with \((a,cp)=(1,0)\) and process the half list backwards.
Wrapping both sides by \((c,v)\) for \(v=\Ad_{V_j}x\) gives
\[
 w=a-v\cdot p,\qquad a'=2(1-|x|^2)w-a,\qquad p'=p+2vw .
\]
Here the adjoint is the real three-dimensional rotation.
Its entries are rational since the normalization enters quadratically.
The map is isometric in the full tuple \((a,cp)\) for fixed \(x\).

Retain the even polynomial \(a\) through degree \(K+1\) and the odd polynomial \(p\) through degree \(K\).
For homogeneous \(H=\sum_{|\alpha|=j}h_\alpha x^\alpha\) put
\(B_j(H)^2=\sum_\alpha |h_\alpha|^2\alpha!/j!\).
The multinomial theorem and Cauchy--Schwarz give \(|H(x)|\le R^j B_j(H)\).
The omitted tuple in one wrap is \(2w_{K+1}(-|x|^2,cv)\), where subscripts denote homogeneous parts.
Thus its norm is at most \(2R^{K+2} B_{K+1}(w_{K+1})\).
Round retained coefficients down once per wrap to multiples of \(2^{-95}\).
The four-component rounding error is at most \(2\cdot2^{-95}(1-R)^{-3}\) per wrap by summing absolute monomials.
By isometry these defects add over the list.

The vector of the required root is \(cx\sum_{j\ge0} c_j |x|^{2j}\), with
\[
 c_0=\tfrac12,\qquad c_{j+1}=c_j\frac{(4j+3)(4j+5)}{8(j+1)(2j+3)}.
\]
Indeed \(h(t)=\cos(\arcsin(t)/2)\) satisfies \((1-t^2)h''-th'+h/4=0\) and the series is \(-2h'(t)/t\).
Subtract the terms through vector degree \(K\) from \(p\), denoting the residual by \(P\).
All ratios are below one, so the omitted target vector has norm at most \(c_{(K+1)/2} R^{K+2}/(1-R^2)\).

For odd \(k\le K\) sum \(R^j B_j(P_j)\) above degree \(k\).
For the remaining degrees maximize the homogeneous polynomial
\[
 H(z)=\sum_{\substack{j\le k\\j\ {\rm odd}}}
 R^j P_j(z_1,z_2,z_3)(z\cdot z)^{(k-j)/2}
\]
in norm on \(S^3\). The fourth coordinate lifts the solid ball onto the sphere.
On each of four faces fix one coordinate at \(m\) and let the other three be integers in \([-m,m]\), then normalize.
Up to an overall sign every sphere point is at geodesic distance at most \(\sqrt3/(2m)\) from this set.
Scale a largest coordinate to \(m\) and round the other three. Normalization along the resulting segment has derivative norm at most \(1/m\).

Let \(M=\max |H|\). Project onto the unit output direction at a maximizer if \(M>0\), and restrict to the great circle from there to a nearest grid point.
The resulting real trigonometric polynomial \(g\) satisfies \(g(0)=M,\ |g|\le M\) and has degree at most \(k\).
Then \(g(t)\ge M\cos(kt)\) for \(0\le t\le\pi/k\).
Indeed a strict failure at an interior \(t\) would make
\((1-\delta)g(u)-M\cos(k(u+\eta))\)
positive at zero and negative at \(t<\pi/k-\eta\) for small \(\eta>0\) and then small \(\delta>0\).
Its signs strictly alternate at consecutive cosine extrema.
The first interval starting at \(-\eta\) contains at least three zeros, giving more than \(2k\) in one period, impossible.
Thus division of the largest enumerated norm by \(1-3k^2/(8m^2)\) bounds \(M\).
The squared norms on this grid are rational by homogeneity.

\begin{table}[!htbp]
\centering
\renewcommand{\arraystretch}{1.14}
\setlength{\tabcolsep}{5pt}
\caption{Parameters of the integer certificates. Bounds in the last three columns are rounded up and refer to the vector residual before the final conversion. Defects include wrap truncation and coefficient rounding.}\label{tab:roots}
\small
\begin{tabular*}{0.94\linewidth}{@{\extracolsep{\fill}}rrrrrrrr@{}}
\toprule
\(r\)&\(R\)&\(K\)&\(k\)&\(m\)&Low degrees&Higher degrees&Defects\\
\midrule
.05&.05&15&9&17&\(8.747\!\times\!10^{-9}\)&\(2.180\!\times\!10^{-11}\)&\(2.188\!\times\!10^{-16}\)\\
.10&.10&19&13&22&\(9.348\!\times\!10^{-9}\)&\(2.673\!\times\!10^{-11}\)&\(1.641\!\times\!10^{-14}\)\\
.25&.24741&39&27&56&\(9.061\!\times\!10^{-9}\)&\(1.588\!\times\!10^{-10}\)&\(7.243\!\times\!10^{-13}\)\\
\bottomrule
\end{tabular*}
\end{table}

Let \(\Delta\) be the sum of the low-degree bound, the higher-degree terms, all defects and the target tail.
The true vector has norm at most \(r/2+\Delta<1\).
Its scalar part is positive by continuity from the identity.
The derivative norm of \(v\mapsto(\sqrt{1-|v|^2},v)\) therefore gives operator error at most
\(\Delta/\sqrt{1-(r/2+\Delta)^2}\).
The certificate evaluates these expressions with integer arithmetic and upward square roots at scale \(10^{24}\), before display rounding.

\Needspace{8\baselineskip}
\section{Analytic synthesis on a full log ball}\label{app:analytic}

The proof has two parts.
Appendix~\ref{app:extract} turns a derivative of a word into a phase with a controlled number of repetitions.
Appendices~\ref{app:chart} and~\ref{app:prefix} identify the spectral coordinates and the frequencies available along one sweep.
We divide the desired function into bands in Appendix~\ref{app:bands}, build a word for each band in Appendix~\ref{app:bandword} and correct its response in Appendix~\ref{app:physicalrow}.
The sum in Appendix~\ref{app:tablecost} gives the upper bound of Theorem~\ref{thm:analytic}.

Put \(D=d^2-1\), \(m=kD\), and \(Z=i\operatorname{diag}(1,-1,0,\ldots,0)\).
It suffices to implement \(e^{Z f}\) for a real analytic scalar function \(f\) of the inputs.
Indeed, conjugates of \(Z\) give a real basis of \(\mathfrak g\).
One can take the real and imaginary off-diagonal generators on each pair and the adjacent diagonal differences.
The ordered product of the corresponding exponentials has invertible derivative in their \(D\) real coefficients at zero.
It therefore gives analytic coordinates near identity.
Use \eqref{eq:radial} to divide the target into a fixed number of increments in this neighborhood, uniformly by compactness, and a known initial value.
The coordinates of each increment are analytic on a neighborhood of the promised inputs.
Conjugating the scalar gates by fixed controls and telescoping their errors proves the reduction.

\subsection{Turning a derivative into a gate}\label{app:extract}

Consider a positive word \(W(t)\) with known rotations \(e^{tT_s}\) inserted at prescribed positions.
We call these rotations marks.
If \(C_s\) is the unmarked prefix to the left of position \(s\), multiplication in matrix order gives
\begin{equation}\label{eq:mark}
  W(t)=\left(\prod_s e^{t C_s T_s C_s^{-1}}\right)W(0),\qquad
  W'(0)W(0)^{-1}=\sum_s \Ad_{C_s}T_s .
\end{equation}
The sum is linear in the marks even if the unmarked word misses identity.
We use determinant-one representatives throughout this proof.

First we convert the diagonal part of this response to a phase.
Let \(P\) cyclically permute the coordinates.
At position \(i=vd+r\), \(0\le i\le d^2\), \(0\le r<d\), put
\[
 m_0=d+1,\qquad m_r=d\ (r>0),\qquad
 D_{r,v}=\operatorname{diag}_{a=0}^{d-1} e^{2\pi i av/m_r}.
\]
Define a product of \(d^2+1\) positive copies of its argument by
\[
 \mathcal F(W)=\prod_{i=0}^{d^2} D_{r,v}P^i W P^{-i}D_{r,v}^{-1},
\]
in increasing order from the left.
For \(W=D_0+E\in SL_d(\mathbb C)\) near \(I\), let \(D_0\) be the diagonal part and \(E\) the off-diagonal part.
Set \(p_d=3\) for \(d=2\) and \(p_d=2\) otherwise.
Then
\begin{equation}\label{eq:quiet}
 \|\operatorname{off}\mathcal F(W)\|\le C\|E\|^{p_d},\qquad
 \|\operatorname{diag}\mathcal F(W)-D_0\|\le C\|E\|^2 .
\end{equation}
The term with no insertion of \(E\) is \((\det D_0)^dD_0\), and \(\det D_0=1+O(\|E\|^2)\).
For a single insertion, moving it by \(d\) positions transfers one complete diagonal cycle from right to left.
That cycle is scalar.
The left and right factors therefore give the same multiplier on each matrix entry for every occurrence of the residue \(r\).
As \(v\) runs through \(0,\ldots,m_r-1\), the character sum on each off-diagonal entry vanishes, since \(m_r\ge d\).
This eliminates all single insertions.
For a qubit a product containing two off-diagonal insertions is diagonal, explaining the extra order in \eqref{eq:quiet}.

It follows that all iterates stay within distance \(1/2\) of identity on a fixed small complex neighborhood of \(I\).
In fact the off-diagonal errors are bounded by \(C_0^{-1}(C_0\|E\|)^{p_d^n}\) after \(n\) iterations, and the changes to the diagonal sum to \(O(\|E\|^2)\).
Define
\[
 B_n(W)=\operatorname{diag}\Log(\mathcal F^{\circ n}(W)),\qquad
 H_n(W)=\big((B_n)_{11}-(B_n)_{22}\big)/i ,
\]
using one-based indices for the two entries.
Cauchy's estimates on a smaller fixed neighborhood give bounds through two derivatives independent of \(n\).
Every determinant-one diagonal is fixed by \(\mathcal F\), so
\(H_n(I)=0\) and \(dH_n(I)[Z/2]=1\).

For unitary \(W\), \(B_n\) is traceless skew-Hermitian.
The locally Lipschitz logarithm and exponential give
\[
 \mathcal F^{\circ n}(W)=e^{B_n(W)}+O((C_0\|E\|)^{p_d^n}).
\]
For a diagonal \(T\in SU(d)\), the product of \(P^j T P^{-j}\) for \(1\le j<d\) equals \(T^{-1}\).
With \(S_{12}\) interchanging coordinates 1 and 2, \(T S_{12}T^{-1} S_{12}^{-1}=e^{Z H_n(W)}\) for \(T=e^{B_n(W)}\).
Use the cyclic product for the inverse and replace all \(T\)'s by \(\mathcal F^{\circ n}(W)\).
Conjugation by \(S_{12}\) reverses the desired phase.
Either sign thus costs \(O_d((d^2+1)^n)\) positive copies of \(W\) and additional controls with the same order of error at fixed \(d\).

\emph{Differentiation with unit weights.}
The available signs let us add or subtract each sampled angle once per use.
For \(q\ge2\) there are \(O(q^{3/2})\) points \(t_\ell\in[-1,1]\) and signs \(\epsilon_\ell\) with
\begin{equation}\label{eq:unitweights}
                  \sum_\ell\epsilon_\ell R(t_\ell)=R'(0)
                           \qquad(\deg R\le q).
\end{equation}
To see this set \(K_q=2q+1\), \(\theta_j=2\pi j/K_q\), \(0\le j<K_q\), \(a_0=1\) and \(a_j=1/q\) otherwise.
Use \(n_j=\lceil D_* q^{3/2}a_j\rceil\) pairs of points \(\sin(\theta_j\pm x_j/(2n_j))\), with the respective signs.
Here \(D_*\) is a sufficiently large absolute constant.
The function \(R(\sin\theta)\) is a trigonometric polynomial of degree at most \(q\).
For its nonconstant modes divide the desired identity by \(ik\), and at zero frequency impose the additional normalization \(\sum_jx_j=1\).
This gives
\[
 \sum_j e^{ik\theta_j}x_j\operatorname{sinc}(kx_j/(2n_j))=1
 \quad (|k|\le q),\qquad \operatorname{sinc} z=\sin(z)/z .
\]
The continuous value at zero is understood.
By the inverse discrete Fourier transform this is \(x=e_0\) plus the inverse transform of
\(\sum_j e^{ik\theta_j}x_j[1-\operatorname{sinc}(kx_j/(2n_j))]\), normalized by \(1/K_q\).
The right side is real for real \(x\).
In the box \(|x_j|\le2a_j\), every sinc argument has modulus at most \(1/(D_*\sqrt q)\).
Both \(1-\operatorname{sinc} z\) and the derivative of \(x(1-\operatorname{sinc}(cx))\) at \(z=cx\), which is \(1-\cos z\), are \(O(z^2)\).
Since \(\sum a_j=3\), the correction has sup norm \(O(1/(D_*^2 q))\) and Lipschitz constant \(O(1/D_*^2)\) in the norm \(\max_j |x_j|/a_j\).
Thus the right side maps the box into itself contractively.
Its fixed point gives \eqref{eq:unitweights} with \(\sum_j n_j=O(q^{3/2})\).

Suppose now that both \(\|W(0)-I\|\) and \(\sum_s\|T_s\|\) are at most a small \(\delta\).
For real inputs and complex \(t\), \eqref{eq:mark} gives
\(\|W(t)-I\|\le\delta+e^{|t|\delta}-1\).
Hence \(H_n(W(t))\) is holomorphic and uniformly bounded for \(|t|\le c/\delta\) with \(c/\delta\ge2\).
Its Taylor polynomial of degree \(q\) has error \(O((\delta/c)^{q+1})\) on the sample interval.
Put \(n=\lceil\log_{p_d}q\rceil\) and apply \eqref{eq:unitweights} to that polynomial.
The ideal phase gates commute, and telescoping the actual products gives
\begin{equation}\label{eq:phaseextract}
 \begin{aligned}
   &\exp\!\left(Z\,\left.\frac{d}{dt}H_n(W(t))\right|_{t=0}\right)
      \quad\text{to error }O\big(q^{3/2}(C\delta)^q\big),\\
   &O(q^{a_d})\ \text{copies and controls},\quad
   a_d=\tfrac32+\log_{p_d}(d^2+1)<m .
 \end{aligned}
\end{equation}
For \(d=2\) we have \(\log_3 5<3/2\) because \(25<27\).
For \(d\ge3\) it holds already at \(d=3,k=1\), and the margin increases with \(d\).
It is this strict inequality that will pay for the repeated extraction of small frequencies.

\subsection{Spectral coordinates supplied by positive words}\label{app:chart}

Use \(m\) real coordinates \(u_i\) from orthonormal Hilbert--Schmidt bases of the input Lie algebras.
First we need fixed positive words approximating prescribed analytic gates in \(C^1\) on a slightly enlarged product of balls, still strictly within the log charts.
We justify this strengthening of Lemma~\ref{lem:continuous} for exponentials of linear functions.

For signed words the sum and bracket limits in that proof also hold in \(C^1\).
Indeed the supremum norm plus the sum of supremum norms of first partials is submultiplicative, and the exponential series gives the same product remainders there.
The coordinates themselves can be approximated in \(C^1\) by polynomials in adjoint entries.
On the enlarged balls \(\Log(\Ad_{e^X})=\ad_X\), since the eigenangle differences have magnitude strictly below \(\pi\).
The linear map \(X\mapsto\ad_X\) is injective.
Thus each coordinate is a smooth function of adjoint entries on a neighborhood of the image.
Multiply by a smooth cutoff equal to one on the image, extend by zero to a box, and approximate there by polynomials in \(C^1\).
For instance tensor Bernstein polynomials converge with their first derivatives, since each derivative is the Bernstein average of scaled adjacent differences, converging uniformly by uniform continuity of the derivative and concentration of the binomial weights.

For each inverse letter of a fixed signed approximation use the deterministic sweep \eqref{eq:sweep} of Theorem~\ref{thm:reverse}(a) on a further enlarged ball at operator error \(\tau\).
The length is \(O(\log(1/\tau))\).
The first and second coordinate derivatives of an input exponential have norm at most one by the integral formulas for derivatives, with an inserted direction of norm at most one.
Thus the second derivative of the error is \(O(1+\log^2(1/\tau))\).
A forward difference with step \(\sqrt\tau/(1+\log(1/\tau))\) bounds its first derivative on the smaller ball by \(O(\sqrt\tau(1+\log(1/\tau)))\).
All signed limits here can use determinant-one representatives, and the known scalar in \eqref{eq:sweep} removes the phase.
This proves the claimed fixed \(C^1\) approximation.

Set
\[
 \sigma=\pi/(2d),\quad \gamma_j=\sigma(j-(d+1)/2),\quad
 C=\operatorname{diag}(e^{i\gamma_j})_{j=1}^d,\quad
 H=\operatorname{diag}(-1/2,0,\ldots,0,1/2).
\]
Choose \(a>0\) so small that \(a|u_i|<\sigma/100\) throughout the enlarged balls.
Fix positive words \(S_i\) approximating \(e^{iau_iH}\) sufficiently closely in \(C^1\), and put \(V_i=S_i C\).
The angles \(\lambda_{ij}\) of \(V_i\) are within \(\sigma/16\) of \(\gamma_j\) and \(\|\Log S_i\|<\sigma/16\).
Take circles of radius \(\sigma/4\) around the eigenvalues of \(C\), whose mutual distances exceed \(\sigma/2\).
The perturbation has norm below \(\sigma/16\), so the contour projections remain rank one along \(e^{v\Log S_i}C\), \(0\le v\le1\).
They give analytic eigenvalues and projectors, and the principal angles are analytic on this chart.
Use the largest gaps as coordinates \(x_i=g_i(u)=\lambda_{id}-\lambda_{i1}\).
They lie in \(I=((d-1)\sigma-\sigma/4,(d-1)\sigma+\sigma/4)\subset(0,\pi)\).
Every other positive gap lies outside \(\overline I\).

The model Jacobian is \(a I_m\).
Choose the approximation so that the maximum absolute row sum of \(Dg/a-I_m\) is below \(1/20\).
Integrating on line segments in the convex enlarged domain makes \(g\) injective, with lower Lipschitz constant \(19a/20\) in maximum norm.
Its inverse is analytic near \(K=g(\mathcal B)\), where \(\mathcal B\) is the original product of balls.
Write \(\Delta_{i,al}=\lambda_{il}-\lambda_{ia}\) for \(a<l\), so \(\Delta_{i,1d}=x_i\).
Every eigenline of the diagonal model has overlap \(1/\sqrt d\) with \(p=d^{-1/2}(1,\ldots,1)^{\mathsf T}\).
Require also that every eigenline of \(V_i\) have overlap at least \(1/(2\sqrt d)\) with \(p\).
These strict margins can all be imposed in a fixed neighborhood of \(K\) with closure in \(I^m\).

For integers \(j\ge0\), the rotation planes of the adjoint representation give
\begin{equation}\label{eq:tracegap}
 \tfrac12\left(\tr_{\mathfrak g}\Ad_{V_i^j}-(d-1)\right) I_D
   =\sum_{a<l}\cos(j\Delta_{i,al}) I_D .
\end{equation}
The trace times identity is a real linear combination of ordinary adjoints with a bounded number and weight of terms independent of \(j\).
Indeed \(\tr(T)I_D=\sum_{a,l} E_{al} T E_{la}\) for real matrix units, each a fixed linear combination of constant adjoints as in Lemma~\ref{lem:continuous}.
Composition with \(\Ad_{V_i^j}\) thus uses only terms \(\Ad_{A V_i^j B}\) with known \(A,B\), and the subtracted constant uses identity.
This is an identity of generators. A physical sequence will multiply their exponentials.

Apply \eqref{eq:tracegap} to products of cosines in the first \(m-1\) variables.
For an even function of each of these variables this amounts to summing its values over all tuples of positive gaps, one per coordinate.
The multiplicity at zero frequency is retained.
Only the primary tuple \((x_1,\ldots,x_{m-1})\) is in \(I^{m-1}\).
In the last coordinate we use a sequence that also implements its own return.

\subsection{The last coordinate from a phase sweep}\label{app:prefix}

Put \(V=V_m\), \(P=pp^\dagger\), \(B(s)=V e^{2\pi i sP}\) and \(B_j=B(j/L)\), of period \(L=\Lambda M\) in \(j\).
Here \(M\) is a row bandwidth and \(\Lambda\) a sufficiently large fixed integer.
In matrix order define
\[
 M_0=I,\qquad M_{j+1}=M_j B_j\quad (j\in\mathbb Z).
\]
The negative indices define comparison matrices, for instance \(M_{-1}=B_{-1}^{-1}\).
By the overlap condition the compression of \(V\) to \(p^\perp\) has spectral radius uniformly bounded by \(\rho_*<1\).
Indeed an eigenvalue of modulus one would require equality in orthogonal projection of the image of a unit vector and hence an eigenline of \(V\) perpendicular to \(p\).
Compactness supplies the uniform bound.
Lemma~\ref{lem:compression} gives
\[
       B_0\cdots B_{dL-1}=\omega I+O(\rho_*^L)
\]
for a known unit scalar \(\omega\).
Thus, within the full sweep, the prefix at \(j\ge0\) is \(M_j\), while the prefix at \(dL+j\) for \(j<0\) equals the full sweep times \(M_j\).
Putting marks at these locations realizes the conjugations of \eqref{eq:mark} for both signs of \(j\), \(|j|\le M\), with one row of \(O(M)\) calls.
The known phase can be removed at the end.
In particular the unmarked row returns exponentially close to identity.

The price of this return is that the phases of \(M_j\) vary with \(j\).
We need an analytic description of this variation to specify the marks.
Write \(x=(z,y)\), \(y=x_m\), and put \(s=j/M\).
For \(|s|\) at most a fixed small constant, we will use
\begin{equation}\label{eq:sweepresponse}
 G_j(x):=\tr_{\mathfrak g}\Ad_{M_j}
    =\sum_\mu a_\mu(x,s)e^{i M\Phi_\mu(x,s)}+O(e^{-cM}).
\end{equation}
There are a fixed number of terms.
Their amplitudes and phases, though dependent on \(M\), are uniformly bounded and holomorphic on a fixed complex neighborhood of \(K\) and \(s=0\).
On real arguments the phases are real.
Each \(\Phi_\mu(x,0)=0\), with
\(\partial_s\Phi_\mu(x,0)=\Delta_\mu(x)+O(M^{-1})\), where \(\Delta_\mu\) is zero or a directed gap of \(V\).
The positive gap \(y\) gives one term, written \((a,\Phi)\), with \(a(x,0)=1\).
All other initial slopes are separated modulo \(2\pi\) from the smaller interval on which we localize \(y\).

\emph{A basis that changes with the step.}
Use \(h=1/L\) and the variable \(v=jh\).
On a fixed complex tube in \(x\) and a disk \(|v|<r_*\), take \(\|B(v)-C\|<\sigma/10\), shrinking the sets if necessary.
For \(\|F-C\|<\sigma/8\), an analytic diagonalizer \(U(F)\) has columns
\(\Pi_a(F)e_a/\sqrt{\Pi_a(F)_{aa}}\) with the rank-one contour projections used above.
Indeed their distances from the coordinate projections are at most \(u/(\sigma/4-u)<1\) for \(u=\|F-C\|\), by the resolvent identity.
The columns are independent, and orthonormal for unitary \(F\).
Writing \(D(F)=U(F)^{-1}FU(F)\), comparison along the segment to the diagonal part gives on compact smaller neighborhoods
\[
 \|U(F)-I\|+\|D(F)-F\|\le C_0\|\operatorname{off} F\| .
\]
Start with \(R_0(v)=U(B(v))\) and define
\[
 \begin{aligned}
 F_j(v)&=R_j(v)^{-1}B(v)R_j(v+h),&
 U_j(v)&=U(F_j(v)),\\
 R_{j+1}(v)&=R_j(v)U_j(v),&
 F_{j+1}(v)&=D(F_j(v))U_j(v)^{-1}U_j(v+h).
 \end{aligned}
\]
Initially \(F_0=D(B)+O(h)\) on the disk of radius \(3r_*/4\).
Let \(r_j=3r_*/4-jAh\) and \(\eta_j=\sup_{|v|<r_j}\|\operatorname{off}F_j(v)\|\), also taking the supremum in the chosen tube.
Cauchy's estimate on the smaller disk gives
\(\|U_j(v+h)-U_j(v)\|\le C_0\eta_j/(A-1)\).
Therefore \(\eta_{j+1}\le C_1\eta_j/(A-1)\) and \(\|F_{j+1}-F_j\|\le C_2\eta_j\).
Choose \(A>2\) so the first ratio is at most \(1/2\).
All \(F_j\) then stay within \(O(h)\) of \(D(B)\), verifying the assumed neighborhoods by induction.
The products of the \(U_j\)'s and their inverses are uniformly bounded.
After \(n=\lfloor r_* /(4Ah)\rfloor\) steps, \(R=R_n\) satisfies
\[
 R(v)^{-1} B(v) R(v+h)
   =\operatorname{diag}_a(e^{i\ell_a(v)})+O(e^{-c/h})
\]
on the disk of radius \(r_*/2\).
The angles from \(D(F_n)\) have fixed analytic branches, real for real data, and
\(\ell_a(v)=\lambda_{ma}(x)+O(|v|+h)\).

\emph{One phase function for all the sampled positions.}
Write \(c_l\) for the Taylor coefficients of \(z/(e^z-1)\).
For \(D_*=\lfloor\kappa/h\rfloor\) put
\[
 \mu_a(v)=\sum_{l=0}^{D_*}c_l h^l\ell_a^{(l)}(v),\qquad
 \varphi_a(v)=\int_0^v\mu_a(w)\,dw .
\]
On a smaller disk, for some \(\rho_0>0\), \(\|\ell_a^{(l)}\|\le C l!\,\rho_0^{-l}\).
For fixed \(\kappa<\rho_0/8\) we have \(\mu_a=\ell_a+O(h)\) and
\[
 h^{-1}\int_v^{v+h}\mu_a(w)\,dw=\ell_a(v)+O(e^{-c/h}).
\]
To prove the second relation expand the average.
The coefficients of orders \(1,\ldots,D_*\) vanish by the inverse series of \((e^z-1)/z\).
For orders \(l+k>D_*\), the terms are
\(c_l h^{l+k}\ell_a^{(l+k)}(v)/(k+1)!\).
The \(c_l\) are bounded, and \((l+k)!/(k+1)!\le2^{l+k}l!\).
The resulting tail is \(O((D_*+1)D_*!(2h/\rho_0)^{D_*+1})\), exponentially small.

Choose \(\Lambda\) large enough that every position in use lies in these disks.
The moving bases telescope and the integrated phases add, giving for real data
\[
 M_j=R(0)\operatorname{diag}_a(e^{iL\varphi_a(j/L)})R(j/L)^{-1}
       +O(e^{-cL}).
\]
For negative \(j\) this follows by inverting the comparison from \(j\) to zero.
Unitarity bounds the sum of step errors and a polynomial factor is absorbed by reducing \(c\).
Finally \(\tr_{\mathfrak g}\Ad_M=|\tr M|^2-1\), by complexifying the adjoint action on traceless matrices.
In the square of the trace the amplitudes come from the diagonal entries of \(R(j/L)^{-1}R(0)\) and their conjugates, continued by reflection \(a^\sharp(x)=\overline{a(\bar x)}\).
The phases are differences of \(\Lambda\varphi_a(s/\Lambda)\).
This proves \eqref{eq:sweepresponse}, including its slope and amplitude assertions.
The basis changes enter only the classical calculation.

\subsection{How much accuracy each frequency needs}\label{app:bands}

We now work in the coordinates \(x\), writing \(f\) also for the scalar target composed with \(g^{-1}\).
Use real compact neighborhoods \(K_j=\{x:\operatorname{dist}_\infty(x,K)\le j\rho\}\), \(1\le j\le5\), with fixed \(\rho>0\) small enough that all chart and sweep estimates hold beyond \(K_5\subset I^m\).
The scalar \(f\) need only be analytic near \(K\).
We will first represent it by trigonometric polynomials, which can then be evaluated on the larger sets.

Take \(N\) a large power of two, eventually proportional to \(b\).
Split the integer frequencies \(\|\ell\|_\infty\le N\) into bands \(J/2<\|\ell\|_\infty\le J\), \(J=1,2,4,\ldots,N\), adding zero to \(J=1\).
For a table \(a\) with \(a_{-\ell}=\overline{a_\ell}\), write
\[
 \begin{gathered}
 f_J(x)=\sum_{\ell\ {\rm in}\ J}a_\ell e^{i\ell\cdot x},
 \qquad \eta_J=\sum_{\ell\ {\rm in}\ J}|a_\ell|,\qquad T_N a=\sum_J f_J,\\
 \phi_N(t)=\frac{t}{(1+\log_2(N/t))^2}\quad(1\le t\le N),\qquad
 Q_J=1+\phi_N(J),\\
 \|a\|_{\mathcal B}=\max_J J^{D_1}e^{\gamma Q_J}\eta_J,\qquad D_1=2m+8 .
 \end{gathered}
\]
Large frequencies receive a large penalty.
The denominator in \(\phi_N\) allows a smooth extension outside the chart while keeping an exponential penalty at the last band.

Let \(\mathcal A\) denote bounded holomorphic functions on a sufficiently small fixed complex tube about \(K\), real on real arguments, with the sup norm.
For small enough \(\gamma>0\) there is a real-linear table map \(S_N\) such that
\begin{equation}\label{eq:table}
 \|S_N f\|_{\mathcal B}\le C\|f\|_{\mathcal A},\qquad
 \|T_N S_N f-f\|_{\infty,K}\le C e^{-cN}\|f\|_{\mathcal A}.
\end{equation}
The tube can be chosen after we bound the response errors below.
To construct \(S_N\), take a finite union of boxes with dyadic endpoints containing \(K\) in its interior and contained with slack in the real part of the tube.
Convolve the indicator in each coordinate with \(h+1\) fixed narrow centered uniform densities for \(h=D_1+m+3\), then \(N\) more with half-widths
\[
 \lambda\, 2^{-a-2\lceil\log_2(1+\log_2 N-a)\rceil},
 \qquad a=\lfloor\log_2 j\rfloor,\quad 1\le j\le N.
\]
The total width parameter on block \(a\) is at most \(\lambda/(1+\log_2 N-a)^2\).
Small fixed dyadic widths and \(\lambda\) therefore keep the cutoff \(\chi_N\) equal to one on a neighborhood of \(K\) and its support inside the tube.

Define \(D_n=1+\log_2(N/n)\) for \(1\le n\le N\).
In each coordinate, differentiating distinct boxes as measures and leaving one for continuity bounds the derivatives of \(\chi_N f\) up to order \(h\) by \(C\|f\|_{\mathcal A}\), and the derivative of order \(h+n\) by
\[
               C\|f\|_{\mathcal A}(C_1 n D_n^2)^n .
\]
Indeed the reciprocal half-width for \(j\le n\) is at most
\(C j(1+\log_2(N/j))^2\le C'n D_n^2\).
Apply the product rule with the Cauchy bounds for \(f\).
If more than \(n\) derivatives fall on \(f\), the extra fixed powers of \(n+h\) are absorbed in \(C_1^n\).

At \(t=\|\ell\|_\infty\ge1\), integrate \(h+n\) times by parts in a maximizing coordinate.
Take \(u=\min(t,N)\) and \(n=\lfloor\gamma_0\phi_N(u)\rfloor\).
For small fixed \(\gamma_0>0\) and \(n\ge1\),
\[
 \frac{C_1 n D_n^2}{t}
 \le C_1\gamma_0
   \left(1+\frac{2\log_2 D_u+\log_2(2/\gamma_0)}{D_u}\right)^2
 \le \tfrac12 .
\]
At \(n=0\) keep just the first \(h\) integrations.
This proves the Fourier coefficient bound
\(C\|f\|_{\mathcal A}t^{-h}e^{-c\phi_N(u)}\).
There are \(O(t^{m-1})\) indices at radius \(t\), and
\(\phi_N(J/2)\ge\phi_N(J)/8\) for \(J\ge2\).
The absolute tail outside the box is \(O(e^{-cN})\|f\|_{\mathcal A}\).
Define \(S_N\) by sampling \(\chi_N f\) on a uniform torus mesh of side \(2N+1\).
Each omitted frequency folds onto one retained frequency, so the total coefficient error is bounded by the absolute tail.
Even after multiplication by \(N^{D_1}e^{\gamma(1+N)}\) this is bounded for small enough \(\gamma\).
These estimates prove \eqref{eq:table}.

\subsection{A word for one band}\label{app:bandword}

For \(M=A_* J\), where \(A_*\) is a large fixed power of two, we construct a positive marked word \(W_J(t,x)\) with \(O(M^m)\) sites.
The list of positions is independent of the coefficients, even when a mark vanishes.
Its output for the linear calculation is
\[
 \mathcal D_{J,n} f_J(x)=
       \left.\frac{d}{dt}H_n(W_J(t,x))\right|_{t=0}.
\]
For every \(n\), \eqref{eq:mark} makes this a real-linear map of the coefficients, provided the generators \(T_s\) are linear in them and the unmarked word is fixed.
We need
\begin{equation}\label{eq:twobounds}
 \begin{aligned}
 \sum_s\|T_s\|&\le C M^m\eta_J,\qquad
 \|W_J(0)-I\|_{\infty,K}\le C e^{-cM},\\
 \|\mathcal D_{J,n} f_J-f_J\|_{\mathcal A}&\le C e^{-cM}\eta_J .
 \end{aligned}
\end{equation}
The constants and tube are independent of \(A_*\) sufficiently large and of \(n,J,N\).
First we calculate the coefficients for an ideal sum of conjugations.
Then we bound the effect of the actual unmarked returns, which need only reach accuracy \(e^{-cM}\) even when \(M\ll N\).

\emph{The coefficient problem.}
Write \(x=(z,y)\) as in \eqref{eq:sweepresponse}.
For every \(|j|\le M\) we want a real cosine polynomial \(h_j(z)\) of bandwidth \(M\) in the outer \(m-1\) coordinates such that on \(K_3\)
\begin{equation}\label{eq:desiredresponse}
 \sum_{j=-M}^{M} G_j(z,y)
 \sum_{\beta_1,\ldots,\beta_{m-1}}
 h_j(\Delta_{1,\beta_1},\ldots,\Delta_{m-1,\beta_{m-1}})
       = f_J(z,y)+O(e^{-cM}\eta_J).
\end{equation}
Here \(\beta_i\) selects a pair of ordered eigenangles with positive gap.
Each cosine coefficient should be \(O(\eta_J)\).
Multiplying this equation by \(Z/2\) and expanding the traces as in \eqref{eq:tracegap} produces the desired linear sum.
The last factor uses \(G_j\) itself, so there is no subtraction of \(d-1\) for that factor.

\emph{The integral for a mark.}
Use cutoffs of the preceding construction at size \(M\).
Let \(\chi(z,u)\) equal one near \(K_3\) with support inside \(K_4\).
Let \(\sigma(s)\) equal one near zero and vanish outside \(|s|\le s_1<1/4\), where \(s_1\) is sufficiently small.
For a holomorphic amplitude \(B(z,u)\), to be chosen, form
\begin{equation}\label{eq:rowintegral}
 \widetilde h_j(z)=\frac{\sigma(j/M)}{2\pi}
        \int \chi(z,u)B(z,u)e^{-i M\Phi(z,u,j/M)}\,du .
\end{equation}
The factor in the exponential has the opposite phase from the desired term of \(G_j\).
If \(\Phi(z,y,s)=ys\) and \(a=1\), the sum would simply be Fourier inversion in \(y\).
We show how to correct its small deformation, retaining exponential accuracy.

We record the integration estimate used below.
In one variable, write the derivative of an oscillatory phase as \(\lambda b_0\), where \(b_0,b_0^{-1}\) are analytic and uniformly bounded on a fixed complex neighborhood.
For a bounded holomorphic amplitude of norm \(B_*\) times finitely many cutoffs as above, integration by parts \(n\) times gives a bound
\begin{equation}\label{eq:nonstat}
 C B_* \left(C' n(1+\log_2(M/n))^2/\lambda\right)^n,\qquad 1\le n\le M.
\end{equation}
To check it, the amplitude derivatives through order \(r\le n\) are bounded by
\(C B_* (C_1 n(1+\log_2(M/n))^2)^r\).
This remains true after an analytic change of variable on the support.
In the Taylor formula for the composition, an order-\(l\) derivative of the cutoff contributes a factor \(r!/l!\le n^{r-l}\) times at most \(C^r\) from products of analytic increments.
For the integrations use \(T v=\partial(b_0^{-1}v)\).
If \(\|\partial^j b_0^{-1}\|\le C_2 C_3^j j!\), the product rule and \(\binom{r+1}j j!\le n^j\) give by induction
\[
 \|\partial^r T^l v\|
   \le C B_*(2C_2)^l (C_4 n(1+\log_2(M/n))^2)^{r+l}
 \quad (r+l\le n)
\]
by taking \(C_4\ge 2C_3\) sufficiently large.
All integrations have compact support.
For \(\lambda\ge cM\) take \(n=\lfloor\gamma_1 M\rfloor\) with small fixed \(\gamma_1\) to get exponential decay and a summable factor \((cM/\lambda)^n\).

\emph{Selection of the primary phase.}
Insert \eqref{eq:rowintegral} into \(\sum_j G_j(z,y)\widetilde h_j(z)\).
Periodizing in \(s\) with period one and summing over the mesh gives, for each branch in \eqref{eq:sweepresponse},
\[
 \frac{M}{2\pi}\sum_{k\in\mathbb Z}\iint
 e^{iM(\Phi_\mu(z,y,s)-\Phi(z,u,s)-2\pi k s)}
 a_\mu(z,y,s)\sigma(s)\chi(z,u)B(z,u)\,du\,ds .
\]
The Fourier series used here converges absolutely by the cutoff regularity.
For now take the norm of \(B\) on a fixed complex neighborhood as \(B_*\).
Errors from \eqref{eq:sweepresponse} sum to \(O(e^{-cM}B_*)\).
The phase derivative divided by \(M\) is \(\Delta_\mu(z,y)-u-2\pi k+O(|s|+M^{-1})\).
Except for the primary branch at \(k=0\), its modulus is at least \(c(1+|k|)\) on the support.
Equation~\eqref{eq:nonstat} thus makes the sum of those terms exponentially small.
In the remaining integral insert a cutoff \(\rho_M(u-y)\) supported where \(|u-y|<\eta\) and equal to one for \(|u-y|\le\eta/2\).
Choose \(\eta\) within the buffer where \(\chi=1\), and then decrease \(s_1\).
The omitted part is exponentially small by the same estimate in \(s\).

For the local integral set
\[
 \zeta=\int_0^1 \partial_y\Phi(z,u+v(y-u),s)\,dv .
\]
The phase difference becomes \((y-u)\zeta\), and \(\partial_s\zeta=1+O(|s|+M^{-1})\) by the analytic slope estimate in \eqref{eq:sweepresponse}.
The inverse \(s=\nu(z,y,u,\zeta)\) is holomorphic on fixed neighborhoods of the diagonal and of \(\zeta=0\).
For example shrink the neighborhoods until the derivative above is within \(1/3\) of one and invert by contraction.
Set \(A(z,y,u,\zeta)=a(z,y,\nu)\partial_\zeta\nu\), with \(A(z,y,y,0)\) bounded away from zero.
The factor \(\sigma(\nu)\) may be replaced by a cutoff \(\theta_M(\zeta)\) supported in a small fixed interval about zero, equal to one on a smaller interval.
The difference is supported where \(|\zeta|\) is bounded below, so \eqref{eq:nonstat} in \(u\) at fixed \(\zeta\) bounds the change by \(O(e^{-cM}B_*)\).
All supports in this argument fit inside the inverse chart by the choice of \(s_1,\eta\).

\emph{Inverting the deformed phase.}
We have reduced the response, up to the estimated errors, to
\[
 \mathcal K_M B(z,y)=\frac M{2\pi}\iint
   e^{iM(y-u)\zeta}A(z,y,u,\zeta)B(z,u)
               \rho_M(u-y)\theta_M(\zeta)\,du\,d\zeta .
\]
Expand \(A=\sum_{l\ge0}A_l(z,y,u)\zeta^l\), with \(|A_l|\le C R_1^{-l}\) on a fixed complex neighborhood of the diagonal.
Keep \(|\zeta|\le R_1/2\) on the support.
For \(n=\lfloor\kappa M\rfloor\) with small fixed \(\kappa>0\), the tail from \(l=n\) has integral \(O(M2^{-n}B_*)\).
In the retained terms we may extend the integral in \(\zeta\) to the real line without its cutoff.
Indeed if \(\theta_M=1\) on \([-r_0,r_0]\), \(0<r_0<R_1\), the integral in \(u\) for \(A_l B\rho_M\) at \(|\zeta|\ge r_0\) is bounded by
\[
 C B_* R_1^{-l} 2^{-h}(r_0/|\zeta|)^h,\qquad
 h=\lfloor\gamma_2 M\rfloor ,
\]
by \eqref{eq:nonstat} for small enough fixed \(\gamma_2\).
Choose \(\kappa<\gamma_2/2\).
Integration against \(|\zeta|^l\) and summation over \(l<n\) cost only an exponentially small error.
Fourier inversion now gives
\begin{equation}\label{eq:rowseries}
 \begin{aligned}
 \mathcal K_M B&=\sum_{l<n} M^{-l} L_l B+O(e^{-cM}B_*),\\
 L_l B(z,y)&=(-i)^l\left.\partial_u^l
                  \big(A_l(z,y,u)B(z,u)\big)\right|_{u=y}.
 \end{aligned}
\end{equation}
The sign follows from the kernel \(e^{iM(y-u)\zeta}\), and \(\rho_M\) is constant near \(u=y\).

The leading coefficient is multiplication by the nonzero \(A_0(z,y,y)\).
On a fixed neighborhood of the support of \(\chi\), define
\[
 B_0=L_0^{-1} f_J,\qquad
 B_v=-L_0^{-1}\sum_{l=1}^v L_l B_{v-l},\qquad
 B=\sum_{v<n}M^{-v}B_v.
\]
We give the bounds justifying this inverse.
When composing operators of positive orders \(l_1,\ldots,l_a\) of sum \(v\), divide a fixed available complex margin \(\Delta>0\) among them in the proportions \(l_i/v\).
Cauchy's estimate on the corresponding disks costs at order \(l\)
\[
 C R_1^{-l} l!\left(\frac{v}{\Delta l}\right)^l
                 \le C(C'v/\Delta)^l .
\]
There are at most \(2^v\) ordered compositions, and the intervening \(L_0^{-1}\)'s are bounded.
Hence at total order \(v\le2n\) the sum of norms is at most
\(C(C''v)^v\) times the initial analytic norm.
This applies also to the product of the two truncated series in \eqref{eq:rowseries}.
Take \(2C''n/M\le1/2\) by decreasing \(\kappa\).
The inverse amplitude has a fixed remaining tube with \(B_*\le C\eta_J e^{C_1 J}\), using the frequencies of \(f_J\).
All orders \(1,\ldots,n-1\) cancel and the higher terms cost \(O(2^{-n}\eta_J e^{C_1 J})\).
Increasing the fixed multiple \(M/J\) absorbs this last exponential growth in \(J\) into all the exponential error bounds.

For the magnitude of the marks we need a better estimate on the real domain.
At distance \(\Delta\) from the real support the bound on \(f_J\) is \(\eta_J e^{mJ\Delta}\).
For order \(v\ge1\) use \(\Delta=\min(\Delta_0,v/J)\) in the same composition estimate, with fixed small \(\Delta_0\).
It gives
\[
 \sup_{\rm real}|B_v|\le
 C\eta_J e^{mJ\Delta}(C'v/\Delta)^v
 \le C\eta_J(C''\max(J,v))^v .
\]
Increasing \(M/J\) and decreasing \(\kappa\) once gives \(\sup_{\rm real}|B|\le C\eta_J\).

To obtain \(h_j\), take the real part of \(\widetilde h_j\) since \(G_j\) is real, reflect into each outer orthant by summing over signs and retain frequencies of absolute value at most \(M\) in each coordinate.
Only the primary positive outer tuple survives the support restriction before truncation.
The coefficients in \eqref{eq:rowintegral} and its outer Fourier transform can be defined by a uniform mesh of side \(2M+1\) in \((z,u)\).
For a frequency vector of maximum norm \(l>M\), reduce \(s_1\) so that the derivatives of \(M\Phi(z,u,j/M)\) in those variables have size below \(M/2\).
This is possible because \(\Phi(\cdot,0)=0\).
Integration in a maximizing frequency coordinate using \eqref{eq:nonstat} gives a bound \(C B_* e^{-cM}(M/l)^{\lfloor\gamma_3 M\rfloor}\) for a fixed \(\gamma_3>0\).
Thus the omitted and aliased tails, summed also over \(j\), are \(O(e^{-c'M}\eta_J)\).
The normalized mesh and the real bound on \(B\) give individual coefficients \(O(\eta_J)\).
This completes \eqref{eq:desiredresponse}.

\subsection{Returning the physical word and correcting its coefficients}\label{app:physicalrow}

The conjugators of the ideal list for \eqref{eq:desiredresponse} have the form
\[
      D_0 V_1^{l_1}D_1\cdots V_{m-1}^{l_{m-1}}D_{m-1} M_j D_m ,
\]
where \(0\le l_i\le M\), \(|j|\le M\), and the \(D_i\)'s are from a fixed finite list.
This follows by expanding the real matrix units in \eqref{eq:tracegap}, using the trace of \(\Ad_{M_j}\) in the last position.
There are \(O(M^m)\) marks, each of norm \(O(\eta_J)\).
Keep the full layout at zero coefficients and group the list by the tuple of controls.
Absorb the last known factor \(D_m\) into the marked generator by conjugation.
Within each group order the outer powers lexicographically, and for each outer tuple execute the last coordinate as a full marked sweep in the order of Appendix~\ref{app:prefix}.
There are \(O(M^{m-1})\) rows, each of length \(O(M)\) besides its marks.
At a transition from one conjugation to the next, the inverse of their common prefix is adjacent to that prefix and cancels.
For a fixed prefix the next power increases, leaving a nonnegative increment.
For coordinate \(i<m\) the total absolute increments including both ends are at most \(2M\) per prefix and there are \(O(M^{i-1})\) prefixes.
The outer traversal therefore uses \(O(M^{m-1})\) signed letters.
For each occurrence of \(V_i^{-1}=C^{-1}S_i^{-1}\) there, use \eqref{eq:sweep} on \(S_i\) with length parameter proportional to \(M\).
This gives cost \(O(M^m)\) for the whole positive word.
Remove the known scalar at each return and use the special-unitary lift of each inverse.
The individual errors are \(O(e^{-c M})\) on \(K_3\), and the product at \(t=0\) is exponentially close to identity there.

We next justify the analytic error bound in \eqref{eq:twobounds}.
We use the elementary fact that a holomorphic function bounded by \(C e^{C M}\) on a fixed tube, and by \(C e^{-cM}\) on the padded real set, is bounded by \(C'e^{-c'M}\) on a fixed smaller tube about any interior compact set.
Restrict to a complex line \(x+zv\) with \(v\) real, \(\|v\|_\infty=1\), and a disk of fixed radius \(R\) whose diameter stays in the padded set.
At \(z=i y\) the harmonic measure of the curved boundary of the upper half disk is \(4\arctan(y/R)/\pi\), by the map \((R+z)/(R-z)\).
Apply the two-constants inequality for \(\log|f|\) and take \(|y|/R\) small, reflecting for the lower half.
Such lines include every imaginary offset.
Common multiplicative factors in the two bounds are preserved.

Each unmarked row and each single inverse replacement uses \(O(M)\) analytic letters.
The preceding fact applies entrywise to its error, giving an exponentially small bound in a fixed tube about \(K_2\).
For the whole word we exploit cancellation, treating each ideal unmarked row as identity.
At each row boundary and step of the outer traversal, the ideal prefix and its inverse reduce to \(O(M)\) letters.
On a tube of width \(r\) each fixed signal and its inverse have norm at most \(e^{Cr}\) by real unitarity.
Write each actual factor as \((I+E)\) times its ideal counterpart and bring the errors to the left by conjugation with the preceding ideal prefixes.
Each moved error is bounded by \(C e^{-cM+C'Mr}\).
Choose \(r\) small and fixed.
A polynomial number of such errors still gives an exponentially small product error for every partial product.
Inside a row a prefix and its inverse have norms at most \(e^{O(M)}\) by the additional \(O(M)\) letters.
On the real \(K_2\) their adjoints differ from the ideal ones by \(O(e^{-c'M})\), including the negative indices via the return relation.

Now \eqref{eq:mark} gives a right-translated tangent within \(O(e^{-cM}\eta_J)\) of \(Z f_J/2\) on \(K_2\).
Applying \(dH_n\) at \(W_J(0)\) instead of \(I\) changes the result by that order by the uniform second derivative bound and \(\|W_J(0)-I\|=O(e^{-cM})\).
In the complex tube the response is holomorphic with crude bound \(\eta_J e^{O(M)}\) by the estimates on the prefixes.
The same half-disk argument applied to the scalar difference gives the second line of \eqref{eq:twobounds} on a fixed tube about \(K_1\).
This is where we choose the smaller tube defining \(\mathcal A\) in \eqref{eq:table}.
The choice is independent of sufficiently large \(A_*=M/J\).

\emph{One linear correction.}
Put
\[
 q_J=\max(2,\lceil N/Q_J\rceil),\qquad n_J=\lceil\log_{p_d}q_J\rceil,\qquad
 E_N a=\sum_J(f_J-\mathcal D_{J,n_J}f_J).
\]
By \eqref{eq:twobounds}, \(\|E_N\|_{\mathcal B\to\mathcal A}\le C\sum_J e^{-cA_*J}\).
Fix \(A_*\) large enough that \(\|S_N E_N\|\le1/2\).
Use the same layout, processors and discretized coefficient maps throughout the finite linear equation
\begin{equation}\label{eq:correcttable}
                         a=S_N(f+E_N a).
\end{equation}
Iteration from zero gives defect \(O(e^{-cN})\) in \(O(N)\) steps and \(\|a\|_{\mathcal B}\le C\|f\|_{\mathcal A}\).
Since \(T_N\) is bounded on real inputs by \(\sum_J J^{-D_1}\) in the table norm, \eqref{eq:table} yields
\[
       \sum_J \mathcal D_{J,n_J}f_J=T_Na-E_Na=f+O(e^{-c'N})\quad\text{on }K .
\]
Only \(E_N\), the difference of the two responses, needs to be small on the complex tube.
The compensation includes every deviation of the unmarked returns at low frequencies.

\subsection{Total size and generation}\label{app:tablecost}

Divide the computed table by a large fixed integer \(R\), then repeat the resulting scalar circuit \(R\) times.
This is valid because each response is linear and the desired phases commute.
The total norm of the marks at scale \(J\) is bounded by
\(C A_*^m J^{m-D_1}e^{-\gamma Q_J}/R\).
Since \(Q_J\le 1+J\), by choosing \(A_*\) large and then \(R\) large we can bound both this norm and \(\|W_J(0)-I\|\) by
\(\delta_0 e^{-c_0 Q_J}\) with a sufficiently small fixed \(\delta_0>0\).
The correction \eqref{eq:correcttable} uses the final \(A_*\).
Apply \eqref{eq:phaseextract} at \(q_J\).
As \(q_J Q_J\ge N\), the sum of the errors is at most a polynomial in \(N\) times \(e^{-cN}\).
Thus a dyadic \(N\) between two sufficiently large fixed multiples of \(b\) suffices.
Each band costs \(O(J^m q_J^{a_d})\) sites.
Writing \(J=N2^{-s}\) gives \(q_J\le C 2^s(1+s)^2\) and
\[
 \sum_J J^m q_J^{a_d}
 \le C N^m\sum_{s\ge0}2^{-(m-a_d)s}(1+s)^{2a_d}
 =O(N^m).
\]
This proves the upper bound of Theorem~\ref{thm:analytic}.

\emph{Computing the controls.}
With effective strict margins, holomorphic bounds and evaluation routines the bit cost is polynomial in \(N\) at fixed data, apart from the supplied evaluations and the fixed chart.
To find the fixed \(C^1\) approximants, enumerate words with algebraic controls and certify their strict bounds on refined covers.
On finitely many inverse neighborhoods inside the enlarged chart, \(u\mapsto u+(x-g(u))/a\) has derivative norm below \(1/20\).
Use closed iteration balls there and the same local inversion after preconditioning the target coordinates by their derivative.

The cutoff widths share a dyadic denominator \(O(N)\), since \(2^a(1+\log_2 N-a)^2=O(N)\).
The truncated powers in Appendix~\ref{app:classical} therefore need tables of polynomial size and bit length.
Each sweep recursion uses \(O(L^2)\) points \(v+j/L\) and \(O(L)\) levels of bounded sensitivity.
Contour quadrature for the spectral projections converges geometrically by the fixed separating annuli.
Integrate \(\ell_a\) in its disk, using endpoint differences of \(\ell_a^{(l-1)}\) for a derivative of order \(l>0\).
Cauchy quadrature on a smaller circle of fixed radius \(r_c\) needs only \(O(L\log(2L))\) extra bits for \(l!r_c^{-l}\) when \(l=O(L)\).

In \eqref{eq:rowseries} expand about \(u=y,\zeta=0\), cancelling the divided difference termwise and matching degrees for the inverse series.
Keeping \(y\)-derivatives of \(B_v\) through order \(n-v\) supplies those needed for each later coefficient.
Order \(4n+10\) of the initial series suffices, with polynomially many coefficients in fixed dimension.
For real evaluations, a difference of order \(l\) averages the derivative over offsets at most \(lh_0\) and amplifies errors by at most \((2/h_0)^l\).
Cauchy's next-derivative bound thus allows step \(h_0=2^{-\operatorname{poly}(N)}\) with polynomial precision.

Evaluate \(W_J(0)\) and its tangent on the first mesh for each real basis vector to obtain \(S_NE_N\).
The largest table weight is \(N^{D_1}e^{\gamma(1+N)}\).
Fixed analytic margins, the composition estimates and factorial bounds keep coefficients and reciprocal pivots below \(\exp(\operatorname{poly}(N))\).
Over polynomially many operations, polynomial guard precision therefore keeps the linear part of \eqref{eq:correcttable} below \(3/4\) in norm and its constant error exponentially small.
Rounding by at most \(u\) per iteration costs at most \(4u\) in total.
Use the uniform contraction for the sinc equations and round the final rotations to a fixed fraction of \(\varepsilon\) divided by the site count.

\section{A single hard target near any analytic map}\label{app:hard}

To prove Corollary~\ref{cor:nearby}, we choose a perturbation of \(F_0\) at each scale that lies beyond a finite net of short words.

Put \(D=d^2-1,\ m=kD\). On each traceless Hermitian \(-iX_j\) use the real and imaginary parts of upper off-diagonal entries and the first \(d-1\) diagonal entries as real coordinates.
Concatenate and divide by eight to obtain \(x\in\mathbb R^m\).
Then \(\|x\|_\infty\le\max_i r_i/8<1/4\) and \(\max_i\|X_i\|\le 8D\|x\|_\infty\) by expansion in matrix units.
We seek \(F(x)=F_0(x)e^{if(x)Z}\), where \(Z=\operatorname{diag}(1,-1,0,\ldots,0)\).
The scalar \(f\) will be holomorphic on the open unit polydisk and real for real \(x\).

At stage \(j\ge1\) let \(h=\nu_2(j)\), the exponent of two dividing \(j\).
Use a cube of half-width \(\rho=2^{-\ell}\) centered at zero with \(\ell=\ell_0+h\).
Fix an integer \(\ell_0\) large enough that even the largest doubled cube lies inside the original log balls.
Let \(p=p_0 8^j,\ e_j=2^{-p}\), with \(p_0\) a sufficiently large power of two, and set
\[
 K=\left\lfloor\frac{p}{64m(\ell+2)}\right\rfloor,\qquad
 Q=\left\lfloor\frac{K^m}{32C}\right\rfloor,\quad C=4D+8 .
\]

\subsection{Separated target blocks}
For each array of \(K^m\) coefficients consider
\[
 \begin{gathered}
 P(x)=\sum_{\alpha\in\{1,\ldots,K\}^m}a_\alpha
        \prod_{i=1}^m T_{2(\alpha_i+s)}(x_i/\rho),\\
 a_\alpha\in 2^{-3p/4}\{0,1,\ldots,2^{p/4}-1\},\qquad
 B_j=P-\mathcal T_s P ,
 \end{gathered}
\]
where \(T_n(\cos t)=\cos(nt)\) and \(\mathcal T_s\) is the Taylor polynomial at zero of total degree at most \(s\).
The recurrence gives \(|T_n(z)|\le(1+2|z|)^n\) for complex \(z\).
Each Taylor coefficient of \(P\) is bounded by its supremum on the unit polydisk by Cauchy's inequality. Thus on that polydisk
\[
 |B_j|\le\left(1+\binom{m+s}{s}\right)p^m
   2^{-p/2+2m(K+s)(\ell+2)}\le2^{-p/4}.
\]
Choose \(p_0\) so large that \(K\ge\max(s,32C)\), the displayed bounds hold, and
\(\sum_{j\ge1}2^{-p_j/4}<\min(\xi,1/128)\), with \(p_j=p_0 8^j\).
Indeed \(2m(K+s)(\ell+2)\le p/16\), and \(\ell\le\ell_0+j\).
The series \(f=\sum_j B_j\) converges uniformly, has zero derivatives through order \(s\) at zero, and has tail after stage \(j\) smaller than \(e_j\).
Consequently the target agrees with \(F_0\) through that order and differs by less than \(\xi\) in uniform distance.

Fix the earlier choices. Use the tensor grid \(x_i=\rho\cos((2a-1)\pi/(2L))\), \(1\le a\le L=2(K+s)+1\).
The one-variable Chebyshev polynomials through degree \(L-1\) are orthogonal under the uniform grid measure, with squared norm \(1/2\) at each positive degree, by the finite cosine sum.
Every selected frequency is greater than \(s\).
The Taylor subtraction is therefore orthogonal to every selected product.
Each coefficient difference equals \(2^m\) times a grid average of the difference of the partial sums against the corresponding cosine product.
Two different choices must differ somewhere by at least \(2^{-3p/4-m}>64e_j\) for large \(p_0\).

To test a word \(W\) on this grid define
\[
 \Phi_x(W)=\Im(A_{11}\overline{A_{22}}),\qquad A=F_0(x)^{-1}W .
\]
This expression is phase invariant and \(2\)-Lipschitz for \(\dist\).
For a target \(F_0(x)e^{iyZ}\) the baseline cancels and the test gives \(\sin(2y)\), whose derivative is at least one on the range of the partial sums.
Thus the \(2^{pK^m/4}\) choices have pairwise witness separation greater than \(64 e_j\) on this grid.

\subsection{A finite net even for unrestricted one-input runs}

For any positive integer \(A\), exponentiating traceless Hermitian logs times \(i\) on an unscaled coordinate mesh of spacing \(2^{-A}\) in \([-7,7]^D\) gives a net of \(SU(d)\) of size at most \(2^{D(A+4)}\) and radius \(D2^{-A}\).
Indeed, choose eigenangles in \([0,2\pi)\) and subtract \(2\pi\) from as many as needed to make their sum zero.
The resulting log has norm at most \(2\pi\). Arbitrary control phases are immaterial.

When \(k=1\), first replace each grid input by a nearby gate of order dividing \(M=2^{p+c}\), with \(2^c\ge256dm\) fixed.
Diagonalize the traceless Hermitian log, round its first \(d-1\) eigenvalues to multiples of \(2\pi/M\), and fix the last by zero trace.
The log error is at most \(\pi(d-1)/M\).
Approximating the eigenbasis to \(1/M\) from the preceding net costs at most \(2\|X\|/M\) in the original log.
Thus one may search a finite list of net bases and integer eigenvalue tuples to obtain scaled coordinate error below \(e_j/(16m)\), with slack for finite-precision comparisons.
The perturbed grid is in the doubled cube.
We evaluate the test with \(F_0\) at the same rounded point, so only the perturbation enters the target separation.
Cauchy's bound on the half polydisk gives first partials of the partial sums at most \(1/64\).
The witness separation thus remains above \(32 e_j\) on the rounded grid.
For \(k>1\) retain the original grid.

Take \(A=p+\lceil\log_2(16D(Q+1))\rceil\).
At most \(Q\) signed queries allow at most \(Q+1\) fused controls.
Replacing these by net points costs at most \(e_j/16\) by telescoping, with list size at most
\[
 (Q+1)(2k)^Q\,2^{D(A+4)(Q+1)}.
\]
For one input also include words with at most \(Q\) non-scalar controls and any number of signed queries.
Their intervening integer powers all reduce modulo \(M\) on the rounded grid, giving a further list of size at most
\[
 (Q+1)M^{Q+1}2^{D(A+4)Q}.
\]
This reduction uses the same period at every test point and does not assume a bound on the exponents.
For large enough \(p_0\), \(A+4,p+c\le2p\) and \(\log_2(Q+1),\log_2(2k)\le p\), since \(Q\le p^m\).
These inequalities and the earlier choices can all be imposed by doubling \(p_0\) until the respective polynomial versus exponential bounds hold and remain monotone.
The base-two logarithm of the combined size is at most \(Cp(Q+1)\le pK^m/16\).

\Needspace{7\baselineskip}
\subsection{Selecting a single function}

For each finite test choose an approximation to the maximum witness discrepancy of each candidate partial sum from each net word on the chosen grid to absolute error at most \(e_j\).
Discard a candidate if any approximated discrepancy is at most \(8e_j\).
Each net word discards at most one candidate by separation, so at least one survives.
Choose the first survivor in lexicographic order. For computable data, fix the approximation rule by taking the lower endpoint of a dyadic enclosure refined by precision doubling to width at most \(e_j\).
The true discrepancy exceeds \(7e_j\).
The later tail changes the witness by at most \(2e_j\), and control rounding costs at most \(e_j/8\) in witness value.
Thus error \(e_j\) is impossible for any word covered by either list.

For any smaller product of positive radii take their minimum \(r\), and choose one \(h\) whose doubled cube lies in that ball.
Stages with this \(h\) are spaced by \(2^{h+1}\), so consecutive \(p_j\) there have fixed ratio \(8^{2^{h+1}}\).
For all sufficiently small \(\varepsilon\), the last such stage with \(p_j\le\log_2(1/\varepsilon)\) has \(p_j=\Omega_r(b)\) for fixed \(d,k\).
It requires more than \(Q=\Omega_{d,k,r}(b^m)\) calls, proving the assertions.
For computable \(F_0\), the phase-invariant comparison at each grid point is computable to the indicated accuracy.
The effective tail bound then makes the single selected target computable.
Taking \(F_0=I\) and \(s=1\) gives a generator \(J=i f Z\) defined throughout the log balls.
Its lower bound on arbitrarily small fixed balls implies the same lower bound on every larger ball.

\section{Query bounds for coherent amplification}\label{app:amp}

\subsection{The mixing bound from two trajectories}\label{app:mixlower}

Fix a word and its identity trajectory \(u_l\) as in Sec.~\ref{sec:amp}, with final unit vector \(\psi_*\).
For \(4\alpha\le T\le r/8\), put \(\zeta=2\alpha/T\le1/2\).
Choose a unit vector \(g\in\ran P\) orthogonal to \(\psi_*\). Such vectors span a space of dimension at least \(h-1\).
Set
\[
 v=\zeta s+\sqrt{1-\zeta^2}\,g,\qquad V=vv^\dagger,\qquad
 U(z)=I+(z-1)V .
\]
For \(z=e^{i\theta}\), multiplication by \(e^{-i\theta/d}\) realizes the traceless generator \(i\theta(V-I/d)\), of norm at most \(r\) whenever \(|\theta|\le r\).
The scalar affects only the output phase.
On the two arcs \(T\le|\theta|\le8T\), the projected amplitude obeys
\[
 \|PU(z)s\|=2|\sin(\theta/2)|\zeta\sqrt{1-\zeta^2}
 \ge(4/\pi)\alpha\sqrt{1-\zeta^2}\ge\alpha .
\]
The required output ray is \(g\) throughout both arcs.

\emph{An interior point.}
For the unphased \(U(z)\), the output \(\psi(z)\) is a vector polynomial since every call is forward.
Each factor is a contraction on the closed disk.
Set \(\lambda=T\log100/\log(1/\nu)\) and \(x=1-\lambda\).
By the trace error, every scalar component perpendicular to \(g\) has modulus at most \(\nu\) on the two arcs and at most one elsewhere on the circle.
Subharmonicity of its log modulus gives a bound \(\nu^\omega\) at \(x\), where the harmonic measure satisfies
\[
 \omega=\frac1\pi\int_T^{8T}
 \frac{1-x^2}{(1-x)^2+2x(1-\cos\theta)}\,d\theta
 \ge\frac{(2-\lambda)\lambda}{\pi T}\int_1^8\frac{du}{1+u^2}
 >0.36\lambda/T .
\]
Here \(0<\lambda\le T\le\pi/24\).
Projecting onto the direction of the orthogonal component at \(x\) gives
\(\|(I-gg^\dagger)\psi(x)\|\le100^{-0.36}<0.20\).

\emph{Comparing overlaps.}
A call at this interior point scales the component along \(v\) by \(x\).
Let \(w_l\) be the state immediately before this call, using the unnormalized interior trajectory.
The drop in squared norm at call \(l\) is \((1-x^2)\|Vw_l\|^2\).
The sum of these losses is at most one.
The controls preserve the inner product of the two trajectories, and each query changes it by \((x-1)\langle Vu_l,Vw_l\rangle\).
With \(A_g=\sum_l\|Vu_l\|^2\), telescoping from initial overlap one and applying Cauchy--Schwarz gives
\begin{equation}\label{eq:interior}
 1-|\langle\psi_*,\psi(x)\rangle|
 \le (1-x)\left|\sum_l\langle Vu_l,Vw_l\rangle\right|
 \le\sqrt{\lambda A_g/(1+x)} .
\end{equation}
Since \(g\perp\psi_*\), the left side of \eqref{eq:interior} exceeds \(0.80\), giving \(A_g\ge0.64/\lambda\).

Choose \(h-1\) orthonormal vectors in \(\ran P\cap\psi_*^\perp\) and average over these vectors and their negatives.
The opposite signs cancel the cross term in \(|\langle v,u_l\rangle|^2\).
Bessel's inequality gives
\[
 \frac{0.64}{\lambda}\le\mathbb E_g A_g
 \le \zeta^2\sum_l|\langle s,u_l\rangle|^2+
 \frac{1-\zeta^2}{h-1}\sum_l\|Pu_l\|^2
 \le \zeta^2 Q+\frac{M_P}{h-1}.
\]
Substitution of \(\lambda\) and \(\zeta\) proves \eqref{eq:mixing}.

\subsection{Rotation at the scale of the projection}\label{app:rotate}

Write \(y=(Us)^\dagger s\,PUs\).
Its ray is \(g\), and its real and imaginary coordinates \(x\in\mathbb R^{2h}\) in a known basis of \(\ran P\) are analytic on the full log ball.
Since \(\Re(s^\dagger Us)\ge\cos r\) and \(a^2+|(Us)^\dagger s|^2\le1\),
\[
                   \alpha\cos r\le \|x\|=\|y\|\le1/2 .
\]
Some doubling of \(x\) therefore has norm between one and two.
Our sequence performs a rotation at that scale without measuring which scale it is.

For a fixed real analytic coordinate \(f\) and fixed Hermitian \(H\), Appendix~\ref{app:scale} gives
\begin{equation}\label{eq:magnify}
 \exp(it f H)\quad\text{at error }\eta
 \quad\text{in } O((1+|t|)\eta^{-c})\text{ sites}
\end{equation}
for a fixed \(c\).
The linear dependence on the multiplier is crucial.
If a phase is the gap of an available gate, integer multiples cost just as many repetitions after a single change of basis at each end.
Errors at the ends add only twice.
An error in the gap itself would accumulate on every repetition.
We therefore expand \(f\) in the actual gaps of constructed words and correct the coefficients before taking powers.

To see how the phase gates yield a state, identify \(z\in\mathbb R^{2h}\) with \(v(z)\in\ran P\) in the chosen basis, so \(v(x)=y\).
Set
\[
 A(z)=v(z)s^\dagger-sv(z)^\dagger,\qquad
 B(z)=\tfrac\pi2 [\chi(\|z\|)-\chi(\|z\|/2)] A(z/\|z\|).
\]
Here \(\chi\) is a smooth step equal to zero through \(1/2\) and one from \(1\) onwards, and \(B(0)=0\).
Only the annulus \(1/2\le\|z\|\le2\) contributes.
All \(B(2^l x)\) rotate the same plane.
With \(L=\lceil\log_2(1/(\alpha\cos r))\rceil\),
\[
 \prod_{l=1}^L e^{B(2^l x)}
   =\exp\!\left(\tfrac\pi2 A(x/\|x\|)\right),
\]
because the angles telescope.
The product sends \(s\) to \(y/\|y\|\).

There is a difficulty with using phases to encode the doubled arguments.
After a coordinate exceeds \(\pi\) in magnitude its periodic value may reenter the annulus.
Before this happens, however, an earlier doubling must have put that coordinate between \(\pi/2\) and \(\pi\) in magnitude.
We use these earlier phases to switch off every false return.

Let \(B_{\rm per}\) be the periodic extension from \([-\pi,\pi]^{2h}\) and let \(K\) negate \(s\) and fix \(s^\perp\), up to a scalar making the determinant one.
For \(z=2^l x\), form
\begin{equation}\label{eq:onoff}
       G_l e^{-B_{\rm per}(z)/2}G_l^{-1} e^{B_{\rm per}(z)/2}.
\end{equation}
Choose \(G_l=K\) when \(\|z\|\le2\), so conjugation negates \(B\).
Choose \(G_l=I\) when \(\|z\|_\infty>\pi\), so the product is identity there.
Inside the cube with \(\|z\|>2\), \(B_{\rm per}\) vanishes.
The extension is smooth since \(\|z\|_2\ge\|z\|_\infty=\pi>2\) everywhere on the boundary.
Appendix~\ref{app:periodic} implements \(G_l\) by combining the earlier phases.

\subsection{Magnifying an analytic scalar}\label{app:scale}

To prove \eqref{eq:magnify}, use the \(m=d^2-1\) spectral coordinates \(x\) of Appendix~\ref{app:analytic}.
Write \(g_n(x)\) for the constant one or the real Fourier modes \(\cos(n\cdot x),\sin(n\cdot x)\), using one representative of each nonzero pair \(\pm n\).
The index includes the mode type.
Let \(J\) be the least power of two above \(J_0+\|n\|_\infty\), and use the marked word of Appendices~\ref{app:bandword} and \ref{app:physicalrow} for the single mode \(g_n\).
Only the upper frequency bound \(J\) is used in constructing that word.
It has length \(O(J^m)\), total mark norm \(O(J^m)\), unmarked error \(O(e^{-cJ})\) and right-translated derivative
\((Z/2)g_n+O(e^{-cJ})\) on a fixed real neighborhood of \(K\).

Choose \(p>3m+3\), \(\tau_n=J^{-p}\).
For the nominal diagonal \(C\) of Appendix~\ref{app:chart}, let \(\Delta_*\) be its first eigenangle minus its second.
Let \(\Delta_n(x)\) be this labeled difference for the actual word \(V_n=CW_J(\tau_n,x)\).
Expansion of \eqref{eq:mark} gives
\[
 V_n=C e^{\tau_n Z g_n/2}+O(e^{-cJ}+J^{2m}\tau_n^2),\qquad
 y_n=(\Delta_n-\Delta_*)/\tau_n=g_n+O(J^{2m-p}) .
\]
The gap estimate follows from the fixed separation of the nominal eigenvalues.
For derivative bounds recall that each unmarked prefix reduces, apart from exponentially small return errors, to \(O(J)\) letters.
On a complex tube of width \(c_0/J\) its norm and inverse norm are therefore \(O(1)\), by the prefix estimate in Appendix~\ref{app:physicalrow}.
Equation~\eqref{eq:mark} gives \(V_n-C=O(J^m\tau_n)\) there.
The gap has its analytic continuation around the simple eigenvalues of \(C\).
Cauchy's estimate gives pure derivatives of order \(l\) of \(y_n\) bounded by \(C_l J^{m+l}\) on a smaller fixed real neighborhood, for every fixed \(l\).

Choose a smooth cutoff \(\chi_0\) equal to one on \(K\) with support inside this real neighborhood.
Use the norm \(\|c\|_w=\sum_n w_n |c_n|\), \(w_n=(J_0+\|n\|_\infty)^s\), with fixed \(s>p+m+2\).
Define the linear operator \(E\) on modes by \(E g_n=\chi_0(y_n-g_n)\), extended by zero on the torus.
For \(J_0\) large, \(\|E g_n\|_w\le w_n/2\) for every \(n\), hence \(\|E\|_{w\to w}\le1/2\).
Indeed for frequencies up to \(J^{1+\epsilon}\) the weighted sum is
\(O(J^{2m-p+(1+\epsilon)(s+m)})\).
Above this threshold \(l>s+m\) integrations by parts in a maximizing coordinate give
\(O_l(J^{m+l+(1+\epsilon)(s+m-l)})\).
Choose \(\epsilon>0\) so \(\epsilon(s+m)<p-3m\), then \(l\) so \(\epsilon l>2m+\epsilon(s+m)\).
Both sums are \(o(J^s)\), uniformly as \(J_0\) increases.

Thus, writing \(F=\chi_0 f\) in the chart and \(P_R\) for frequency truncation at \(R\), the finite solve \(c=P_R(F-Ec)\) has \(\|c\|_w\le2\|F\|_w\).
This last norm is finite by smoothness.
On \(K\), \(f-\sum_n c_n y_n=(1-P_R)(F-Ec)\), bounded by \(O(R^{-s})\).
Take \(R=O(((1+|t|)/\eta)^{1/s})\) with a sufficiently large constant.

Diagonalize \(H\) by known controls and remove its scalar part.
It is enough to produce the pair of opposite phases with angle
\(t h c_n(\Delta_n-\Delta_*)/\tau_n\) for fixed eigenvalue coefficients \(h\).
Split \(t h c_n/\tau_n=a+\lambda\) into an integer \(a\) and \(|\lambda|\le1\).
The nominal phase is known.
The derived positive input \(T_n=V_n C^{-1}\) lies in a fixed small log ball for large \(J_0\).
On a larger such ball the unitary \(A(T)\) obtained by projecting the standard basis vectors onto the corresponding eigenlines of \(TC\) and normalizing is real analytic, as is the labeled angle difference \(\Delta(T)\).
Apply Theorem~\ref{thm:analytic} to \(A,A^\dagger\).
In \(A(T_n)^\dagger V_n^{|a|}A(T_n)\) the errors of these changes of basis are paid only at the two ends.
For a diagonal unitary the product of all its nonidentity cyclic conjugates is its inverse up to a scalar.
Multiplying by the inverse of its conjugate that exchanges the two selected entries gives opposite phases for their difference.
Swapping the entries supplies the negative sign.
For the fractional part supply a known control \(B_\lambda=e^{\kappa\lambda Z}\), \(0<\kappa<\pi/(2d)\), as a second input.
The multiplier \(\lambda=-\tr(Z\Log B_\lambda)/(2\kappa)\) is analytic in this gate, so the same theorem implements the fixed analytic function \(e^{Z\lambda\Delta(T)}\).
Every use of \(T_n\) and of \(B_\lambda\) is charged.

With tolerance a sufficiently small multiple of \(\eta/(1+R)^m\) per component the total size is at most
\[
 C\sum_{\|n\|_\infty\le R}J^m
 \left(|t|\,|c_n|J^p+1+\operatorname{polylog}((2+R)/\eta)\right)
 =O\!\left(|t|+(1+R)^{2m}\operatorname{polylog}((2+R)/\eta)\right).
\]
Here \(s>p+m\) bounds the first sum.
Since \(s>2m\), this proves \eqref{eq:magnify}.
Under the input assumptions of Appendix~\ref{app:tablecost}, the bit overhead for the tables is polynomial in \((1+|t|)/\eta\), plus the supplied evaluations and fixed chart construction.
Use a polynomial mesh on the support with the derivative bounds above, fixed spectral margins and the finite iteration of the contraction.
Rounding multipliers to dyadics before the integer split avoids equality tests.
Allocate remaining control precision by ordinary telescoping.

\subsection{Eliminating periodic copies of the rotation}\label{app:periodic}

Return to the coordinates \(x\in\mathbb R^{2h}\) in Appendix~\ref{app:rotate}.
For a fixed smooth periodic skew-Hermitian generator \(J\) of a fixed number of coordinates, either sign of \(e^{J(2^l x)}\) can be approximated at error \(\eta\) using \(O(2^l\eta^{-c_1})\) sites.
Indeed Fourier truncation at \(O(1/\eta)\) has error \(O(\eta)\) with bounded absolute coefficient sum, by integration by parts two more times than the number of variables.
Each cosine or sine times a Lie basis element is a fixed sum of conjugations.
For example \(D(t)=e^{itE_{11}}\) conjugates \(E_{12}-E_{21}\) to
\(\cos t(E_{12}-E_{21})+i\sin t(E_{12}+E_{21})\).
Use both signs and fixed basis changes.
The required \(D(2^l k\cdot x)\) is a product of scalar phases from \eqref{eq:magnify}.
For the exponential of the sum, use \(O(1/\eta)\) first-order product steps.
The sum of generator norms is bounded, so agreement through first order gives \(O(1/n^2)\) error per step for \(n\) steps.
Polynomially many scalar phases at inverse-polynomial tolerance suffice, proving the asserted cost.

For \(G_l\) in \eqref{eq:onoff} take one leaf for every \(0\le i<l,\ 1\le j\le2h\).
A leaf is \(e^{\varphi(2^i x_j)H}\) with \(H\) a bounded known traceless skew-Hermitian matrix.
Use an even smooth \(2\pi\)-periodic \(\varphi\) equal to one for \(|t|\le1\) and zero for \(\pi/2\le|t|\le\pi\).
Combine the leaves in a binary tree with the group commutator at each node.
To assign the root value \(K\), recursively express each assigned special unitary as a commutator.
In its eigenbasis, the commutator of a cyclic shift and \(\operatorname{diag}(v_j)\) has entries \(v_{j-1}/v_j\).
The prescribed entries have product one, so the \(v_j\) exist.
Adjust determinants by scalars and choose traceless leaf logarithms of norm at most \(3\pi\).
If \(\|2^l x\|\le2\), all leaves take their assigned values.
If \(|2^l x_j|>\pi\), the first \(i\) with \(|2^i x_j|\ge\pi/2\) has \(i<l\) and \(|2^i x_j|\le\pi\).
This leaf is identity and so is every ancestor.
Formal inverses reverse products with negated generators and are compiled by fresh positive words.

Index these leaves by \(q=2h(l-1-i)+j\), placing the expensive scales first.
The binary strings consisting of \(\lfloor\log_2 q\rfloor\) zeros followed by the digits of \(q\) are prefix-free.
Use their tree, contracting all single-child vertices.
A leaf of depth at most \(1+2\log_2 q\) occurs at most \(2q^2\) times after expanding the commutators and at most \(4q^2\) times in \eqref{eq:onoff}.
Put \(\eta_l=\nu/[4(1+L-l)^2]\).
Assign each leaf occurrence error \(\eta_l/(32q^4)\) and each copy of the annular rotation error \(\eta_l/8\).
The total per scale is below \(\eta_l\), and \(\sum_l\eta_l<\nu/2\).
The site bound per scale is
\[
 O\!\left(\eta_l^{-c_1}\left[2^l+\sum_{i<l}\sum_{j=1}^{2h}2^i q^{2+4c_1}\right]\right)
             =O_{d,r}(2^l\eta_l^{-c_1}).
\]
The same exponent works for all leaves since the logarithms are uniformly bounded.
Summing uses \(\sum_{s\ge0}2^{-s}(1+s)^{2c_1}<\infty\), giving \(O_{d,r}(2^L\nu^{-c_1})\) sites.
Projective error bounds the trace error on \(s\), proving Theorem~\ref{thm:amplify}.

\Needspace{9\baselineskip}
\section{Optimal controls for three forward queries}\label{app:minimax}

For \(0<r\le0.11\) we compute the three-query minimum \(H_*\) in Theorem~\ref{thm:seven}.
It is attained by a two-parameter family of rotations at a unique parameter pair.
Every optimum differs from this circuit only by scalar phases, a common rotation of the axes and cyclic shifts of the controls.
We first balance the losses on four planar directions and two poles.
For an arbitrary competing word the same six tests, in a frame adapted to its controls, certify the minimum.

\subsection{A candidate and its worst inputs}

Use pure quaternion units \((\mathbf i,\mathbf j,\mathbf k)=(-i\sigma_x,-i\sigma_y,-i\sigma_z)\).
Consider, in matrix order,
\begin{equation}\label{eq:bestword}
 \begin{aligned}
 W_*&=\mathcal A U\mathcal B U\mathcal C U\mathcal D,\\
 (\mathcal A,\mathcal B,\mathcal C,\mathcal D)
   &=(-A\mathbf i-B\mathbf k,\ D+C_0\mathbf j,\
      -A\mathbf i+B\mathbf k,\ D-C_0\mathbf j),
 \end{aligned}
\end{equation}
with nonnegative coefficients satisfying \(A^2+B^2=C_0^2+D^2=1\).
The first and third axes tilt in opposite directions by \(\arcsin B\).
The other gates rotate the Bloch sphere about \(y\) in opposite senses through angle \(\pi-2\arcsin D\).
For \(\rho=\sin^2 r\), \(a=A D\), \(b=B C_0\), define
\begin{equation}\label{eq:twoadversaries}
 \begin{aligned}
 M_{\rm pl}&=\max_{0\le x\le\rho}\{4A^2 x(\rho-x)+(a(1-2x)-b)^2\},\\
 M_{\rm pol}&=4 B^2\rho(1-\rho)+(a-b(1-2\rho))^2 .
 \end{aligned}
\end{equation}
At the optimum, \(M_{\rm pl}\) tests four directions in the \(xy\) plane and \(M_{\rm pol}\) tests the two poles on \(z\).
The optimizing parameters balance their losses and make a weighted average stationary.

For a unit quaternion \(u\), set \(F=(1-\Re(uW(u)))/2\). Then \(H=\tfrac83F(1-F)\).
For a word competitive with \(W_7\), the overlap cannot vanish on the cap, so we can choose its sign positive throughout. On this branch minimizing the worst \(F\) minimizes the worst \(H\).

For \(u=w+x\mathbf i+y\mathbf j+z\mathbf k\) write \(X=x^2,Y=y^2,Z'=z^2\).
Substitution of \eqref{eq:bestword} gives
\[
 \begin{aligned}
 F={}&4A^2XY+4B^2(1-X-Y-Z')Z'\\
     &+4(a+b)^2 XZ'+(a-b+2bZ'-2aX)^2 .
 \end{aligned}
\]
At fixed \(X+Y+Z'\) and \(X\) this is convex in \(Z'\).
On \(Y=0\) it is affine in \(X\) at fixed sum, and on \(Z'=0\) it is nondecreasing in \(Y\).
The polar value at \(X=Y=0\) has derivative \(4[(B^2-b^2)(1-2Z')+ab]\ge0\) in \(Z'\).
These reductions give the two tests in \eqref{eq:twoadversaries}.

\subsection{Choosing the rotations}

Write \(\rho=\sin^2r\le.0121\), \(c=\sqrt{1-\rho}\), \(d_0=1-2\rho\), and \(s=2c\sqrt\rho\).
Here and below decimals in inequalities denote rationals.
The useful parameters are \(t=A^2/B^2,\ \lambda=a/b\).
To obtain the optimum take a trial \(z\in[.72,.78]\), put
\(E=-z\rho^2,\ \lambda_*=(1+E)/(1-\rho),\ f=\lambda_*-d_0\), and solve
\begin{equation}\label{eq:balance}
 t_*\rho^2+E^2=s^2+\frac{t_*f^2}{t_*+\lambda_*^2},\qquad
    4/\rho+4\le t_*\le4/\rho+6 .
\end{equation}
Set
\[
 w=\frac{1-z^2\rho^2}
 {(1+t_*)\left(1-\lambda_*^2 f^2/((t_*+\lambda_*^2)^2\rho^2)\right)}
\]
and choose \(z\) so that
\begin{equation}\label{eq:balance2}
 (1-w)(1-\rho)E+
 w\frac{t_* f}{t_*+\lambda_*^2}
       \left(1-\frac{\lambda_* f}{t_*+\lambda_*^2}\right)=0.
\end{equation}
The positive coefficients and the minimum are
\begin{equation}\label{eq:angles}
 \begin{gathered}
 (A,B)=\frac{(\sqrt{t_*},1)}{\sqrt{1+t_*}},\qquad
 (C_0,D)=\frac{(\sqrt{t_*},\lambda_*)}{\sqrt{t_*+\lambda_*^2}},\\
 m_*=\frac{t_*\rho^2+E^2}{1+t_*},\qquad H_*=\tfrac83m_*(1-m_*).
 \end{gathered}
\end{equation}

Indeed \(3\le f/\rho=3+(1-z)\rho/(1-\rho)\le3.005\) and \(1<\lambda_*<1.013\).
The fixed point map from \eqref{eq:balance},
\(t\mapsto4/\rho-4+(f/\rho)^2t/(t+\lambda_*^2)-z^2\rho^2\),
maps the interval strictly inside itself and has derivative below .001.
Its solution is continuous in \(z\) and gives \(.244\rho\le w\le.251\rho\).
On isolating \(z\) in the first term of \eqref{eq:balance2}, the right side
\[
 \frac{w}{\rho(1-w)}\frac{f}{\rho(1-\rho)}
 \frac{t_*}{t_*+\lambda_*^2}
 \left(1-\frac{\lambda_* f}{t_*+\lambda_*^2}\right)
\]
lies strictly between .72 and .78 by these bounds, proving existence.
At these parameters the concave quadratic for \(M_{\rm pl}\) has its vertex at
\[
 X=\rho/2-\lambda_*E/(2t_*),\quad Y=\rho-X,\quad
 \kappa=1-2X,\quad\kappa'=1-2Y,\quad e=\kappa\lambda_*-1=E(1+\lambda_*^2/t_*).
\]
Thus \(.499\rho\le X,Y\le.501\rho\), \(4XY\ge\rho^2(1-.04\rho^4)\) and
\(-.79\rho^2\le e<0\).
For nearby \(t,\lambda\) the two tests are
\begin{equation}\label{eq:twotests}
         \frac{t\rho^2+[\lambda(1-\rho)-1]^2}{1+t},\qquad
         \frac{s^2+t(\lambda-d_0)^2/(t+\lambda^2)}{1+t}.
\end{equation}
Equation~\eqref{eq:balance} makes them equal to \(m_*\).
The weight \(w\) makes their weighted \(t\) derivative vanish and \eqref{eq:balance2} does the same for \(\lambda\).
We will use this stationarity only after bounding the unrestricted competitors.
Since \((1-\rho/4)\rho^2\le m_*<\rho^2\), \(\sin r\ge r-r^3/6\) gives \(2.62r^4\le H_*\le8r^4/3\).

\subsection{A reflection formula for arbitrary controls}

Let \(q\) now denote the input unit quaternion, with \(w_0=1\) the real unit. An overline denotes quaternion conjugation.
For arbitrary control lifts \(\mathcal A,\mathcal B,\mathcal C,\mathcal D\), write
\[
 \overline{\mathcal A}=Ap+Bh,\quad\overline{\mathcal C}=Ap-Bh,\quad
 \overline{\mathcal D}=C_0 n+Dv,\quad\overline{\mathcal B}=-C_0 n+Dv .
\]
The pairs \(p,h\) and \(n,v\) are orthonormal in \(\mathbb R^4\).
The four coefficients are the nonnegative lengths of half sums and half differences.
When one vanishes use any orthogonal completion.
Define \(R_q=2qq^{\mathsf T}-I_4\) and \(T x=\overline{\mathcal D}\,\bar x\,\overline{\mathcal B}\).
Since \(q\mathcal A q=R_q\overline{\mathcal A}\),
\[
 F(q)=\frac{1-\Re(q\mathcal A q\mathcal B q\mathcal C q\mathcal D)}2
     =\tfrac14\|R_q\overline{\mathcal A}-T R_q\overline{\mathcal C}\|^2 .
\]
For a competitor of no greater risk the overlap has constant sign on the cap, so we choose lifts making it positive and have \(F(q)\le m_*\) everywhere.

The map \(T\) acts as \(-1\) on \(n\), \(+1\) on \(v\), and as
\((C_0^2-D^2)I+2C_0D J\) on their orthogonal complement, where \(J\) is a quarter turn on that plane and zero elsewhere.
To see this multiply the basis on the left by \(\bar v\), so that \(\bar v n\) is a pure imaginary unit, and expand the two factors of \(T\).
Let \(\Pi\) project onto this plane and put \(u=B^2\).
Resolving the norm along the two lines and factoring the half rotation from the planar difference gives
\begin{equation}\label{eq:reflectionloss}
 F(q)=\mathcal F(R_q),\qquad
 \mathcal F(V)=A^2(n\cdot Vp)^2+u(v\cdot Vh)^2+\|a J Vp-b\Pi Vh\|^2 .
\end{equation}
This sum of squares of linear forms is particularly convenient for averaging.

We first bound the relative orientations of the controls.
For \(q=e^{tx}\), \(x\) a unit pure quaternion, move all controls of \(qW(q)\) to the right.
The four exponentials then have axes \(R_jx\), where \(R_j\in SO(3)\) have lifts
\(g_0=1,g_1=\mathcal A,g_2=\mathcal A\mathcal B,g_3=\mathcal A\mathcal B\mathcal C\).
The resulting product \(V(t)\) is within \(2\sqrt{m_*}\le2\rho\) of identity for \(|t|\le r\), since \(\|V(t)-1\|^2=4F(e^{tx})\).
By the product rule \(\|V'''(t)\|\le4^3\), while \(V'(0)=(\sum_jR_jx)V(0)\).
The odd difference \((V(r)-V(-r))/2\) has norm at most \(2\rho\) and differs from \(rV'(0)\) by at most \(64r^3/6\).
Taking a maximizing \(x\) gives
\(\|\sum_jR_j\|\le2r+64r^2/6<.35\).
Since \(\tr(R_i^{\mathsf T}R_j)=4(g_i\cdot g_j)^2-1\), expanding \(\|\sum_jR_j\|_{\rm F}^2\le 3(.35)^2\) bounds the sum of the six squared inner products by \(3(.35)^2/8<.046\).

Let \(\mu_1^2\) sum the three squares among the first three lifts and \(\mu_2^2\) the others.
The first three have Gram matrix of least eigenvalue greater than .695 by its Frobenius distance to identity.
The projections of \(g_2g_1\) and \(g_3\) on their span have lengths at most
\((\mu_1+\mu_1^2)/\sqrt{.695}\) and \(\mu_2/\sqrt{.695}\).
Indeed the first vector has scalar products \(2\Re(g_1)\Re(g_2)-g_1\cdot g_2,\Re(g_2),\Re(g_1)\).
The two lengths sum to less than .421 and each is below .315.
Aligning their signs on the remaining line bounds their distance by
\(.421+1-\sqrt{1-.315^2}<.5\).
Thus \(\mathcal A,\mathcal C\) are within .5 up to sign, and likewise \(\mathcal B,\mathcal D\) by a cyclic shift.
Flip two signs if necessary to take \(\|\mathcal A-\mathcal C\|<.5\).
Then \(\|\mathcal B+\mathcal D\|<.5\), since otherwise the product of the four controls would be within 1 of \((\mathcal A\mathcal B)^2\), itself within \(2\sqrt{.046}\) of \(-1\), contradicting \(F(1)\le m_*\).
We have proved \(B,D\le1/4\).

\subsection{The six test directions}

In the tangent frame \(i,j,l=ij\) take \(p=(p_0,p_1,0,0)\), \(n=(n_0,n_1,n_2,0)\) relative to \(w_0,i,j,l\), with \(p_1,n_2\ge0\).
Put \(\Delta_0=p_0^2+n_0^2,\ \Delta=\Delta_0+n_1^2\).
At identity \eqref{eq:reflectionloss} gives \(|p_0n_0-p_1n_1|\le\rho/A\).
Taking the odd part of \(n\cdot R_q p\) at \(q=c w_0\pm\sqrt\rho\,x\) for any unit tangent \(x\) gives
\[
 (1-\rho/A)\Delta_0
 \le\|p_0 n_{\rm tan}+n_0 p_{\rm tan}\|^2
 =\Delta_0-2p_0 n_0(p_0n_0-p_1n_1)\le\frac{\rho}{4c^2 A^2}.
\]
Thus \(\Delta_0\le.29\rho,\ |n_1|\le1.25\rho,\ \Delta\le.32\rho\).
In particular both tangent axes are defined.

Let \(F_L\) be the average over \(q=cw_0\pm\sqrt X\,i\pm\sqrt Y\,j\) with independent signs.
The average of the first square before multiplication by \(A^2\) is
\begin{equation}\label{eq:planartest}
 \begin{aligned}
 &(d_0p_0n_0-\kappa p_1n_1)^2+
 4c^2[X(p_0n_1+p_1n_0)^2+Y p_0^2 n_2^2]+4XY p_1^2n_2^2\\
 &\hspace{30mm}\ge 4XY+1.8\rho\Delta .
 \end{aligned}
\end{equation}
The first term is at least \(\kappa^2p_1^2n_1^2/2-p_0^2n_0^2\), with the subtracted quantity at most \(.073\rho\Delta_0\).
The two middle squares without their weights sum to the preceding odd-part norm squared, and \(p_1^2 n_2^2\ge1-\Delta\).
Hence \(u\ge u_0:=1-m_*/(4XY)\ge.24\rho\) and \(\Delta\le.6\rho u\le.0375\rho\).
The cyclic replacement
\((\mathcal A,\mathcal B,\mathcal C,\mathcal D)\mapsto(\mathcal B,\mathcal C,-\mathcal D,-\mathcal A)\)
takes \((p,h,n,v)\) to \((-n,v,-p,-h)\), exchanging \(B,D\).
It gives \(D^2\ge u_0\) and lets us take \(|v_0|\ge|h_0|\) in the chosen frame.

To track the remaining directions, introduce
\[
 T_0=h_2^2+v_1^2,\quad Z_0=\Delta+T_0,\quad
 H=\operatorname{diag}(d_0,-\kappa,-\kappa',-1),\quad S=v\cdot Hh .
\]
Orthogonality gives \(h_1=-p_0h_0/p_1,\ v_2=-(n_0v_0+n_1v_1)/n_2\), whence \(h_1^2+v_2^2\le1.03\Delta\).
Write \(\mathcal G\) for the last two terms of \(\mathcal F\) in \eqref{eq:reflectionloss}.
Since \(u\ge b^2\),
\(\mathcal G(V)\ge\|aJVp-b(I-nn^{\mathsf T})Vh\|^2\).
The four-sign average splits each square into the square of the mean and the squares of its three sign coefficients.
The mean matrix is \(H\) and the two linear coefficients are \(2c\sqrt X\,Z_i,2c\sqrt Y\, Z_j\), where \(Z_i=w_0i^{\mathsf T}+iw_0^{\mathsf T}\), and similarly for \(j\).

For \(Z_i\) the \(l\) component of the second vector vanishes.
By expanding the minor for the planar quarter turn, the magnitude of the first component along \(l\) is
\[
 a\,|p_1(n_2v_1-n_1v_2)-p_0(n_2v_0-n_0v_2)|.
\]
Here \(p_1 n_2\ge1-\Delta\) and the other terms inside the modulus total at most \(1.05\sqrt\Delta\).
For \(Z_j\), \(\|J Z_j p\|\le|p_0|\sqrt{n_0^2+n_1^2}\le\Delta/2\).
The other projection has norm at least \(|n_2 h_2-n_0 h_0|\), and \((a/b)\sqrt\Delta/2\le.053\) by the preceding bounds.
Using \((x-y)_+^2\ge x^2/2-y^2\) for nonnegative \(x,y\) gives
\[
 \mathcal G(Z_i)\ge a^2(.49v_1^2-1.13\Delta),\qquad
 \mathcal G(Z_j)\ge b^2(.49h_2^2-1.13\Delta).
\]
Combine these with \eqref{eq:planartest}, the mean and \(a^2+b^2\le1/8\).
Discarding just the remaining nonnegative sign contribution gives
\begin{equation}\label{eq:planarbound}
 \begin{aligned}
 F_L\ge{}&4XY(1-u)+1.35\rho\Delta+.94\rho(a^2 v_1^2+b^2 h_2^2)\\
         &+u S^2+(a\|\Pi Hp\|-b\|\Pi Hh\|)^2 .
 \end{aligned}
\end{equation}

The excess available above the first term is at most \(\rho^2(u-u_0)\).
It follows that \(|S|\le\rho,\ h_2^2\le1.14\rho\) and the last absolute difference is at most \(B\rho\).
Since \(|n\cdot Hh|\le|n_0|+|n_1 h_1|+|h_2|\le1.28\sqrt\rho\) and \(\|Hh\|\ge d_0\), we have \(\|\Pi Hh\|\ge1-3\rho\).
Thus \(\lambda=a/b\ge1-3\rho-\rho/C_0>.94\).
Equation~\eqref{eq:planarbound} now gives \(v_1^2\le1.30\rho,\ T_0\le2.5\rho\).
Using \(|n\cdot Hp|\le\sqrt{2\Delta}\), \(|v\cdot Hp|\le\sqrt\Delta+\sqrt{1.30\rho}\) gives
\(\|\Pi Hp\|\ge1-3\rho\), so \(|\lambda-1|\le5\rho\).

Let \(F_R\) be the larger value at \(q=cw_0\pm\sqrt\rho\,l\).
Put \(g=h_0v_0-h_3v_3,\ j_0=h_0v_3+h_3v_0\).
Direct multiplication gives
\[
 \begin{aligned}
 |g-2\rho h_0v_0-S|&\le1.5\sqrt{\Delta T_0},\\
 g^2+j_0^2&=(1-h_1^2-h_2^2)(1-v_1^2-v_2^2)\ge1-T_0-2.1\Delta,\\
 v\cdot R_q h&=d_0g-h_1v_1-h_2v_2\pm s j_0 .
 \end{aligned}
\]
Hence \(|g|\le3.5\rho\) and
\(\rho^2\ge F_R\ge u s^2(1-T_0-2.1\Delta-g^2)\), giving \(u\le.265\rho\).
Substitute \(u-u_0\le.025\rho,\ b^2\ge15u/16\) and \(\lambda>.94\) back into \eqref{eq:planarbound}.
We obtain
\begin{equation}\label{eq:framebox}
 \begin{gathered}
 \Delta\le.019\rho^2,\quad T_0\le.14\rho,\quad
 Z_0\le.141\rho,\quad |g|\le3.1\rho,\\
 3.75/\rho\le t=(1-u)/u\le4.17/\rho,\qquad |v_0|\ge.67 .
 \end{gathered}
\end{equation}
For the last inequality, otherwise \(|h_0|\le|v_0|<.67\) gives
\(|h_3v_3|\ge1-.67^2-T_0-2.1\Delta>.54\), contradicting
\(|h_3v_3|\le.67^2+3.1\rho\).

\subsection{A lower bound attained by the proposed controls}

For the planar test \(\|\Pi Hp\|\le\kappa\), and
\[
 1-\|\Pi Hh\|\le2.1\rho h_0^2+1.1Z_0+.52S^2 .
\]
In fact \(1-\|\Pi Hh\|^2\) is
\(s^2h_0^2+(1-\kappa^2)h_1^2+(1-(\kappa')^2)h_2^2+(n\cdot Hh)^2+S^2\).
Use \(|n\cdot Hh|\le\sqrt{2.1Z_0}\) and divide by \(1+\|\Pi Hh\|\ge2-3\rho\).
Take the tangent to the last square of \eqref{eq:planarbound} after division by \(b^2\) at \(e<0\).
Since \(|e|\le.79\rho^2\) and \(.94\min(1,\lambda^2)>.83\), this yields
\begin{equation}\label{eq:tangentL}
 \begin{aligned}
 F_L\ge{}&4XY(1-u)+b^2[2e(\kappa\lambda-1)-e^2]\\
         &+1.3\rho\Delta+b^2[.8\rho T_0+.99S^2-3.4\rho^3 h_0^2].
 \end{aligned}
\end{equation}

For the poles choose the sign maximizing \(|v\cdot R_q h|\), denote this modulus by \(S_R\) and put \(J_R=S_R^2-s^2\).
Expanding \(S_R=s|j_0|+|d_0g-h_1v_1-h_2v_2|\) gives
\[
 \begin{aligned}
 J_R&\ge1.9s|g|-4\rho(T_0+2.1\Delta)-3s\sqrt{\Delta T_0},\\
 |J_R|&\le .5|g|+.45Z_0 .
 \end{aligned}
\]
Indeed \(2|j_0|d_0-s|g|\ge1.9\) by \eqref{eq:framebox}.
For the upper bound use
\(J_R\le(2s+|g|+1.5\sqrt{\Delta T_0})(|g|+1.5\sqrt{\Delta T_0})\).
The lower bound is at least \(-.45Z_0\).

Set \(U_0=1-\|\Pi R_q p\|\), \(V_0=d_0-\|\Pi R_q h\|\).
On the real and polar coordinates \(R_q\) acts by
\(\left(\begin{smallmatrix}d_0&\pm s\\\pm s&-d_0\end{smallmatrix}\right)\), and on \(i,j\) by minus identity.
The projections of \(R_qp\) onto \(n,v\) have moduli at most \(1.01\sqrt\Delta,\sqrt{2Z_0}\), and
\(|n\cdot R_q h|\le\sqrt{2.1Z_0}\).
Therefore
\[
 0\le U_0\le1.6 Z_0,\qquad V_0\ge J_R/(2d_0),\qquad
 |V_0|\le .27|g|+1.35Z_0 .
\]
The middle inequality uses concavity of the square root at \(d_0^2\).
For the last, divide \(|J_R|+2.1Z_0\) by
\(d_0+\sqrt{1-S_R^2-2.1Z_0}>1.92\), since \(S_R<.26\).
With \(\delta=V_0-\lambda U_0\) we have
\[
 |\delta|\le.27|g|+3.1Z_0,\qquad
 \delta^2\le.46\rho|g|+2.75\rho Z_0,\qquad
 2f\delta\ge(f/d_0)J_R-10.3\rho Z_0 .
\]
Use the reverse triangle inequality in the last term of \eqref{eq:reflectionloss} and then
\[
 (\lambda-d_0+\delta)^2\ge
 2f(\lambda-d_0)-f^2+\tfrac12(\lambda-\lambda_*)^2+2f\delta-\delta^2 .
\]
Combining with \(u S_R^2\) and \(1\le u/b^2+f/d_0\le1.05\) gives
\begin{equation}\label{eq:tangentR}
 \begin{aligned}
 F_R\ge{}&u s^2+b^2[2f(\lambda-d_0)-f^2+\tfrac12(\lambda-\lambda_*)^2]\\
         &+b^2[1.8s|g|-20\rho T_0-25\rho\Delta-4s\sqrt{\Delta T_0}].
 \end{aligned}
\end{equation}

Weight \eqref{eq:tangentL} and \eqref{eq:tangentR} by \(1-w',w'\) with
\(.23\rho\le w'\le.27\rho\).
The weighted second lines together are nonnegative.
Indeed \(4w's\sqrt{\Delta T_0}\le.12\rho(\Delta+T_0)\) gives the lower bound
\[
 b^2[.6\rho T_0+\rho\Delta+.98S^2+.4\rho s|g|-3.4\rho^3 h_0^2].
\]
If \(|g|\ge.55\rho|h_0|\), the term in \(|g|\) covers the negative term since \(s\ge1.98\sqrt\rho\) and \(\sqrt\rho\le.11\).
Otherwise \(|S|+1.5\sqrt{\Delta T_0}\ge.79\rho|h_0|\) by \(|v_0|\ge.67\), and
\(3.4\rho^3 h_0^2\le11\rho S^2+25\rho\Delta T_0\le.98S^2+.6\rho T_0\).
The slack in these estimates permits equality only for \(\Delta=T_0=S=g=h_0=0\).

It remains to compare the two scalar parameters.
Put \(P=4XY,\ x=t-t_*,\ y=\lambda-\lambda_*\).
Subtract \(m_*\) from each first line and divide by \(b^2\), using
\((1-u)/b^2=t+\lambda^2,\ u/b^2=1+\lambda^2/t\).
The results are
\[
 \begin{aligned}
 L_0&=(P-m_*)(t+\lambda^2)-m_*(1+\lambda^2/t)+2e(\kappa\lambda-1)-e^2,\\
 R_0&=-m_*(t+\lambda^2)+(s^2-m_*)(1+\lambda^2/t)
                       +2f(\lambda-d_0)-f^2+y^2/2 .
 \end{aligned}
\]
Both vanish at \(x=y=0\).
The weighted sum \(G=(1-w)L_0+wR_0\) has zero derivative there by the stationarity of \eqref{eq:twotests}.
Fixing the interior vertex \(X\) and taking tangents to the squares preserve these first derivatives.
Subtracting the affine tangent of \(\lambda^2/t\) gives the exact expression
\[
 G=((1-w)P-m_*+w/2)y^2+
         \frac{w s^2-m_*}{t}\left(y-\frac{\lambda_*}{t_*}x\right)^2 .
\]
Since \(|w s^2-m_*|\le1.02\rho^2,\ \lambda_*/t_*\le.254\rho\), \eqref{eq:framebox} yields
\(G\ge.108\rho y^2-.04\rho^5x^2\).

To absorb the negative term take \(w'=w-\rho^3 x\), allowed by \(|x|\le.43/\rho\).
On the rectangle \eqref{eq:framebox}, \(|\lambda-1|\le5\rho\),
\[
 \partial_t(R_0-L_0)=-P-s^2\lambda^2/t^2\le-.99\rho^2,\qquad
 |\partial_\lambda(R_0-L_0)|\le13\rho .
\]
For the last bound use \(2\lambda(s^2/t-P)+2(f-\kappa e)+y\).
Varying first \(t\), then \(\lambda\), gives
\[
 \begin{aligned}
 (1-w')L_0+w'R_0
 &\ge .108\rho y^2+.95\rho^5x^2-13\rho^4|xy|\\
 &\ge .095\rho y^2+.45\rho^5x^2 ,
 \end{aligned}
\]
where \(84.5\rho^2\le.013\).
Hence \(\max_q F(q)\ge(1-w')F_L+w'F_R\ge m_*\).

Equality forces \(x=y=0\) and \(\Delta=T_0=S=g=h_0=0\).
Thus \(p=i,\ n=j,\ h=\pm l,\ v=\pm w_0\).
Since \(Ji=v_0l\), the choice \(Ji=-h\) would raise the planar mean by \(4a\kappa b>0\).
The signs agree, and reversing \(j,l\) together with the lifts of \(\mathcal B,\mathcal D\) identifies the two choices.
Thus every optimum has the form \eqref{eq:bestword} up to the stated equivalences.
Applying equality to two proposed solutions forces the same \(t_*,\lambda_*\), hence the same \(z\).
The accompanying interval calculation brackets this root using \eqref{eq:balance}--\eqref{eq:balance2} and encloses both active losses and \(q_*\).

At \(r=0.1\) the coefficients are
\[
 (A,B,C_0,D)\simeq(0.998771736,\,0.049548158,\,0.998747114,\,0.050042014).
\]

\end{document}